\PassOptionsToPackage{monochrome}{xcolor}

\documentclass[12pt]{article}

\usepackage{CJKutf8}

\usepackage[normalem]{ulem}
\usepackage{newtxtext,newtxmath}
\usepackage{caption}
\usepackage{fancyhdr}
\fancyfootoffset[R]{10mm} 

\usepackage{graphicx}
\usepackage{textcomp}
\usepackage{siunitx}
\DeclareSIPrefix{\micro}{\upmu}{-6}
\usepackage[letterpaper,margin=1in]{geometry}
\usepackage[normalem]{ulem}
\usepackage{lineno}
\renewenvironment{abstract}
	{\quotation}
	{\endquotation}

\date{}

\renewcommand\refname{References and Notes}
\newcommand{\ytm}[1]{{\color{black}{#1}}}
\newcommand{\ytmm}[1]{{\color{red}{#1}}}
\newcommand{\matsukiyo}[1]{{\color{black}{#1}}}
\newcommand{\matsukiyoo}[1]{{\color{blue}{#1}}}

\newcommand{\ienagaa}[1]{{\color{magenta}{#1}}}

\makeatletter
\renewcommand{\fnum@figure}{\textbf{Figure \thefigure}}
\renewcommand{\fnum@table}{\textbf{Table \thetable}}
\makeatother

\usepackage{scicite}

\usepackage{url}

\usepackage{bm}

\def\scititle{
  \fontsize{20pt}{21pt}\selectfont
  A liquid-crystal defect reference decodes\\
  confinement, activity, and chirality in living cell layers
}
\title{\bfseries \boldmath \scititle}

\author{
	\normalsize
	Ryo~Ienaga$^{1,\dagger}$,
	Hiroki~Matsukiyo$^{1,\dagger}$,
	Kazusa~Beppu$^{1}$,
	Jun-ichi~Fukuda$^{2}$,
	Yusuke~T.~Maeda$^{1,\ast}$\\
	\small$^{1}$Department of Chemical Science and Engineering, Kyoto University, 615-8510, Japan.\\[-8pt]
	\small$^{2}$Department of Physics, Faculty of Science, Kyushu University, 819-0395, Japan.\\[-4pt]
	\small$^\ast$Corresponding author. Email: maeda@cheme.kyoto-u.ac.jp\\[-8pt]
	\small$^\dagger$These authors contributed equally to this work.
}

\begin{document} 

\maketitle

\begin{abstract} \bfseries \boldmath \linespread{1.5}\selectfont
\ytmm{In nematic cell layers, topological defects link cell alignment to tissue mechanics, yet their positions reflect intertwined contributions from elasticity, geometry, and cellular activity.} Here, we disentangle these contributions with a defect reference: a pair of $-1/2$ defects whose position is known analytically in liquid crystals. In myoblast cell layers, we generate this pair using ridge micropatterns that tune cell alignment and a circular nonadhesive obstacle with tangential anchoring. Defect positions deviated from this reference, shifting inward as ridge confinement strengthened. \ytmm{Our perturbation theory, together with simulations, attributes this shift to ridge-induced alignment, with contractile flow adding a weak outward displacement. Myoblast layers also undergo spontaneous chiral rotation, which turns cell alignment away from the imposed direction, tilting the defect pair and shifting it outward by weakening the inward pull of the ridges. Defect positions thus carry information about geometric guidance, activity, and chirality, which a liquid-crystal reference helps decode.}
\end{abstract}

{\linespread{1.2}\selectfont
\noindent \textbf{Teaser:} Defects in cell layers carry information on guidance, activity, and chirality that a liquid-crystal reference helps decode.\par}
\noindent

\section*{Introduction}

Many cell types, including fibroblasts, myoblasts, and neural progenitors, are elongated and align with their neighbors like molecules in a nematic liquid crystal. \ytmm{This alignment gives rise to local orientational order, which breaks down at singular points known as topological defects~\cite{needleman2017active,shankar2022topological,doostmohammadi2018active,giomi2013defect}. In living cell layers, these defects can promote cell extrusion~\cite{saw2017topological}, drive local cell accumulation~\cite{kawaguchi2017topological}, and act as organizing centers for tissue morphogenesis~\cite{guillamat2022integer,hoffmann2022theory,guruciaga2026boundary,maroudas2021topological}.} Because a defect is a point at which elastic distortion~\cite{duclos2014perfect,duclos2017topological,turiv2020topology,ruider2025strings}, external constraints~\cite{ellis2018curvature,ienaga2023geometric,skillin2026anisotropic,leclech2022topography,lin2025interactions}, and cell-generated forces meet, its behavior should reflect the mechanics of the surrounding cell layer~\cite{trepat2018mesoscale,hayer2016engulfed,mueller2019emergence,zhang2022topological,bera2025traction}. \ytmm{Reading out this information, however, remains a central challenge for the physics and engineering of multicellular tissues.}

The difficulty is the lack of a physical reference. In cell monolayers, defects nucleate, self-propel, and annihilate spontaneously~\cite{duclos2017topological,kawaguchi2017topological,ruider2025strings}. The positions of defects reflect an inseparable mixture of elastic relaxation, geometric constraints, and active stresses. Geometric confinement and patterned substrates have made it possible to impose orientational fields and to create defects at prescribed locations~\cite{duclos2014perfect,duclos2017topological,turiv2020topology,ienaga2023geometric,endresen2021topological}. Integer defects in such geometries have been used to classify cell monolayers as contractile or extensile and to reveal antisymmetric forces~\cite{zhao2025integer,zhao2024integer}, and the flows around defects have been characterized theoretically~\cite{angheluta2021role,r2022flow,ronning2023defect}. \ytmm{Despite these advances, the individual contributions encoded in defect positions remain hard to separate. Separating them requires a deeper connection between the theory of liquid crystals and the physics of active matter.}

\ytmm{In liquid crystals, topological defect configurations and dynamics have long served as sensitive probes of nematic elasticity and orientational constraints~\cite{blanc2005dynamics,toth2002hydrodynamics,sv2002liquidcrystal}. In populations of spindle-shaped cells confined in circular domains, the positions of $+1/2$ defects are well described by equilibrium predictions~\cite{duclos2017topological}.
This agreement has been attributed to strong cell--substrate friction, which suppresses flows generated by active stresses and leaves nematic elasticity as the dominant contribution to defect interactions.
An important question is then how the non-equilibrium properties of living cell layers manifest themselves in defect configurations even in this friction-dominated regime.}

\ytmm{A key distinction in active nematics is that the orientational field can evolve through both flow-mediated interactions and torques acting directly on the nematic director. While substrate friction suppresses the flows generated by active stresses, its effect on these orientational torques can be fundamentally different.
For example, anisotropic environments impose preferential alignment on elongated cells through topographic cues~\cite{bade2018gaussian,bade2018edges,buskermolen2019entropic,endresen2021topological,kaiyrbekov2023migration,lacroix2024emergence}. Moreover, intrinsic cellular chirality can generate a rotational bias in collective alignment~\cite{wan2011micropatterned,zhu2017chiral,hoffmann2020chiral,yashunsky2022chiral,badih2025contractile,xu2026curvature,sato2015left}, which can be described by an active torque acting on the nematic director. These distinct mechanisms can modify the orientational field surrounding topological defects and thereby shift their positions, even when collective flows are strongly damped. Understanding how these mechanisms interact is also relevant to tissue engineering strategies that rely on external cues to control cell alignment and tissue architecture~\cite{skillin2026anisotropic,endresen2026actuation}. Hence, defect configurations retain information about the interplay of active stresses, external orientational constraints, and chiral torques.}

\ytmm{A promising route to extracting this information is to treat defect displacements as perturbations about a known equilibrium configuration.
In passive nematic liquid crystals, surface grooves impose orientational anchoring with a strength determined by their geometry~\cite{berreman1972solid,de1995physics,fukuda2007surface,gear2015engineered,yang2010harnessing}, and a circular inclusion with tangential anchoring in a uniformly aligned nematic generates a pair of $-1/2$ defects at analytically known equilibrium positions~\cite{fukuda2001director,tasinkevych2002colloidal}. The threefold symmetry and absence of intrinsic polarity of $-1/2$ defects make them particularly suitable for probing the influence of their surroundings~\cite{vromans2016orientational,tang2017orientation}. Recent theoretical work has shown how active flows displace these defects from their equilibrium positions~\cite{matsukiyo2026defect}. However, a perturbative framework that connects the continuum dynamics of active nematics to the distinct contributions of active stresses, external alignment, and chiral rotation to defect positioning remains largely unexplored.}

Here, we separate these contributions by measuring defect positions against a liquid-crystal reference in layers of C2C12 cells, a mouse myoblast line that forms nematic order~\cite{duclos2017topological,ienaga2023geometric} and exhibits collective chirality~\cite{wan2011micropatterned,zhu2017chiral}. Parallel ridges align the cells, and a circular nonadhesive obstacle generates a pair of $-1/2$ defects whose equilibrium position is known analytically for a passive nematic. The defects shift toward the obstacle as the ridge spacing decreases. Using the Halperin--Mazenko formalism~\cite{liu1992defect,mazenko1997vortex,mazenko2001defect}, \matsukiyoo{a theoretical framework relating defect motion to the local dynamics of the order parameter}, we derive a force-balance rule for the defect positions. This rule, supported by continuum simulations, identifies ridge confinement as the main cause of the shift and contractile flow as an opposing effect. Spontaneous chiral rotation competes with ridge alignment, tilting the defect pair and moving it away from the obstacle. These findings extend liquid-crystal defect theory to living cell layers and show that, given a passive reference, the information carried by defect positions can be interpreted in terms of geometric guidance, activity, and chirality.

\section*{Results}

\subsection*{Designed orientational fields selectively generate $-1/2$ topological defects}

\begin{figure} 
	\centering
	\includegraphics[width=\linewidth]{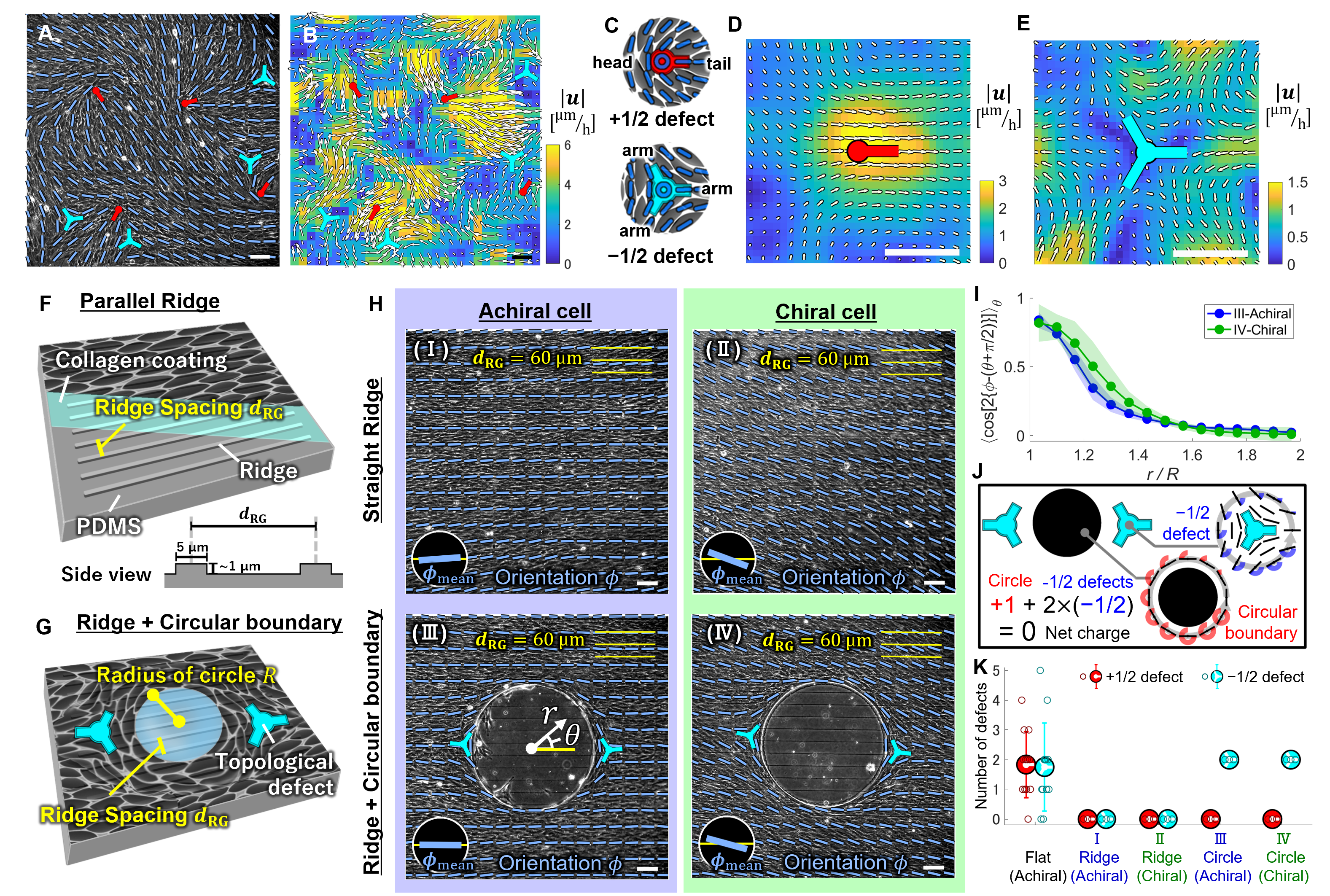} 

	\caption{\textbf{Ridge-guided alignment and confinement design induce $-1/2$ topological defect pairs in C2C12 cell layers.}
		(\textbf{A}) Orientational structure of a confluent C2C12 myoblast layer on a two-dimensional flat substrate. Blue lines indicate the local nematic directors, and red and cyan symbols indicate $+1/2$ and $-1/2$ topological defects, respectively. The same notation is used in subsequent figures unless otherwise noted.
        (\textbf{B}) \ytmm{Collective cell speed (color map) and velocity (white arrows) obtained from nucleus tracking.}
        (\textbf{C}) \ytmm{Schematics of the orientational structure} of $+1/2$ and $-1/2$ defects. The $+1/2$ defect has head--tail polarity, whereas the $-1/2$ defect has a threefold arm structure. 
        (\textbf{D} and \textbf{E}) Velocity fields around ({D}) $+1/2$ and ({E}) $-1/2$ defects. (\textbf{F}) Schematic of the ridge-patterned PDMS substrate coated with collagen \matsukiyoo{(see Materials and Methods)}. The ridge spacing is denoted by $d_\mathrm{RG}$. 
        (\textbf{G}) Schematic of the circular obstacle introduced onto the ridge-patterned substrate. The obstacle radius is $R$. 
        (\textbf{H}) Cell orientation on parallel ridges ($d_{\rm RG}=\SI{60}{\micro\meter}$, $t=\SI{50}{\hour}$) without (I and II) and with (III and IV) a circular nonadhesive obstacle ($R=\SI{300}{\micro\meter}$). Cells in (I) and (III) were treated with 100~nM Lat~A to suppress collective chiral rotation (achiral), and those in (II) and (IV) were untreated (chiral). The designed geometry induces a pair of $-1/2$ defects near the obstacle.
        (\textbf{I}) Radial profile of tangential alignment around the obstacle, quantified by \matsukiyoo{$\langle\cos[2\{\phi-(\theta+\pi/2)\}]\rangle_{\theta}$}, where $\theta$ is the polar angle \ytmm{measured from the $x$ axis.} 
        (\textbf{J}) The topological charge balance around the obstacle. Tangential alignment along the obstacle imposes a $+1$ winding, which is compensated by two $-1/2$ defects in the surrounding nematic field. 
        (\textbf{K}) Numbers of $+1/2$ and $-1/2$ defects on a flat substrate (control) and under the four conditions shown in ({H}). 
        Scale bars: \SI{100}{\micro\meter}.}
	\label{Figure1} 
\end{figure}

On a flat substrate, confluent C2C12 cell layers spontaneously formed a locally ordered nematic state containing half-integer topological defects (Fig.~\ref{Figure1}, A--C). We defined a two-dimensional coordinate system $\bm{x}=(x,y)$ in the observation plane and characterized the local nematic orientation by the angle $\phi(\bm{x},t)$, measured counterclockwise from the $x$ axis. $\phi(\bm{x},t)$ was obtained from phase contrast images by structure-tensor analysis (Materials and Methods). The corresponding nematic director is given by $\bm{n}(\bm{x},t)=(\cos\phi,\sin\phi)^T$. We further quantified collective cell motion by the velocity field $\bm{u}(\bm{x},t)$ obtained from nucleus tracking. The polar $+1/2$ defect and the threefold-symmetric $-1/2$ defect exhibited distinct defect-centered flow fields (Fig.~\ref{Figure1}, C to E), consistent with those reported for contractile active nematics~\cite{giomi2013defect,r2022flow,duclos2017topological,ienaga2023geometric}. Among these defects, we focused on the $-1/2$ defect. Unlike the polar $+1/2$ defect, which self-propels, the threefold-symmetric $-1/2$ defect has no intrinsic direction of motion. Its displacement primarily reflects the influence of its surroundings. In addition, the equilibrium position of $-1/2$ defects around a circular inclusion in a uniformly aligned passive nematic is known analytically~\cite{fukuda2001director,tasinkevych2002colloidal}. These two properties make the $-1/2$ defect a physical probe whose position can be measured against a liquid-crystal reference.

Using this reference requires $-1/2$ defects around a circular boundary in an otherwise uniform nematic field. However, nematic order develops spontaneously, leaving domains of different orientations and defects at uncontrolled positions. To control both, we used micropatterned substrates to impose the orientational field externally, rather than relying on spontaneous alignment. The design combines two elements that can be varied independently, namely parallel ridges that align the cell layer uniformly~(Fig.~\ref{Figure1}F) and a circular obstacle that sets the orientation at a local boundary~(Fig.~\ref{Figure1}G). Parallel ridges (\SI{5.0}{\micro\meter} width and \SI{1.0}{\micro\meter} height) with center-to-center spacing $d_{\rm RG}$ were molded on a polydimethylsiloxane (PDMS) surface (Fig.~\ref{Figure1}F, fig.~\ref{fig:FigureS1}, and Supplementary note 1), and the $x$ and $y$ axes were taken parallel and perpendicular to the ridges, respectively. The ridges act as an external aligning field whose strength can be tuned by $d_{\rm RG}$, as quantified below. On these substrates, C2C12 cell layers aligned unidirectionally along the ridge direction [Fig.~\ref{Figure1}F, Fig.~\ref{Figure1}H (I) and (II), $d_{\rm RG}=\SI{60}{\micro\meter}$]. A circular nonadhesive obstacle of radius $R$, fabricated by stencil patterning of a cell-repellent MPC polymer onto the ridge-patterned substrate (fig.~\ref{fig:FigureS2}), further imposed tangential alignment at its boundary [Fig.~\ref{Figure1}G, \ref{Figure1}H (III) and (IV), $d_{\rm RG}=\SI{60}{\micro\meter}$ and $R=\SI{300}{\micro\meter}$]. The resulting geometry generated a pair of $-1/2$ defects around the obstacle while preserving ridge-guided alignment in the surrounding cell layer.

The positions and orientations of the $-1/2$ defects generated by this design depend on the anchoring direction of the cells at the circular boundary. Tangential anchoring places the defect pair along the ridge direction, whereas anchoring normal to the boundary would place it perpendicular to the ridges. To identify the anchoring direction, we quantified the cell orientation around the obstacle by calculating $\langle\cos[2\{\phi-(\theta+\pi/2)\}]\rangle_{\theta}$, where $\theta$ is the polar angle about the obstacle center, and $\langle\cdot\rangle_{\theta}$ denotes the average over $\theta$ at a given distance $r$ from the center. This quantity equals $1$ for perfect tangential alignment and $-1$ for perfect normal alignment. The resulting radial profile approached unity near the boundary, demonstrating tangential anchoring of the cell layer (Fig.~\ref{Figure1}I).

In this design, the tangential anchoring forces the nematic director to rotate by $2\pi$ around the obstacle, corresponding to a topological winding of $+1$. Because the director far from the obstacle remains uniformly aligned and carries no net winding, the surrounding orientational field must compensate for this boundary-imposed winding with a total defect charge of $-1$. In a nematic field, this charge is expected to split into a pair of $-1/2$ defects~(Fig. \ref{Figure1}J). Consistent with the topological constraint, defect counting showed that ridge patterns suppressed spontaneous defects, whereas adding the obstacle generated a pair of $-1/2$ defects without accompanying $+1/2$ defects (Fig. \ref{Figure1}K). The designed orientational field enables selective generation of $-1/2$ defect pairs in the cell layers.

C2C12 cell layers also exhibit collective chirality, tilting their nematic orientation away from the ridges~[Fig.~\ref{Figure1}H (II) and (IV), chiral cells]. To separate the effects of ridge-induced confinement from those of chirality, we suppressed this collective rotation with latrunculin A (Lat A), an inhibitor of actin polymerization~\cite{wang2005differential,wan2011micropatterned,xu2026curvature}. We used a low concentration of \SI{100}{\nano M} to mildly perturb the actin cytoskeleton while preserving cell motility. At the single-cell level, Lat A treatment straightened cell trajectories and enhanced the directional correlation on both flat and ridge-patterned substrates, whereas no difference in migration speed was detected (figs.~\ref{fig:FigureS3} and~\ref{fig:FigureS4} and Supplementary note 2). At this concentration, Lat A suppressed collective chirality [Fig.~\ref{Figure1}H (I) and (III), achiral cells] without detectably impairing cell motility. We first used chirality-suppressed (Achiral) cell layers as the reference condition to examine ridge-guided alignment and defect positioning. The effects of collective chirality are addressed later by comparison with untreated (Chiral) layers.

\subsection*{Ridge confinement tunes the strength and kinetics of nematic alignment}

\begin{figure} 
	\centering
	\includegraphics[width=\linewidth]{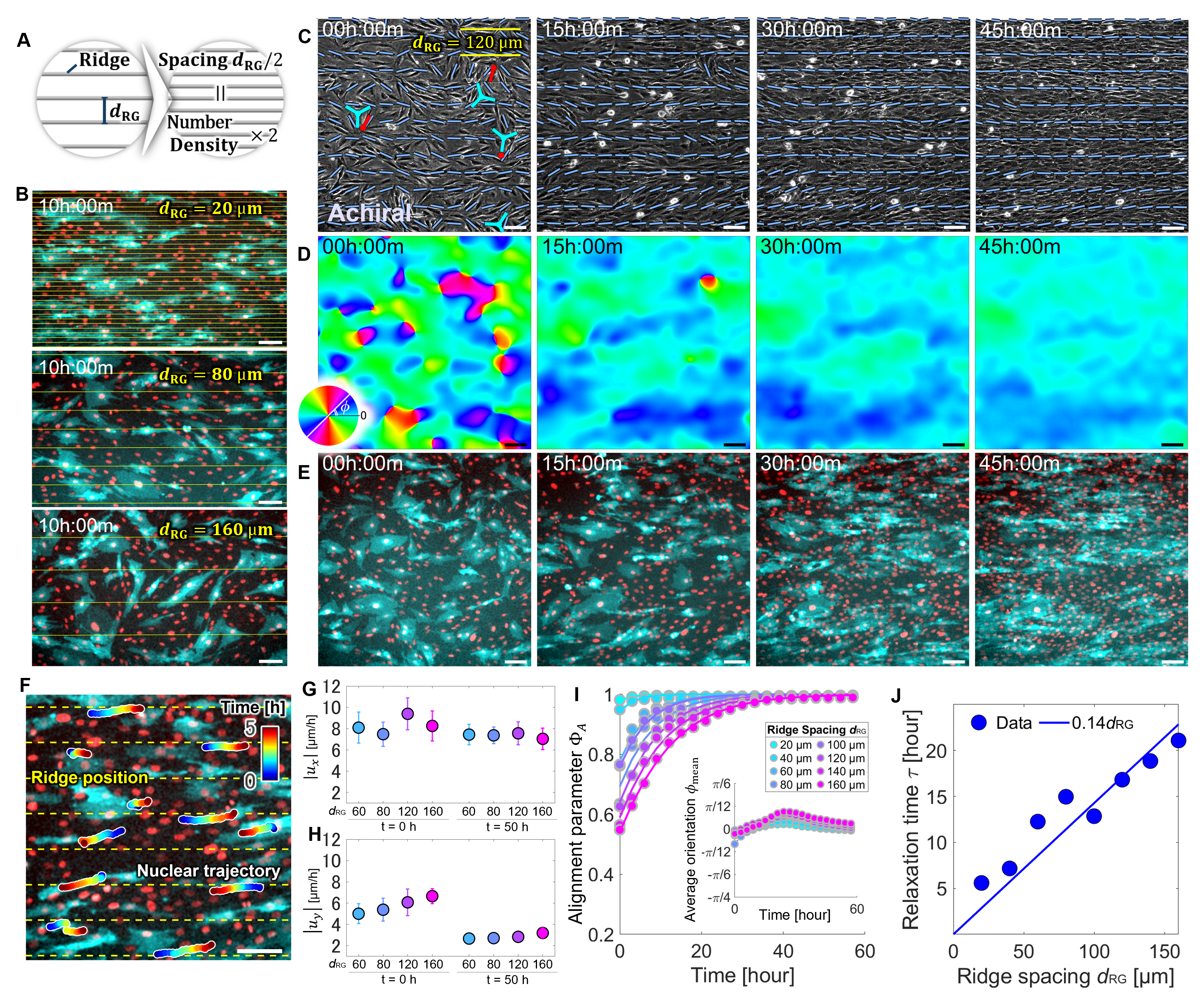} 
    \caption{\textbf{Ridge spacing controls the rate of nematic alignment in C2C12 cell layers.} \ytmm{(\textbf{A}) Schematic of parallel ridge patterns. Halving the ridge spacing $d_{\mathrm{RG}}$ doubles the number of ridges per unit width. (\textbf{B}) Representative fluorescence images of chirality-suppressed (achiral) cells $t=\SI{10}{\hour}$ after the onset of imaging with $d_\mathrm{RG}=20$, 80, and \SI{160}{\micro\meter} (top to bottom). Yellow lines indicate ridge positions. (\textbf{C} to \textbf{E}) Development of nematic alignment in achiral cell layers at $d_{\mathrm{RG}}=\SI{120}{\micro\meter}$, shown at $t=0$, 15, 30, and \SI{45}{\hour} after the onset of imaging (left to right). (C) Phase contrast images with local nematic directors overlaid in blue. Red and cyan symbols mark $+1/2$ and $-1/2$ defects, respectively. (D) Maps of the local orientation angle $\phi$ extracted from the phase contrast images in (C). The color wheel indicates orientation relative to the ridge direction. (E) Corresponding fluorescence images showing cell nuclei (red) and cell membranes (cyan), with membrane labeling in approximately 20\% of the cells.
    (\textbf{F}) Representative nuclear trajectories color-coded by elapsed time over \SI{5}{\hour}. Dashed yellow lines mark the ridges of $d_{\rm RG}=\SI{80}{\micro\meter}$. 
     (\textbf{G} and \textbf{H}) Mean magnitudes of the velocity components (G) parallel, $|u_x|$, and (H) perpendicular, $|u_y|$, to the ridges at $t=0$ and \SI{50}{\hour}, measured in \SI{40}{\micro\meter}-wide regions near the ridges for $d_\mathrm{RG}=60$ to \SI{160}{\micro\meter}. Data are means of three independent experiments, and error bars indicate standard deviations.
     (\textbf{I}) Time evolution of the nematic alignment parameter $\Phi_A=|\langle e^{2i\phi}\rangle|$ for $d_\mathrm{RG}=60$ to \SI{160}{\micro\meter}, averaged over three positions on the same substrate. Angle brackets denote a spatial average over a $\SI{1.3}{\milli\meter}\times\SI{1.3}{\milli\meter}$ observation area. The inset shows the mean director angle ${\phi}_{\rm mean}=\tfrac{1}{2}\arg\langle e^{2i\phi}\rangle$ relative to the ridges.} (\textbf{J}) Alignment relaxation time $\tau$ plotted against ridge spacing $d_\mathrm{RG}$. $\tau$ is obtained by fitting $\Phi_A(t)$ in (I) to $\tanh[(t+t_0)/\tau]$. Scale bars: \SI{100}{\micro\meter}.}
	\label{Figure2} 
\end{figure}

To establish ridge guidance as a tunable orientational constraint, we used parallel ridge patterns with a fixed direction ($x$-axis) while varying the ridge spacing, $d_{\rm RG}$, from \SI{20}{\micro\meter} to \SI{160}{\micro\meter} in \SI{20}{\micro\meter} increments (Fig. \ref{Figure2}A). Decreasing $d_{\rm RG}$ increases the density of ridge cues, providing a simple means of tuning the strength of contact-guided alignment. Representative fluorescence images, \ytmm{in which approximately 20\% of the cells were membrane-labeled to visualize individual cell shapes,} showed stronger alignment of the cell layer along the ridge direction as the ridge spacing was reduced (Fig.~\ref{Figure2}B). 

We then followed the dynamics of nematic ordering under this parallel ridge pattern in achiral cell layers. For a representative spacing of $d_{\rm RG}=\SI{120}{\micro\meter}$, the cellular orientations were initially disordered but progressively aligned along the ridge direction, accompanied by the elongation of the cells along the ridges (Fig. \ref{Figure2}, C--E, and movie S1). This geometrically tunable ordering kinetics provides a basis for defining the effective orientational constraint imposed by the ridge pattern.

Ridge guidance also shaped cell motion during the development of nematic order. Nuclear trajectories revealed predominantly bidirectional migration along the ridge direction~(Fig.~\ref{Figure2}F). We then decomposed the cell velocity into components parallel ($u_x$) and perpendicular ($u_y$) to the ridges and compared their magnitudes at the early ($t=\SI{0}{h}$) and late ($t=\SI{50}{h}$) stages of alignment. The \matsukiyoo{magnitude of the} parallel component, $|u_x|$, remained substantial at both stages and showed only a weak dependence on the ridge spacing $d_{\rm RG}$ from \SI{60}{\micro\meter} to \SI{160}{\micro\meter} (Fig.~\ref{Figure2}G). By contrast, the \matsukiyoo{magnitude of the} perpendicular component, $|u_y|$, was sensitive to the ridge spacing at the early stage, with smaller $d_{\rm RG}$ producing stronger suppression of transverse motion (Fig.~\ref{Figure2}H). At the late stage, $|u_y|$ was strongly suppressed for all ridge spacings and showed little dependence on $d_{\rm RG}$~(Fig.~\ref{Figure2}H). \ytmm{For each component, the difference between ridge-proximal and ridge-distal regions became negligible as nematic order developed (fig.~\ref{fig:FigureS5}), indicating that ridge guidance acts as a spatially homogeneous orientational constraint on the scale of the cell layer.}

To quantify the effect of ridge spacing on the development of nematic order, we calculated the nematic alignment parameter
$\Phi_A=|\langle e^{2i\phi}\rangle|$, where $\Phi_A=0$ corresponds to a disordered state and $\Phi_A=1$ to perfect nematic order. For all ridge spacings, $\Phi_A$ increased toward a  highly aligned state, but the ordering kinetics depended on
$d_{\rm RG}$, with denser ridge patterns producing faster
alignment (Fig.~\ref{Figure2}I from phase contrast images, fig. \ref{fig:FigureS6} from fluorescence images of membrane-labeled cells). We characterized these kinetics by fitting the temporal evolution of $\Phi_A$ to $\Phi_A=\tanh[(t+t_0)/\tau]$, where $\tau$ is the relaxation time and $t_0$ accounts for the initial degree of alignment  \ytmm{(Materials and Methods)}. The relaxation time increased linearly with the ridge spacing as $\tau\approx 0.14\,d_{\rm RG}$ (Fig.~\ref{Figure2}J), demonstrating that closely spaced ridges drive the cell layer more rapidly toward the uniformly aligned state.

\ytmm{Because cell proliferation increases cell density during these measurements, this linear scaling could also reflect density-dependent ordering. To test this possibility, we inhibited cell division with mitomycin~C in chirality-suppressed layers seeded at two densities. The relaxation time remained proportional to $d_{\rm RG}$ in both cases, with $\tau\approx 0.47\,d_{\rm RG}$ at low density and $\tau\approx 0.22\,d_{\rm RG}$ at high density ($\tau$ in hours and $d_{\rm RG}$ in micrometers; fig.~\ref{fig:FigureS11} and Supplementary note 3), compared with $\tau\approx 0.14\,d_{\rm RG}$ in proliferating layers. Cell density thus changes the rate of alignment but not its linear dependence on $d_{\rm RG}$. These results establish the ridge spacing as a control parameter that linearly tunes the relaxation time of contact-guided alignment.}

\subsection*{Ridge confinement draws $-1/2$ defects inward from their passive positions}

\begin{figure} 
	\centering
	\includegraphics[width=0.9\linewidth]{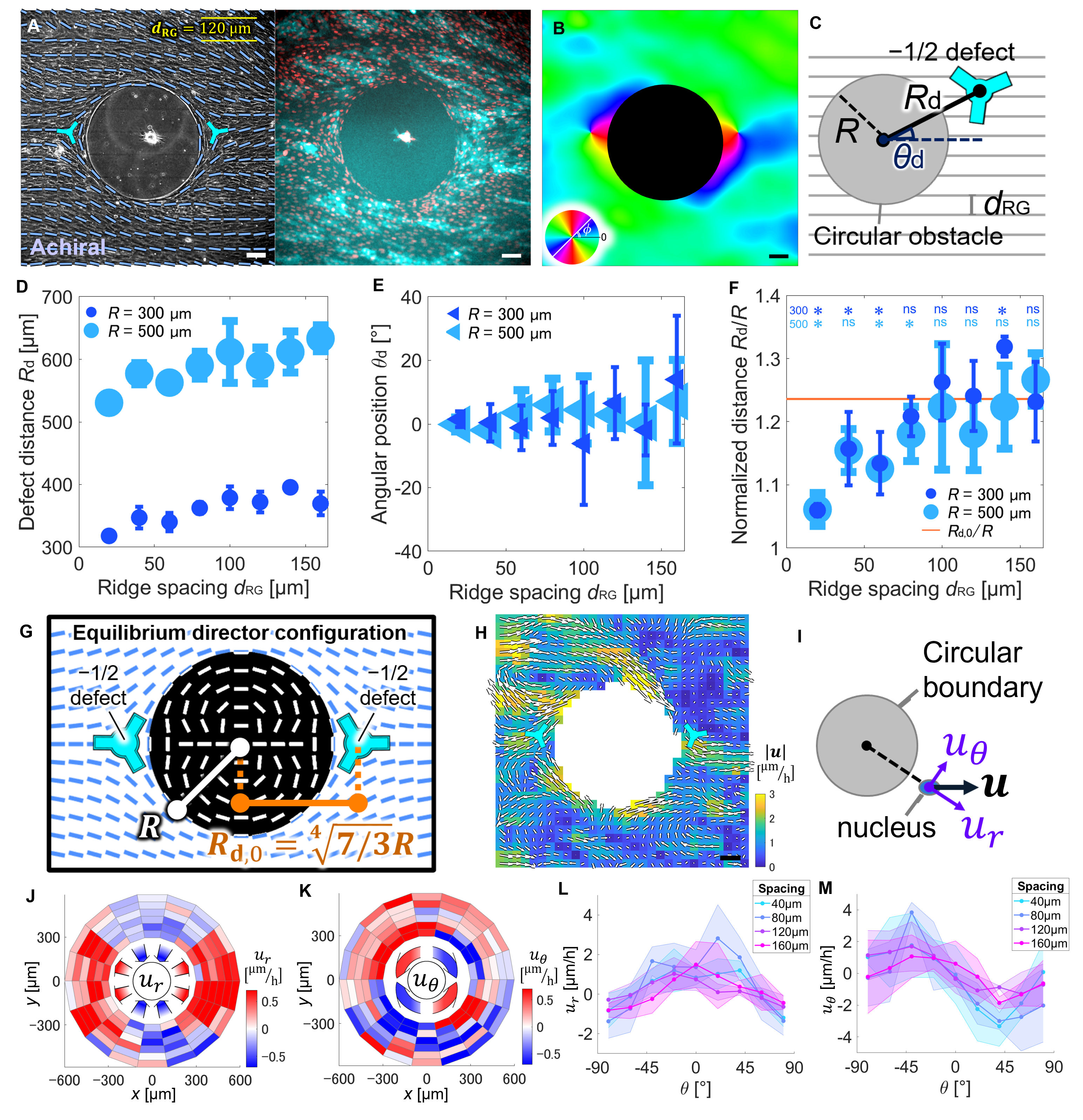} 
    \caption{\textbf{Ridge confinement controls $-1/2$ defect positions relative to a passive nematic reference.}
    (\textbf{A}) Representative phase contrast (left) and fluorescence (right) images of chirality-suppressed (achiral) cells around a circular obstacle ($R=\SI{300}{\micro\meter}$) on parallel ridges ($d_{\rm RG}=\SI{120}{\micro\meter}$). Nuclei are shown in red and membranes in cyan. 
    (\textbf{B}) Corresponding orientation field $\phi$. (\textbf{C}) Definition of the radial defect distance $R_{\rm d}$ and angular position $\theta_{\rm d}$ relative to the obstacle center and ridge direction\matsukiyoo{, respectively}.
    (\textbf{D} to \textbf{F}) $R_{\mathrm{d}}$ (D), $\theta_{\mathrm{d}}$ (E), and normalized distance $R_{\mathrm{d}}/R$ (F) versus ridge spacing $d_{\mathrm{RG}}$ for $R=\SI{300}{\micro\meter}$ (dark blue) and \SI{500}{\micro\meter} (light blue). \ytmm{Defect positions were measured at $t=\SI{50}{\hour}$.} Data are from three independent experiments per condition, and error bars indicate standard deviations. In (F), the horizontal line marks the passive equilibrium value $R_{\mathrm{d},0}/R=\sqrt[4]{7/3}$, and each condition was compared with this value using a two-sided one-sample Student's $t$-test ($*P<0.05$; ns, not significant).
    (\textbf{G}) Equilibrium director configuration for the passive reference in ({F}). The two $-1/2$ defects lie on opposite sides of the obstacle at a distance $R_{\mathrm{d},0}$ from its center. 
    (\textbf{H}) Cell velocity field $\bm{u}$ (arrows) and speed $|\bm{u}|$ (color map) measured by particle tracking velocimetry (PTV) of cell nuclei for $R=\SI{300}{\micro\meter}$ and $d_{\mathrm{RG}}=\SI{60}{\micro\meter}$.
    (\textbf{I}) Decomposition of $\bm{u}$ into radial ($u_r$) and azimuthal ($u_\theta$) components in polar coordinates centered on the obstacle.
    (\textbf{J} and \textbf{K}) Spatial maps of the radial velocity $u_r$ ({J}) and azimuthal velocity $u_\theta$ ({K}) at $R=\SI{300}{\micro\meter}$ and $d_{\mathrm{RG}}=\SI{60}{\micro\meter}$. Velocities were averaged over \SI{15}{\hour} in bins of radial width \SI{50}{\micro\meter} and angular width $20^\circ$. 
    (\textbf{L} and \textbf{M}) Angular profiles of $u_r$ ({L}) and $u_\theta$ ({M}). Velocities were averaged over a \SI{100}{\micro\meter} region near the obstacle edge, with $\theta=0$ along the ridge direction. Data are from three independent experiments per condition, and \ytmm{shaded regions} indicate standard deviations. Scale bars: \SI{100}{\micro\meter}.}	
    \label{Figure3} 
\end{figure}

To introduce $-1/2$ topological defects into the ridge-aligned cell layer, we embedded a circular nonadhesive obstacle of radius $R=300$ or \SI{500}{\micro\meter} within the parallel ridges~(Fig. \ref{Figure3}A). Cells produced a pair of $-1/2$ defects on opposite sides of the obstacle while retaining the ridge-guided alignment away from the boundary (Fig. \ref{Figure3}B and movie S2).

We next analyzed the position of the induced $-1/2$ defects by measuring the radial distance $R_{\rm d}$ from the center of the obstacle and the angular position $\theta_{\rm d}$ relative to the ridge direction (Fig.~\ref{Figure3}C). For both obstacle radii, the $-1/2$ defects tended to lie farther from the center as the ridge spacing $d_{\rm RG}$ increased (Fig.~\ref{Figure3}D). In contrast, their angular positions remained centered near the ridge direction over the entire range of $d_{\rm RG}$, indicating that the defect pair remained preferentially aligned with the imposed direction (Fig.~\ref{Figure3}E). When normalized by the obstacle radius, the radial distances for the two radii, $R_d/R$, followed a common dependence on $d_{\rm RG}$ (Fig.~\ref{Figure3}F). At small $d_{\rm RG}$, where ridge confinement is strong, the defects were located close to the obstacle boundary, with $R_{\rm d}/R\approx 1.05$ at $d_{\rm RG}=\SI{20}{\micro\meter}$. As $d_{\rm RG}$ increased, $R_{\rm d}/R$ increased and then leveled off at $\approx 1.2-1.3$ for $d_{\rm RG}\geq\SI{100}{\micro\meter}$. Defect positions thus depend systematically on ridge confinement, but this trend alone does not reveal which contributions shift the defects. Identifying them requires a reference position expected in the absence of ridge confinement and cellular activity, which liquid-crystal theory provides.

We obtained this passive reference from the equilibrium director configuration of a nematic liquid crystal around the obstacle with tangential anchoring (Fig.~\ref{Figure3}G)\cite{fukuda2001director,tasinkevych2002colloidal}. As will be discussed in more detail later, we can calculate the equilibrium value of $R_{\mathrm{d}}$ ($\equiv R_{\mathrm{d},0}$)
by imposing balance of the Coulomb-like force between both physical and image defects~\cite{fukuda2001director,matsukiyo2026defect}, which yields
\begin{equation}
\label{nematicvalue}
    R_\mathrm{d,0}=\sqrt[4]{7/3}\,R.
\end{equation}

The normalized passive position $R_{\mathrm{d},0}/R=\sqrt[4]{7/3}\simeq1.236$ is independent of the obstacle radius $R$, providing a quantitative reference for assessing the effects of ridge-induced orientational confinement and collective cell motion on defect positioning. The measured $R_{\mathrm{d}}/R$ for the two radii ($R=300$ and \SI{500}{\micro\meter}) overlapped within experimental error (Fig.~\ref{Figure3}F), allowing direct comparison with this liquid-crystal reference. \ytmm{At small ridge spacings ($d_{\rm RG}\leq\SI{80}{\micro\meter}$), the defects were shifted inward from the passive position in most cases. At large ridge spacings ($d_{\rm RG}\geq\SI{100}{\micro\meter}$), $R_{\rm d}/R$ was distributed around $R_{\rm d,0}/R$ and did not differ significantly from it, except at $d_{\rm RG}=\SI{140}{\micro\meter}$ and $R=\SI{300}{\micro\meter}$, where the defects lay $\approx 0.08R$ outside the passive position ($P<0.05$; Fig.~\ref{Figure3}F). Under weak ridge confinement, the $-1/2$ defects thus settled near, or modestly outside, their passive liquid-crystal positions.}

Unlike a passive liquid crystal, the cell layer moves collectively, and this motion could also displace the defects. Because the direction of collective motion around the obstacle is not evident from cell orientation alone, we measured it by tracking cell nuclei. Cells moved outward where the ridges met the obstacle approximately normally and inward where the ridges ran tangentially along the boundary, generating a bipolar flow around the obstacle (Fig.~\ref{Figure3}H). Decomposing the velocity $\bm u$ into radial ($u_r$) and azimuthal ($u_\theta$) components (Fig.~\ref{Figure3}I) revealed outward radial flow on the defect-bearing sides and tangential flow connecting the inward and outward sectors (Fig.~\ref{Figure3}, J and K). Collective motion is thus expected to push the defects away from the obstacle.

\ytmm{The magnitude of this outward effect, however, is small. On the defect-bearing sides, the radial speed was $u_r\approx 0.8$--\SI{1.5}{\micro\meter\per\hour}, and the angular profiles of both velocity components were similar for ridge spacings $d_{\rm RG}=40$, 80, 120, and \SI{160}{\micro\meter} (Fig.~\ref{Figure3}, L and M). Over the relaxation time ($\tau\approx\SI{20}{\hour}$ at $d_{\rm RG}=\SI{160}{\micro\meter}$), this flow would displace a defect outward by at most $\approx\SI{30}{\micro\meter}$, or $\approx 0.1R$ for $R=\SI{300}{\micro\meter}$, if elastic restoring forces were neglected. This estimate is consistent with the defects remaining close to their passive position at large $d_{\rm RG}$ (Fig.~\ref{Figure3}F). At small $d_{\rm RG}$, by contrast, the defects shifted inward by up to $\approx 0.18R$, in the direction opposite to the flow, even though the flow itself depended little on $d_{\rm RG}$. The inward shift therefore points to another contribution that strengthens as the ridge spacing decreases.}

\subsection*{A ridge coupling accounts for both alignment kinetics and defect displacement}

\ytmm{These experiments suggest that the inward shift of the $-1/2$ defects arises from ridge guidance rather than from collective flow. Defect positions thus contain information about competing mechanical contributions that is not apparent from cell motion alone, and extracting this information requires a model in which each contribution can be varied separately.} To address this point, we constructed a continuum nematic model incorporating the orientational confinement imposed by the ridge pattern. The model contains three essential ingredients: the dynamics of the nematic orientational field, an externally imposed ridge-alignment term, and collective flow generated by active nematic stresses. The orientational state of the achiral cell layer is described by the \matsukiyo{two-dimensional} tensor order parameter $\bm{Q}=S(2\bm{n}\bm{n}-\bm{1})$, where $S$ is the scalar order parameter, $\bm{n}$ is the director and $\bm{1}$ is the unit tensor, whereas the collective motion is represented by the velocity field $\bm{u}$. The time evolution of $\bm{Q}$ is described by the Beris--Edwards (BE) equation \cite{angheluta2021role} supplemented by a ridge-guidance term $\bm{f}_{\rm RG}$,
\begin{equation}
    \label{EdwardsBerisEq_maintext}
		\frac{{\mathrm D}\bm{Q}}{{\mathrm D}t}
		= \lambda\bm{E} + \bm{Q}\cdot\bm{\Omega} - \bm{\Omega}\cdot\bm{Q} + \frac{1}{\gamma}
		\left[ K\bm{\nabla}^2\bm{Q} + g\left\{ 1 - {\rm{tr}}\left( \bm{Q}^2 \right)\right\}\bm{Q}
		+ \bm{f}_{\rm RG}
		\right].
\end{equation}
Here,  $\bm{E}=\frac{1}{2}\left\{\nabla\bm{u}+(\nabla\bm{u})^T - (\bm{\nabla}\cdot\bm{u})\bm{1}\right\}$
and $\bm{\Omega}=\frac{1}{2}\left\{\nabla\bm{u}-(\nabla\bm{u})^T\right\}$
are the symmetric strain-rate and antisymmetric vorticity tensors,
respectively, and $\lambda$ is the flow-alignment parameter.
The term $\lambda\bm{E}$ describes the reorientation of the nematic
field by the local strain, whereas
$\bm{Q}\cdot\bm{\Omega}-\bm{\Omega}\cdot\bm{Q}$ accounts for the
corotation of the nematic director with the local fluid rotation.
The term $(K/\gamma)\nabla^2\bm{Q}$ represents the elastic relaxation of spatial distortions, while $(g/\gamma)\{1-{\rm tr}(\bm{Q}^2)\}\bm{Q}$ describes local relaxation of the magnitude of nematic order toward its equilibrium. $K$, $g$\matsukiyoo{,} and $\gamma$ are, respectively, the elastic constant, the strength of the nematic ordering and the rotational \matsukiyoo{viscosity}. The final term, $\bm{f}_{\rm RG}$, represents the externally imposed orientational constraint generated by the ridge pattern, and is defined by
\begin{equation}
    \label{EdwardsBerisEq_ridge_term}
    \bm{f}_{\rm RG} = c_{\rm RG}
    \left(
    \bm{e}_{\rm RG}\bm{e}_{\rm RG}
    -\frac{\bm{1}}{2}
    \right),
\end{equation}
where $\bm{e}_{\rm RG}$ is the unit vector along the ridge direction and $c_{\rm RG}$ sets the strength of the orientational confinement.
Note that \ytmm{once nematic order was established, cell migration remained head–tail symmetric on the length scale relevant to defect positioning (fig. \ref{fig:FigureS7}), supporting the description of the cell layer as an active nematic in the continuum model.}


The ridge-guidance term in Eq. (\ref{EdwardsBerisEq_ridge_term}) is derived from the functional derivative of the free energy $-\int {\rm d}V c_{\rm RG}\bm{e}_{\rm RG}\cdot\bm{Q}\cdot\bm{e}_{\rm RG}$, which is minimized when $\bm{n}$ is parallel to $\bm{e}_{\rm RG}$. Thus, this term in Eq. (\ref{EdwardsBerisEq_ridge_term}) \matsukiyoo{aligns the director with the ridge direction}. \ytmm{An analytical calculation based on Eqs.~(\ref{EdwardsBerisEq_maintext}) and (\ref{EdwardsBerisEq_ridge_term}) predicts that the relaxation time of the ridge-induced alignment is proportional to $\gamma/c_{\rm RG}$ \matsukiyoo{(Materials and Methods)}. Experimentally, we found that the corresponding relaxation time $\tau$ was \matsukiyoo{proportional} to the ridge spacing $d_{\rm RG}$ (Fig.~\ref{Figure2}J).} \ytmm{Motivated by these scaling relations, we use $1/c_{\rm RG}$ as the model counterpart of the ridge spacing $d_{\rm RG}$, assuming the phenomenological mapping $c_{\rm RG}\propto 1/d_{\rm RG}$.} 

\matsukiyo{The velocity field $\bm{u}$ is determined by the Stokes equation under the compressible but constant-density limit \cite{angheluta2021role,matsukiyo2026defect,pokawanvit2022active,srivastava2016negative},}
\begin{equation}
    \label{NSEqNondim_maintext}
    0=-\bm{u} +\eta\bm{\nabla}^2\bm{u} -\zeta\bm{\nabla}\cdot\bm{Q},
\end{equation}
where the first term \matsukiyoo{in the right hand side} represents frictional drag against the substrate, the second term represents viscous momentum transport, and the last term represents the active force arising from spatial variations of the nematic order.
\matsukiyo{
$\eta$ and $\zeta$ are, respectively, the viscosity and the activity (coefficient of the active stress $\bm{\sigma}^{\rm a}=-\zeta\bm{Q}$), divided by the friction coefficient. We used $\zeta<0$ to represent contractile active stress for C2C12 cells~\cite{duclos2017topological,kawaguchi2017topological}.
} 

\matsukiyoo{For numerical simulations, Eqs. (\ref{EdwardsBerisEq_maintext})-(\ref{NSEqNondim_maintext}) are non-dimensionalized by the nematic correlation length $l_{\mathrm{N}} = \sqrt{K/g}$ and the nematic relaxation time $\tau_{\mathrm{N}}=\gamma/g$, whereas we present the simulation results in the experimental unit to facilitate comparison with experimental results.} 
\matsukiyoo{Details of the model, its numerical implementation, and parameter values are provided in Materials and Methods and Table \ref{table:parameters_common} to \ref{table:parameters_polar}}.


\begin{figure} 
	\centering
	\includegraphics[width=0.8\linewidth]{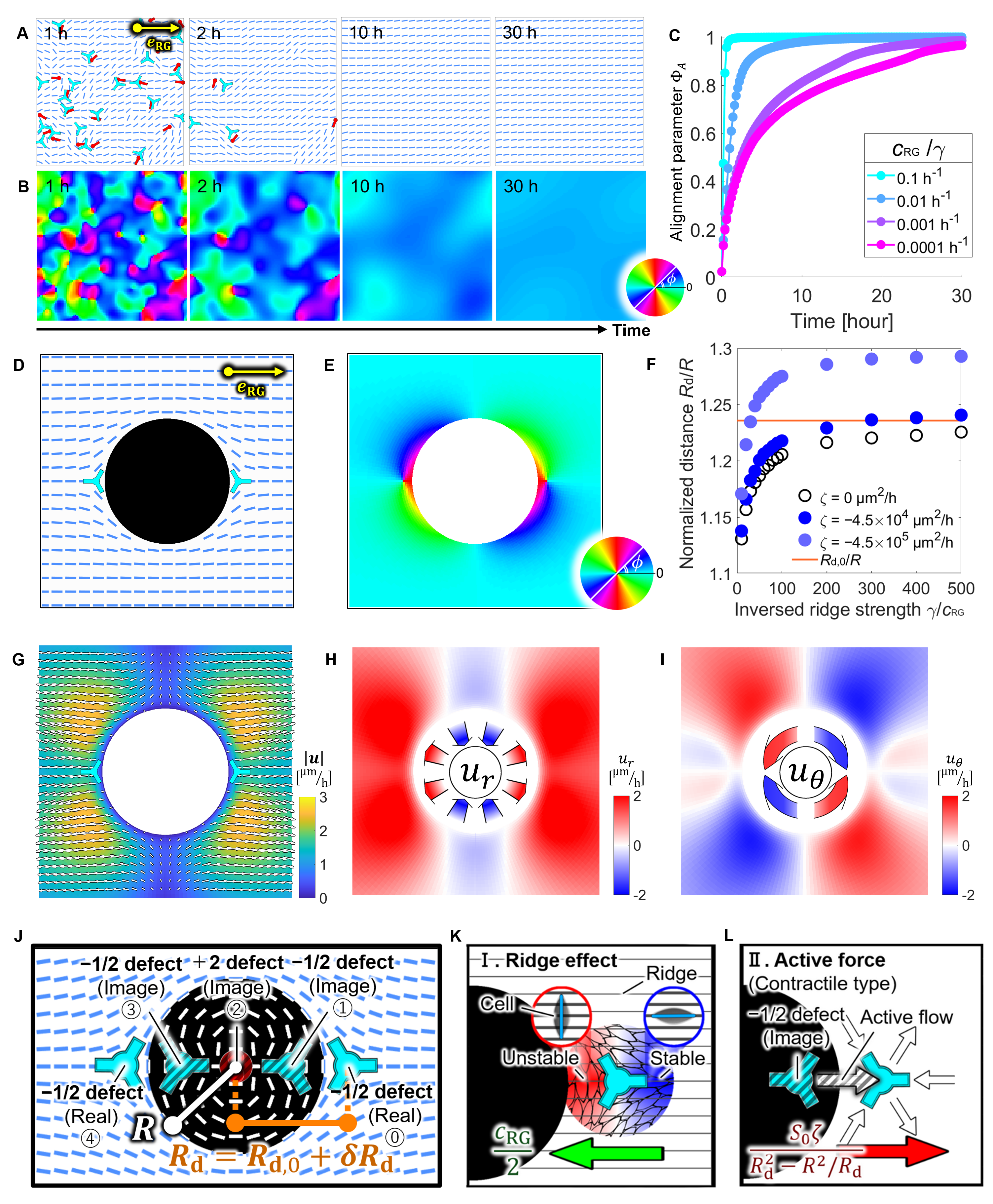}
    \caption{
    \textbf{A continuum nematic model reveals opposing effects of ridge guidance and contractile flow on defect positions.}
    \ytmm{(\textbf{A} and \textbf{B}) Ridge-guided alignment of an initially disordered nematic field without an obstacle. ({A}) Director field (blue) at successive times (left to right). The yellow arrow indicates the ridge direction $\bm{e}_{\mathrm{RG}}$. ({B}) Corresponding maps of the orientation angle $\phi$ against the ridges. \matsukiyoo{$c_{\mathrm{RG}}/\gamma=0.01$ \SI{}{\hour^{-1}} for ({A}) and ({B}).} (\textbf{C}) Time evolution of the alignment parameter $\Phi_A$ for different ridge coupling strengths $c_{\mathrm{RG}}$.} (\textbf{D} and \textbf{E}) \matsukiyo{Stationary orientational field (\matsukiyoo{$t=1000$ \SI{}{\hour}}) around a circular obstacle with tangential anchoring.} ({D}) Director field with two $-1/2$ defects and ({E}) map of $\phi$. (\textbf{F}) $R_{\mathrm{d}}/R$ versus \matsukiyoo{$\gamma/c_{\mathrm{RG}}$} for $\zeta=\SI{0}{\micro\meter^2\per\hour}$, \matsukiyoo{$-4.5\times10^4$\SI{}{\micro\meter^2\per\hour} (the value determined by the experimental data), and $-4.5\times10^5$\SI{}{\micro\meter^2\per\hour}}. Horizontal line marks the passive reference $R_{\mathrm{d},0}/R=\sqrt[4]{7/3}$.
    (\textbf{G}) Velocity field under contractile active stress. Color map indicates the magnitude of velocity $|\bm{u}|$. (\textbf{H}) Radial component \matsukiyoo{($u_r$)} and (\textbf{I}) azimuthal component \matsukiyoo{($u_{\theta}$)} of the velocity field in ({G}). Red and blue indicate positive and negative values, respectively. \matsukiyoo{$c_{\mathrm{RG}}/\gamma=0.1$ \SI{}{\hour^{-1}} for ({D}), ({E}), ({G}) and ({H}).}
    (\textbf{J} to \textbf{L}) Schematics of the force-balance rule.
    ({J}) Physical $-1/2$ defects outside the obstacle and image defects inside it (two $-1/2$ defects and a central $+2$ defect).
    $\delta R_{\mathrm{d}}$ is the deviation from $R_{\mathrm{d},0}$.
    ({K}) Ridge-induced confinement shifts the $-1/2$ physical defect toward the obstacle (green arrow).
    ({L}) Contractile flow driven by the $-1/2$ image defect shifts the $-1/2$ physical defects away from the obstacle (red arrow).
    }
	\label{fig:Figure4} 
\end{figure}

We first performed simulations under the periodic boundary condition without an obstacle. Starting from a \matsukiyoo{random orientation field}, the director field progressively reorganized through defect annihilation and relaxed toward uniform alignment along the imposed ridge direction (Fig. \ref{fig:Figure4}, A and B, \matsukiyoo{and movie S3}). Increasing $c_{\rm RG}$ accelerated the development of nematic order and reduced the relaxation time toward the aligned state (Fig. \ref{fig:Figure4}C), reproducing the experimentally observed faster ordering on denser ridge patterns. 

We then asked whether the same ridge coupling accounts for the shift of the $-1/2$ defects around the circular obstacle of radius $R$. Introducing the obstacle with tangential anchoring into the uniformly aligned nematic field generated a pair of $-1/2$ defects on opposite sides of the obstacle (Fig.~\ref{fig:Figure4}, D and E). Their stationary positions varied systematically with $c_{\rm RG}$. Stronger ridge coupling (small $\gamma/c_{\rm RG}$) displaced the defects toward the obstacle, whereas in the weak-confinement regime (large $\gamma/c_{\rm RG}$) their positions approached the passive nematic reference, $R_{\rm d,0}/R=\sqrt[4]{7/3}$ (Fig.~\ref{fig:Figure4}F). To identify the origin of this shift, we examined the contributions of active flow and ridge confinement in turn.

Active flow displaced the defects outward, but only by $\approx 0.02R$ at the value of $\zeta$ estimated from the experimental data (Fig.~\ref{fig:Figure4}F, $\zeta=-4.5\times10^4$\SI{}{\micro\meter^2\per\hour}). The simulated flow field around the obstacle exhibited outward motion along the two defect-bearing sides and inward motion along the orthogonal direction (Fig.~\ref{fig:Figure4}G). Decomposition of the velocity field into radial and azimuthal components, $u_r$ and $u_\theta$ (Fig.~\ref{fig:Figure4}, H and I), reproduced the bipolar flow symmetry observed experimentally (Fig.~\ref{Figure3}, J and K). At a given ridge coupling strength, a tenfold increase in the contractile activity increased $R_{\rm d}/R$ (Fig.~\ref{fig:Figure4}F, $\zeta=-4.5\times10^5$\SI{}{\micro\meter^2\per\hour}) and, under weak ridge confinement, displaced the defects beyond the passive reference (movie S4). Active flow thus acts as a weak outward correction but cannot account for the inward shift.

The inward shift instead originates from ridge confinement (Fig.~\ref{fig:Figure4}, J and K). Even without activity ($\zeta=0$), strong ridge coupling displaced the defects inward by $\approx 0.1R$ from the passive position (Fig.~\ref{fig:Figure4}F), a shift several times larger than the outward shift caused by active flow. In the region between each defect and the obstacle, the director is substantially tilted away from the ridge direction and incurs an additional orientational cost under ridge guidance. Increasing $c_{\rm RG}$ reduces this misaligned region, thereby drawing the defect toward the obstacle against the weak outward effect of active flow (Fig.~\ref{fig:Figure4}, K and L). Thus, the same ridge-induced orientational confinement that controls the kinetics of nematic ordering also governs the inward displacement of the defects, accounting for the shift observed experimentally at small $d_{\rm RG}$.

\subsection*{A force-balance rule reads ridge and active forces from defect displacement}

\ytmm{The numerical results reproduce the defect displacement but do not provide an explicit relation among nematic elasticity, ridge-induced confinement, and active flow, whose effects are intertwined in the defect position. To decompose these effects analytically, we generalize the liquid-crystal reference to active nematics using the Halperin--Mazenko (HM) formalism, which relates the motion of a topological defect to the local evolution of the order parameter}~\cite{liu1992defect,mazenko1997vortex,mazenko2001defect,angheluta2021role,schimming2024analytical,matsukiyo2026defect}.

\matsukiyo{
The director profile with two $-1/2$ physical defects outside the circular obstacle can be modeled by introducing three image defects inside the obstacle (Fig. \ref{fig:Figure4}J). For the following calculation, we assign the integer labels $j=0, 1, 2, 3$ and $4$ to those five defects \matsukiyoo{as shown in Fig. \ref{fig:Figure4}J}.
}
\matsukiyo{The complex nematic order parameter $\psi$ is defined by \matsukiyoo{$\psi\equiv Q_{xx}+iQ_{xy} = Se^{2i\phi}$}, where $\phi$ is the local nematic orientation between the director $\bm{n}$ and the $x$ axis ($\bm{n}=(\cos\phi, \sin\phi)^{T}$). According to the HM formalism, the complex velocity of the $j$-th defect $v_j\equiv (\bm{v}_{j})_x + i(\bm{v}_{j})_{y}$ is given by~\cite{angheluta2021role,schimming2026structure}}
\begin{equation}
\label{hm_formula_maintext}
    v_j=\left.\frac{
    -\bar{\partial}\bar{\psi}\partial_{t}\psi + \bar{\partial}\psi\partial_{t}\bar{\psi}
    }{
    \partial\psi\bar{\partial}\bar{\psi} - \partial\bar{\psi}\bar{\partial}\psi
    }\right|_{z=z_j},
\end{equation}
where $z=x+iy$ is the complex spatial coordinate,
$\bar{\psi}$ represents the complex conjugate of $\psi$, and $\partial\equiv\partial/\partial z$ and
$\bar{\partial}\equiv\partial/\partial\bar{z}$
denote the complex spatial derivatives.
Eq.~\eqref{hm_formula_maintext} expresses the instantaneous motion of the $j$-th defect core at $z=z_j$ from the local dynamics of the nematic field, providing a direct connection between orientational dynamics and
individual defect motion. 

We apply this relation to the two $-1/2$ physical defects surrounding the obstacle. By symmetry, it is sufficient to consider one of these defects, labeled $j=0$~(Fig.~\ref{fig:Figure4}J). \matsukiyoo{The stationary condition is given by $v_{0}=0$, which expresses the balance of all forces acting on the defect.}
To express $v_{0}$ as a function of defect positions, we first eliminate the time derivatives of $\psi$ in Eq.~\eqref{hm_formula_maintext} using the Beris--Edwards equation Eq.~\eqref{EdwardsBerisEq_maintext}, rewritten in terms of $\psi$ and the complex flow field $u=u_x + i u_y$.
\matsukiyo{
We evaluate the spatial derivatives of $\psi$ and $\bar{\psi}$ using the orientational field $\phi=(i/2)\sum_{j=0}^{4}q_{j}\log[(\overline{z-z_j})/(z-z_j)]$, which minimizes the Frank elastic free energy.
}
\matsukiyoo{
The two physical defects are located at $z_0=R_{\mathrm d}$ and $z_4=-R_{\mathrm d}$, while their image defects are located at $z_1=R^2/R_{\mathrm d}$ and $z_3=-R^2/R_{\mathrm d}$. The topological charge of each of these four defects is $-1/2$; $q_{0}=q_{1}=q_{3}=q_{4}=-1/2$. A central singularity is placed at $z_2=0$, with topological charges $q_{2}=+2$ (Fig.~\ref{fig:Figure4}J).
}
Under these conditions, Eq. (\ref{hm_formula_maintext})
for the physical defect $j=0$ reduces to
\begin{equation}
    \label{force_balance_achiral_1}
    v_{0}=\left.\left(+8i\bar{\partial}\tilde{\phi}+u-\lambda\partial\bar{u}\right)\right|_{z=z_0}
    -\frac{c_{\mathrm{RG}}}{2},
\end{equation}
where $\tilde{\phi}$ represents the orientational field excluding the singular contribution of the physical defect $j=0$.
\matsukiyoo{Eq. (\ref{force_balance_achiral_1}) is the dimensionless expression rescaled by the nematic correlation length $l_\mathrm{N}$ and the nematic relaxation time $\tau_\mathrm{N}$. The subsequent equations Eqs. (\ref{force_balance_achiral})-(\ref{force_balance_first_order_chiral}) are nondimensionalized in the same manner. For simplicity, we retain the same symbols for the corresponding dimensionless variables and parameters throughout the following discussion.}
The terms on the right-hand side of Eq.~\eqref{force_balance_achiral_1} represent, respectively, the elastic interactions with the other defects ($8i\bar{\partial}\tilde{\phi}$), the effects of the flow at the defect core ($u-\lambda\partial\bar{u}$), and the ridge-alignment field ($-c_{\mathrm{RG}}/2$). To turn $v_0=0$ into an equation for $R_{\mathrm{d}}$, it therefore remains to express the flow at the defect core in terms of $R_{\mathrm{d}}$.

\matsukiyo{
\matsukiyoo{To obtain a tractable analytical estimate of the active contribution, we consider the friction-dominated limit by neglecting the viscous term in Eq.~(\ref{NSEqNondim_maintext}).}
Because the flow generated by the physical defect $j=0$ vanishes at its own core and the effects from more distant defects are weaker, we approximate the flow at $z=z_0$ by the contribution of the nearest image defect, $j=1$~\cite{matsukiyo2026defect}. \matsukiyoo{Under the assumption that the defect $j=1$ has threefold-symmetric shape, we can calculate the flow around it to obtain the flow at $z=z_{0}$, $\left.u\right|_{z=z_{0}}=-\zeta S_{0}/(R_{\mathrm{d}}-R^{2}/R_{\mathrm{d}})$,} where $S_0$ is the maximum value of $S$~(\matsukiyoo{Supplementary note 4}).} 

Substituting $\tilde{\phi}$ and $\left.u\right|_{z=z_{0}}$ into Eq. (\ref{force_balance_achiral_1}), neglecting the spatial derivative of $u$, and imposing the stationary condition $v_{0}=0$, we obtain the force-balance rule as
\begin{equation}
\label{force_balance_achiral}
    -4\left(
\frac{-1/2}{R_\mathrm{d} - R^2/R_\mathrm{d}}
+\frac{+2}{R_\mathrm{d}}
+\frac{-1/2}{R_\mathrm{d} + R^2/R_\mathrm{d}}
+\frac{-1/2}{2R_\mathrm{d}}
\right)
-\frac{S_0 \zeta}{R_\mathrm{d} - R^2/R_\mathrm{d}}
- \frac{c_{\rm RG}}{2}
=0.
\end{equation}
This stationary condition separates the physical contributions to defect positioning. The first term represents the elastic interactions among the defects, which determine the passive nematic equilibrium configuration. The second term, $-S_0\zeta/(R_{\rm d}-R^2/R_{\rm d})$, represents the correction produced by the activity-induced flow. The final term, $-c_{\mathrm{RG}}/2$, arises from the ridge-alignment field. To separate the effects of these contributions on the passive equilibrium position, we expand Eq.~\eqref{force_balance_achiral} to first order in the displacement $\delta R_{\rm d}\equiv R_{\rm d}-R_{\rm d,0}$, which gives the normalized defect position as
\begin{equation}
\label{force_balance_first_order}
\begin{aligned}
\frac{R_{\mathrm d}}{R} = \frac{R_{\mathrm{d},0}}{R} + \frac{\delta R_{\mathrm{d}}}{R}\simeq
\underbrace{
\sqrt[4]{\frac{7}{3}}
}_{\substack{\text{Passive}\\\text{nematic}\\\text{reference}}}
+
\underbrace{
\frac{
\sqrt[4]{3}\sqrt[4]{7}^{3}+\sqrt[4]{3}^{3}\sqrt[4]{7}
}{
12\sqrt{21}
}S_0|\zeta|
}_{\substack{\text{Contractile }\text{active flow}}}
\underbrace{
-\frac{c_{\rm RG}R}{6\sqrt{21}}
}_{\substack{\text{Ridge-}\\\text{induced}\\\text{confinement}}}.
\end{aligned}
\end{equation}
This expression reveals two competing mechanisms that shift the defects away from their passive
equilibrium positions. Ridge-induced orientational confinement drives the defects toward the obstacle (Fig.~\ref{fig:Figure4}K),
whereas contractile active flow produces an opposing outward displacement (Fig.~\ref{fig:Figure4}L). Numerical solutions confirmed that the first-order expression in Eq.~\eqref{force_balance_first_order} reproduces the inward shift with increasing $c_{\mathrm{RG}}$ and the outward shift with increasing $|\zeta|$ in the weak-perturbation regime (fig. \ref{fig:calc_result_force_balance} and \ytmm{Supplementary note \matsukiyoo{4}}). The size dependence implied by the ridge-induced confinement term is addressed in the Discussion. Consistent with the experimentally observed trends, the force-balance rule provides a physical rule for interpreting deviations \matsukiyo{of the defect position in living cell layers from the passive liquid-crystal reference.}

\subsection*{Collective chiral rotation relaxes ridge-induced orientational confinement}

\begin{figure} 
	\centering
    \includegraphics[width=0.9\linewidth]{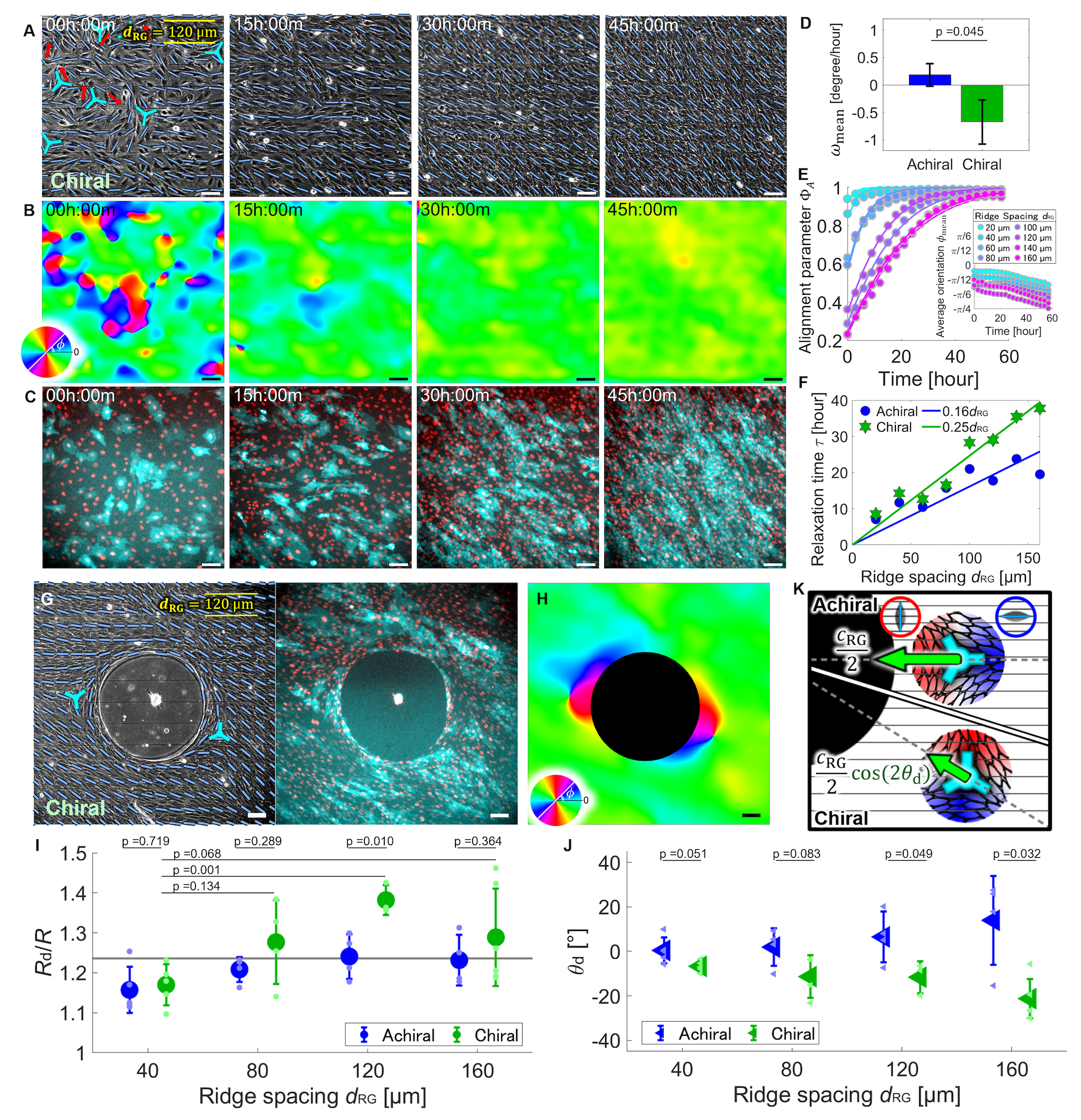} 
    \caption{\textbf{Collective chiral rotation weakens ridge-induced confinement and shifts defect positions.}
    (\textbf{A} to \textbf{C}) Time evolution of nematic ordering in untreated (chiral) cell layers on parallel ridges ($d_{\rm RG}=\SI{120}{\micro\meter}$).
    \ytmm{Here, $t=0$ denotes the onset of imaging, approximately \SI{6}{\hour} after cell seeding.}
    (\textbf{A}) Phase contrast images overlaid with local nematic directors (blue).
    (\textbf{B}) Corresponding orientation fields $\phi$.
    (\textbf{C}) Fluorescence images of cell nuclei (red) and membranes (cyan).
    (\textbf{D}) Mean angular velocity $\omega_{\rm mean}$ of achiral (blue) and chiral (green) cell layers, evaluated over $t=0-\SI{8.3}{\hour}$. Negative values indicate clockwise rotation. \ytmm{Data are from three independent experiments, and error bars indicate standard deviations} (Welch's $t$-test).
    (\textbf{E}) Alignment parameter $\Phi_A$ over time for different ridge spacings.
    Solid curves indicate fits to $\Phi_A(t)=\tanh[(t+t_0)/\tau]$; the inset shows the mean orientation $\phi_{\rm mean}$.
    (\textbf{F}) Relaxation time $\tau$ versus ridge spacing $d_{\mathrm{RG}}$ for achiral (blue) and chiral (green) cells.
    Solid lines indicate linear fits.
    (\textbf{G} and \textbf{H}) Representative phase contrast and fluorescence images ({G}) and corresponding orientation field ({H}) around a circular obstacle in a chiral cell layer ($d_{\rm RG}=\SI{120}{\micro\meter}$). \ytmm{Blue lines indicate local nematic directors, and Cyan symbols mark $-1/2$ defects.}
    (\textbf{I} and \textbf{J}) Normalized defect distance $R_{\rm d}/R$ ({I}) and angular position $\theta_{\rm d}$ ({J}) versus ridge spacing $d_{\rm RG}$ for achiral (blue) and chiral (green) cells.
    \ytmm{Defect positions were measured at $t=\SI{50}{\hour}$.}
    The horizontal line in ({I}) indicates the passive nematic reference, $R_{\rm d,0}/R=\sqrt[4]{7/3}$.
    Negative $\theta_{\rm d}$ indicates clockwise displacement.
    Data are from four independent experiments per condition.
    Indicated $P$ values were obtained using two-sided unpaired Welch's $t$-tests.
    (\textbf{K}) Schematic of chirality-induced weakening of ridge confinement.
    Rotation of the defect pair by $\theta_{\rm d}$ reduces the inward ridge contribution from $c_{\rm RG}/2$ to $(c_{\rm RG}/2)\cos(2\theta_{\rm d})$.}
    \label{Figure5}
    \end{figure}

Many cell types are known to exhibit intrinsic chirality that can generate a spontaneous rotational bias in collective organization~\cite{zhu2017chiral,hoffmann2020chiral,yashunsky2022chiral,badih2025contractile}. Consistent with this behavior, untreated C2C12 cell layers developed a pronounced chiral rotation, whereas this rotation was strongly suppressed by Lat A treatment (Fig.~\ref{Figure1}H). \ytmm{This chiral rotation is expected to alter the balance between ridge-induced confinement and the opposing effects that together determine the defect positions. We next examined the effect of rotating the nematic orientation relative to the ridge direction on the effective ridge coupling and, consequently, on the position of the controlled $-1/2$ defects.}

The force-balance relation extended from Eqs. \eqref{force_balance_achiral} and \eqref{force_balance_first_order} provides a direct prediction for this effect. When the nematic orientation is aligned with the ridge direction, the ridge contribution to the stationary defect condition is $-c_{\rm RG}/2$. If the orientational field is instead rotated by an angle $\varphi_{\mathrm{c}}$ relative to the ridge axis, this contribution is reduced by the nematic projection factor $\cos(2\varphi_{\mathrm{c}})$. \ytmm{The tilt of the orientation field $\varphi_{\mathrm{c}}$ corresponds to the rotation of the nematic field relative to the ridges}\matsukiyo{, which modifies Eq.~(\ref{force_balance_first_order}) into}
\matsukiyo{
\begin{equation}
\label{force_balance_first_order_chiral}
\begin{aligned}
\frac{R_{\mathrm d}}{R}\simeq
\sqrt[4]{\frac{7}{3}}
+
\frac{
\sqrt[4]{3}\sqrt[4]{7}^{3}+\sqrt[4]{3}^{3}\sqrt[4]{7}
}{
12\sqrt{21}
}S_0|\zeta|
-
\frac{c_{\rm RG}R}{6\sqrt{21}} 
\underbrace{
\cos(2\varphi_{\rm c})
}_{\text{Chiral rotation}}.
\end{aligned}
\end{equation}
Since $0<\cos(2\varphi_{\rm{c}})<1$ for $0<|\varphi_{\rm{c}}|<\pi/4$,
the inward contribution of ridge confinement is reduced by the chiral rotation.} Eq.~\eqref{force_balance_first_order_chiral} predicts an outward displacement \ytmm{relative to the chirality-suppressed configuration, without requiring an additional chirality-induced radial force.} Increasing $\varphi_\text{c}$ weakens the dependence of $R_{\mathrm{d}}$ on $c_{\mathrm{RG}}$ and shifts the defects outward~(fig. \ref{fig:calc_result_force_balance}).

To test the outward shift by the chirality effect, we examined \ytmm{the defect position $R_{\mathrm{d}}$ from the center of the obstacle and the defect angle $\theta_{\mathrm{d}}$} in cell layers exhibiting chiral collective rotation. The chiral cell layers initially developed nematic alignment along parallel ridges but subsequently rotated clockwise away from the ridge direction while maintaining a high degree of orientational order (Fig.~\ref{Figure5}, A--C, and movie S5). The mean angular velocity $\omega_{\rm mean}$ \ienagaa{calculated from changes in individual cell migration directions (Materials and Methods)} was negative (corresponding to a clockwise direction) in chiral cell layers compared with that in chirality-suppressed (achiral) cell layers (Fig.~\ref{Figure5}D). Across the range of ridge spacings examined, the alignment parameter $\Phi_A$ increased \matsukiyo{with time} toward a highly ordered state, while the mean orientation $\phi_{\rm mean}$ continuously shifted in the clockwise direction (Fig.~\ref{Figure5}E and inset, fig. \ref{fig:FigureS6}). Chiral cell layers exhibited longer relaxation times $\tau$ over the measured range of $d_{\rm RG}$ (Fig.~\ref{Figure5}F).
\matsukiyoo{$\tau$ increased approximately linearly with $d_\mathrm{RG}$ in both conditions}, but the larger $\tau$ in the chiral state indicates that spontaneous rotation slows \ytmm{relaxation dynamics}.

We then examined the response of the $-1/2$ defects around the obstacle to collective chiral rotation. In chiral cell layers, the surrounding nematic field rotated away from the ridge direction, and the defect pair consequently occupied tilted positions (Fig.~\ref{Figure5}, G and H, and movie S6). The normalized defect distance $R_{\rm d}/R$ was larger in the chiral case than in the achiral case, particularly at intermediate and large ridge spacings (Fig.~\ref{Figure5}I). In parallel, the angular defect position $\theta_{\rm d}$ shifted \matsukiyoo{to negative values}, with $|\theta_{\rm d}|$ increasing with $d_{\rm RG}$ (Fig.~\ref{Figure5}J).
\matsukiyoo{To investigate the effect of the chiral rotation numerically, we introduced a chiral term $c_{\rm chiral}\bm{Q}\cdot\bm{\epsilon}$ to Eq. (\ref{EdwardsBerisEq_maintext}), where $c_{\rm chiral}$ is the chirality strength and $\bm{\epsilon}$ is the two-dimensional Levi-Civita tensor \cite{maitra2019spontaneous}. This term represents the intrinsic rotation of the orientation field (movie S7). Numerical simulations with the chiral term reproduced the above-mentioned trends observed in experiments (Supplementary note 5, fig.~\ref{fig:simulation_chiral}, and movie S8):} $R_{\rm d}$ was consistently larger in the chiral case than in the achiral case, and $|\theta_{\rm d}|$ increased as the ridge coupling weakened, mirroring its experimental dependence on $d_{\rm RG}$.

\ytmm{These observations can be connected directly to the force-balance rule. In Eq.~\eqref{force_balance_first_order_chiral}, $\varphi_{\rm c}$ is the angle between the ridge direction and the direction of the defect pair (Supplementary note \matsukiyoo{4}). Because the direction of the defect pair rotates together with its surrounding nematic field, $\varphi_{\rm c}$ and the experimentally measured tilt $\theta_{\rm d}$ represent the same angular deviation from the ridge direction, $\varphi_{\rm c}\simeq|\theta_{\rm d}|$. The increase of $|\theta_{\rm d}|$ with $d_{\rm RG}$ implies that collective chirality progressively reduces the inward contribution of ridge confinement by the factor $\cos(2\varphi_{\rm c})$ (Fig.~\ref{Figure5}K), consistent with the larger outward shift of the defects in chiral cell layers at intermediate and large ridge spacings (Fig.~\ref{Figure5}I).} These findings demonstrate that the positions of topological defects provide signatures of how collective chiral dynamics \matsukiyoo{modifies} the response of living cell layers to orientational confinement.

\section*{Discussion}

\ytmm{In C2C12 myoblast layers, decreasing the ridge spacing accelerated nematic alignment and shifted the two $-1/2$ defects toward the circular obstacle. This inward shift occurred even though the bipolar flow around the obstacle remained largely unchanged across ridge spacings. At a given ridge spacing, the defect pair tilted clockwise in chiral cell layers, and the defects tended to lie farther from the obstacle center than in chirality-suppressed layers. 
The liquid-crystal defect reference defines a geometric benchmark against which competing physical contributions can be identified, even when their effects on defect positioning partially cancel.}

\ytmm{A central outcome of this study is a perturbative force-balance rule that relates defect positioning in living cell layers to a classical problem in nematic liquid crystals.} Previous studies have inferred the mechanics of cell layers from the motion of $+1/2$ defects~\cite{saw2017topological,kawaguchi2017topological,
duclos2017topological} or from integer defects in confined monolayers~\cite{zhao2025integer,zhao2024integer}. \ytmm{Our approach builds on an analytically known passive configuration, allowing deviations from equilibrium to be interpreted in terms of distinct
physical contributions. The HM formalism has previously been applied to describe defect motion in active nematics~\cite{angheluta2021role,schimming2024analytical} and activity-induced defect displacements around obstacles~\cite{matsukiyo2026defect}. By extending this framework to external alignment fields and collective chirality, we identify how
geometric confinements and internally generated dynamics enter the same force-balance relation, with experimentally distinguishable dependences on ridge coupling and orientational tilt. Although the confinement term in Eq.~(8) scales with $R$, we did not resolve a size dependence of $R_{\rm d}/R$ between $R=300$ and \SI{500}{\micro\meter} (Fig.~\ref{Figure3}F). The force-balance relation in Eq.~(7) suggests that this dependence is weak in both limits. Under weak confinement, the displacement itself is small. Under strong confinement, the elastic repulsion from the image defects increases steeply as the defects approach the obstacle, which limits further displacement regardless of $R$.}

\ytmm{Collective chirality provides a mechanism by which living cell layers can modulate their response to geometric guidance. Within the perturbative framework, rotation of the nematic configuration reduces the effective ridge coupling from $c_{\rm RG}/2$ to $(c_{\rm RG}/2)\cos(2\varphi_{\rm c})$. This geometric correction explains why the defects lie farther from the obstacle than in chirality-suppressed layers, and is consistent with the slower development of nematic order in chiral cell layers.} \ytmm{The magnitude of this outward shift, however, is not fully captured by the present theory. Weakening the ridge confinement can return the defects to the passive reference but cannot displace them beyond it, and contractile flow at the activity estimated from our data adds only a small outward displacement. In the simulations with chirality, the defects likewise remained inside the passive reference (fig.~S10). In the experiments, by contrast, the defects in chiral layers lay beyond this reference under weak confinement, most clearly at $d_{\rm RG}=\SI{120}{\micro\meter}$ (Fig.~\ref{Figure5}I).}

Several factors may contribute to this difference. The force-balance rule assumes that the defect pair rotates rigidly with the surrounding field, whereas chiral rotation may twist the orientational structure around the defects. In particular, theoretical studies of twisted nematic defects have shown that spatial variations in defect orientation can modify elastic interactions and defect dynamics~\cite{pearce2021properties}. Chirality-induced distortions of the defect structure could thus influence defect positioning beyond the leading-order geometric correction considered here. In addition, the present analysis applies to the weak-perturbation regime. In estimating the active flow at the defect core, we neglect viscous stresses and approximate the flow by superposing individual defect contributions \ytmm{without fully accounting for the hydrodynamic boundary conditions at the obstacle. More accurate quantification will require extending the present analysis to include the near-core orientational structure and its coupling to the surrounding flow.}

From a broader perspective, the liquid-crystal defect reference could be extended to extensile cell layers~\cite{kawaguchi2017topological,zhao2024integer,zhao2025integer}, for which active flow is predicted to shift $-1/2$ defects inward under tangential anchoring~\cite{matsukiyo2026defect}. Extending the analysis to $+1/2$ defects would further allow the interplay between defect self-propulsion, elastic interactions, and external confinement to be examined~\cite{guillamat2026guidance}. \ytmm{More generally, ridge-induced alignment in living cell layers is analogous to groove-induced anchoring in conventional nematic liquid crystals~\cite{berreman1972solid,fukuda2007surface,yang2010harnessing}. Applying this approach to other soft and active materials~\cite{musevic2006two,campos2026shaping,harkai2020electric,yoshida2015three,kim2018large,kumar2018tunable,hardouin2019reconfigurable,sciortino2023polarity} could turn defect configurations into quantitative probes of the competing forces and torques.}

The spatial arrangement of topological defects may further provide a window into the mechanics of developing tissues. A pair of $-1/2$ defects has been predicted around closing epithelial wounds~\cite{andralojc2026dynamics} and observed in the actin fiber organization on opposite sides of the base of developing \textit{Hydra} tentacles~\cite{maroudas2021topological}. A related geometry arises during hair follicle morphogenesis, where dermal fibroblasts align tangentially around epithelial placodes to generate contractile forces~\cite{villeneuve2024mechanical}. In such tissues, tracking defect positions relative to a passive reference could help separate the contributions of tissue elasticity, geometric constraints, active stresses, and chirality as morphogenesis proceeds. Because defect positions can be read from images of cell orientation, this approach could offer a minimally invasive complement to mechanical probes inserted into the tissue.

\section*{Materials and methods}

\subsection*{Cell culture}
C2C12 murine myoblasts were cultured in MEM medium (11095080, Thermo Fisher Scientific) supplemented with 20$\%$ fetal bovine serum (F7524-500ML, Sigma-Aldrich), Glutamax, \matsukiyoo{sodium} pyruvate and penicillin–streptomycin–amphotericin B suspension (antibiotic–antimycotic solution, WAKO) at 37${}^\circ$C and 5.0$\%$ CO$_2$ and 90$\%$ humidity. Cell density was determined using a cell counter (TC20, Bio-Rad) and cells were suspended at a concentration of $1.0 \times 10^5$ cells/mL, and \matsukiyoo{\SI{3}{m\liter}} of the suspension was spread in 35 mm plastic dishes. Cell chirality inhibition with 100~nM Latrunculin A (Lat~A, Cayman Chemical) was performed 5 h after cell seeding, when cell adhesion had been established. \ytm{Cell nuclei were fluorescently labeled with H2B-mCherry in all cells, and cell membranes were labeled with mNeonGreen-KRasCT in 20$\%$ of the cells in the C2C12 cell layer, making it possible to resolve individual nucleus trajectories and cell orientations under confluent conditions.} 
\ienagaa{To inhibit cell division, the culture medium was replaced 5~h after cell seeding with medium containing \SI{10}{\micro{M}} mitomycin~C. After 1~h of treatment, this medium was replaced with culture medium containing \SI{100}{nM} Lat~A, and imaging was initiated. To minimize the influence of mitomycin~C cytotoxicity, only data from the first \SI{30}{h} of imaging were analyzed.}

\subsection*{Fabrication of ridge-patterned PDMS substrates}
We employed photolithography to fabricate an SU-8 photoresist mold for generating linear ridge patterns on PDMS substrates. SU-8 2002 (MicroChem) was dropped onto the silicon substrate (2-960-63, AS ONE) at a volume of \matsukiyoo{\SI{1}{m\liter}} and spin-coated at 5000 rpm to obtain a thickness of \matsukiyo{1-\SI{2}{\micro\meter}}. The photomask consisted of square regions with a side length of 3.5 mm, patterned with stripe-shaped chromium plating of width \SI{5}{\micro\meter} and spacings of 20, 40, 60, 80, 100, 120, 140, and \SI{160}{\micro\meter}. The mask was aligned on the SU-8 substrate and irradiated with UV light for 20 s to control the ridge geometry. A PDMS oil with a curing agent proportion of 1/10 (Sylgard 184, Dow Corning) was poured onto the SU-8 mold to a thickness of $\sim$2 mm and cured at 75 ${}^\circ$C for 1 h. The photomask for microfabrication was purchased from MITANI Micronics.

\subsection*{Surface treatment of PDMS substrates for cell adhesion}
Before cell seeding, the PDMS substrate was coated with collagen. Following 1 min plasma treatment to enhance the surface hydrophilicity, \SI{300}{\micro\liter} of \SI{100}{\micro M} Sulfo-SANPAH solution (Sigma-Aldrich) was applied to the PDMS substrate, covered with a glass coverslip. The sample was irradiated with UV light for 20 min, thereby activating the functional groups of Sulfo-SANPAH. The substrate was then rinsed with purified water, and collagen coating was achieved by adding a 0.03 mg/\matsukiyoo{\SI{}{m\liter}} collagen solution at pH 1 and incubating for 40 min. Before use, the substrate was rinsed with purified water and incubated in culture medium for 20 min to adjust the pH.

\subsection*{Fabrication of the circular non-adhesive obstacle}
Nonadhesive circular obstacle was introduced onto the ridge-patterned substrates using a stencil-patterning technique (fig. \ref{fig:FigureS2}). First, the PDMS substrate containing the ridge structures was placed in the plastic dish and subjected to plasma treatment for 5 min. Next, we fabricated a perforated PDMS sheet using a mold formed from SU-8 2075 (MicroChem) by spin coating at 500 rpm and then overlaid and pressed it onto the substrate. After 1 min of plasma treatment, \SI{10}{\micro\liter} of the ethanol solution containing cell repellent 1 wt$\%$ MPC polymer (2-(methacryloyloxy)ethyl 2-(tri-methylammonio)ethyl phosphate, lipidure, NOF Corporation) was applied. Following a 5 min incubation, the PDMS sheet was removed to create circular boundaries with radii of 300 and \SI{500}{\micro\meter}. Before cell seeding, the above collagen coating procedure was carried out without plasma treatment.

\subsection*{Microscopy imaging}
\matsukiyo{Time-lapse} imaging of the C2C12 cells was conducted using an epifluorescence microscope (IX73, Evident) with a \ytmm{sCMOS camera (Zyla 4.2P, Andor Technology)} and an LED light source \ytmm{(PE800, CoolLED)}. The temperature and CO$_2$ concentration around the samples were controlled at 37${}^\circ$C and 5.0$\%$, respectively, by the stage-top incubator (STXG-IX3WX, TOKAI-Hit). The microscope stage was motorized (BIOS-Light, Optosigma), and multipoint acquisition was performed using Metamorph software. Time-lapse imaging was performed at
\SI{10}{\minute} intervals. \ytmm{For experiments on parallel ridge patterns, imaging began approximately \SI{6}{\hour} after cell seeding at the density of $1.0\times10^5$~cells/\matsukiyoo{\SI{}{m\liter}}, and the onset of imaging was defined as $t=0$. For experiments with circular nonadhesive obstacles, imaging began approximately \SI{24}{\hour} after cell seeding. Defect positions were analyzed \SI{50}{\hour} after the onset of imaging.} The microscopic images were analyzed using MATLAB and the TrackMate plugin in ImageJ Fiji to track nuclear trajectories in fluorescence microscopy images. 

\subsection*{Orientation analysis}
The orientation field representing the alignment structure of the cell population was derived from the \matsukiyoo{structure} tensor calculated from phase contrast images. First, the fine-grained orientation structure, $\phi_f$, was obtained by
\begin{equation}
\label{Method_phi_f}
\phi_f=\frac{1}{2}\tan^{-1}\biggl(\frac{2\langle I_x,I_y\rangle_w}{\langle I_y,I_y\rangle_w - \langle I_x,I_x\rangle_w}\biggr)
\end{equation}
\noindent\

Here, $I_x$ and $I_y$ denote the $x$- and $y$-components of the image intensity gradient, respectively, and $\langle \cdot \rangle_{w}$ represents the local average of the product of $g$ and $h$ over a $\SI{2}{\um}\times\SI{2}{\um}$ window.

To avoid artifacts arising from the visual features of the ridges, ridge locations were determined from the phase contrast images (Supplementary note 1 and fig. \ref{fig:FigureS1}), and \SI{5}{\micro\meter}-wide regions corresponding to the ridges were excluded from the calculation. Similarly, for the circular boundaries, the interior regions were excluded from the analysis.
Using a mask $M({\bm x})$, which takes a value of 0 in regions excluded from the orientation analysis and 1 elsewhere, together with a Gaussian filter $g({\bm x})$ with a standard deviation of $\sigma = \SI{39}{\micro\meter}$, the coarse-grained orientation field $\phi$ was obtained by
\begin{equation}
\phi({\bm x}) =\frac{1}{2}\arg(\int [M({\bm{x+x'}})g({\bm x'}) e^{2i\phi({\bm{x+x'}})}] d{\bm x'})
\end{equation}
\noindent\

Then, we identified the location and orientation of the half-integer topological defects by using an image processing tool (nematic defect finder). The magnitude and argument of a complex order parameter \matsukiyoo{$\Psi = \langle e^{2i\phi}\rangle$}, calculated over a $\SI{1.3}{\milli\meter}\times\SI{1.3}{\milli\meter}$ observation \matsukiyoo{field}, \matsukiyo{were} used to define the alignment parameter $\Phi_A=|\Psi|$ and averaged orientation ${\phi}_{\rm mean}=\arg(\Psi)/2$, respectively. 

\subsection*{Analysis of velocity fields}
To quantify collective cell dynamics, the velocity of each cell at time $t$ was calculated from the nuclear trajectories ${\bm x}_i(t)$ as \ienagaa{${\bm u}_i(t) = ({\bm x}_i(t+\delta t) - {\bm x}_i(t))/\delta t$, where $\delta t=\SI{1}{\hour}$.} The coarse-grained velocity field describing long-timescale collective flow was calculated by averaging the velocities of cell nuclei within a \SI{166}{\micro\meter} window scanned with a grid spacing of \SI{41}{\micro\meter}, followed by temporal averaging over 4 h.

\ienagaa{The mean angular velocity $\omega_{\rm mean}$ was calculated from the PTV velocities during the early stage of alignment ($t\leq\SI{8.3}{\hour}$) as $\omega_{\rm mean}=\langle\delta\theta_{u,i}\rangle_i/\delta t$, with $\delta t=\SI{1}{\hour}$. Here, $\delta\theta_{u,i}=\arg({\bm u}_i(t+\delta t))-\arg({\bm u}_i(t))$ is the change in the velocity direction of cell $i$ over $\delta t$, taken modulo $\pi$ and restricted to $[-\pi/2,\pi/2)$ to account for nematic symmetry.}

\subsection*{Visualization of cell membranes}
For visualization of cell membranes, to correct the spatial gradient in illumination intensity generated during fluorescence imaging of the original image $I_0$, a processed image of $I = (I_0 - I_B)/I_B$ was calculated using a cell-free background image $I_B$. Noise reduction was then performed using a Gaussian filter with a standard deviation of $\sigma=\SI{2}{\micro\meter}$. The orientation of cell membranes was calculated from the background-corrected images and analyzed only within membrane regions identified by intensity-based binarization.

\subsection*{Relaxation dynamics of the alignment parameter}

\matsukiyo{
We examined the time evolution of the alignment parameter \matsukiyoo{$\Phi_A \equiv \left|\langle e^{2i\phi} \rangle\right|$}, which equals 1 for perfectly aligned cells and 0 for an isotropic state.
Since the ridge is along the $x$ direction, we can assume the symmetric distribution of $\phi$ with respect to $\phi=0$, which yields
\begin{equation}
    \Phi_A = \left|\langle\cos\left(2\phi\right)\rangle\right|.
    \label{Phi_A_cos}
\end{equation}

To describe the influence of the ridges on the time evolution of the alignment parameter, we examine the contribution of the ridge-alignment term of Eqs.~(\ref{EdwardsBerisEq_maintext}) and (\ref{EdwardsBerisEq_ridge_term}) to the time evolution of the $\bm{Q}$-tensor.
To this end, we drop terms other than the time derivative of $\bm{Q}$, the ridge-alignment term of Eq.~(\ref{EdwardsBerisEq_ridge_term}) and the Landau-de Gennes term in Eq.~(\ref{EdwardsBerisEq_maintext}), which yields
\begin{equation}
    \label{BEeq_only_ridge}
    \partial_{t}\bm{\bm{Q}}
    =\matsukiyoo{\frac{c_\mathrm{RG}}{\gamma}}\left(\bm{e}_{\mathrm{RG}}\bm{e}_{\mathrm{RG}}-\frac{\bm{1}}{2}\right)
    +\frac{g}{\gamma}\left(1-2S^{2}\right)\bm{Q},
\end{equation}
where ${\bm e}_{\mathrm{RG}}$ represents the unit vector along the ridge direction, which corresponds to ${\bm e}_x$ in our experimental setup.
Substituting $\bm{Q}=S\left(2\bm{n}\bm{n}-\bm{1}\right)$, $\bm{n}=\left(\cos\phi,\sin\phi\right)^{T}$ and $\bm{e}_{\mathrm{RG}}=\left(1,0\right)^{T}$ into Eq.~(\ref{BEeq_only_ridge}), we obtain
\begin{equation}
	\partial_{t}\phi = -\frac{c_{\mathrm{RG}}}{4\matsukiyoo{\gamma}S}\sin\left(2\phi\right).
	\label{eq:RidgeEffect} 
\end{equation}
and
\begin{equation}
	\partial_{t}S = \frac{c_{\mathrm{RG}}}{2\matsukiyoo{\gamma}}\cos\left(2\phi\right) + \frac{g}{\gamma}\left(1-2S^{2}\right)S.
	\label{eq:RidgeEffect_S} 
\end{equation}
In the limit \matsukiyoo{$c_{\mathrm{RG}}\ll g$}, the Landau-de Gennes term is dominant in the r.h.s. of Eq.~(\ref{eq:RidgeEffect_S}), and $S$ relaxes much faster than $\phi$.
We can use the following equation after $S$ relaxes to $S_{0}=1/\sqrt{2}$.
\begin{equation}
	\partial_{t}\phi \simeq -\frac{c_{\mathrm{RG}}}{4\matsukiyoo{\gamma}S_{0}}\sin\left(2\phi\right).
	\label{eq:RidgeEffect_2} 
\end{equation}
Note that the final equilibrium value of $S$ deviates from $S_{0}$ due to the first term in the r.h.s. of Eq.~(\ref{eq:RidgeEffect_S}), and Eq.~(\ref{eq:RidgeEffect_2}) is valid up to the first order of $c_{\mathrm{RG}}$.

Differentiating $\cos\left(2\phi\right)$ by $t$ and using Eq.~(\ref{eq:RidgeEffect_2}), we obtain
\begin{equation}
    \partial_t \cos\left(2\phi\right)=\frac{c_{\mathrm{RG}}}{2\matsukiyoo{\gamma}S_0}\left\{
    1-\cos^{2}\left(2\phi\right)\right\}.
    \label{eq:RidgeEffect_3}
\end{equation}
\matsukiyoo{
A general solution of Eq.~(\ref{eq:RidgeEffect_3}), apart from the trivial ones $\cos(2\phi)=\pm 1$, reads
\[
\cos[2\phi(\boldsymbol{x},t)] = \tanh\left[\frac{2(t+t_0)}{{\ytmm{\tau_{\rm RG}}}}+b(\boldsymbol{x})\right],
\]
where
$\ytmm{\tau_{\rm RG}}\equiv 4\matsukiyoo{\gamma}S_0/c_{\rm RG}$ is the relaxation time,
and $t_0$ is an arbitrary constant.
We emphasize that the integration constant $b\left(\boldsymbol{x}\right)=\tanh^{-1}\cos[2\phi(\boldsymbol{x},t=-t_0)]$ depends on the spatial coordinates $\boldsymbol{x}$, and that $t_0$ is independent of $\boldsymbol{x}$.
Substituting this solution into Eq.~(\ref{Phi_A_cos}), we obtain
\begin{equation}\label{eq:orientationparameter}
\Phi_A = \left|\left\langle
\tanh\left[\frac{2(t+t_0)}{{\ytmm{\tau_{\rm RG}}}}+b(\boldsymbol{x})\right]
\right\rangle\right|
=
\left|\left\langle
\frac{\tanh(2(t+t_0)/{\ytmm{\tau_{\rm RG}}}) + \cos(2\phi_0(\boldsymbol{x}))}{1+\tanh(2(t+t_0)/{\ytmm{\tau_{\rm RG}}})\cos(2\phi_0(\boldsymbol{x}))}
\right\rangle\right|,
\end{equation}
where we have defined $\phi_0(\boldsymbol{x}) \equiv \phi(\boldsymbol{x},t=-t_0)$, and $\langle \cdots\rangle$ denotes spatial average.

\ytmm{The cells can already be partially aligned at the onset of imaging ($t=0$). We choose $t_0$ such that the orientations at $t=-t_0$, $\phi_0(\bm{x})$, are uniformly random. Although Eq.~\eqref{eq:orientationparameter} has only one integration constant at each position, $(2t_0/\ytmm{\tau_{\rm RG}})+b(\bm{x})$, we write it as the sum of two terms with distinct roles. $t_0$ is a time offset common to all positions, whereas $b(\bm{x})$ represents the random orientation at each position at $t=-t_0$.} Then we can replace $\langle \cdots\rangle$ by the integral $(1/2\pi)\int_0^{2\pi}d\phi_0\cdots$. Straightforward calculation yields
\begin{equation}
\Phi_A = \frac{1-\sqrt{1-\tanh^2(2(t+t_0)/\ytmm{\tau_{\rm RG}})}}{\tanh(2(t+t_0)/\ytmm{\tau_{\rm RG}})} = \tanh\left(\frac{t+t_0}{\ytmm{\tau_{\rm RG}}}\right).
\label{eq:PhiA}
\end{equation}
Eq.~(\ref{eq:PhiA}) was used to determine the relaxation time $\tau$ of chirality-suppressed cell layers presented in Fig.~\ref{Figure2}. For chiral cell layers, which are not described by Eq.~(\ref{eq:RidgeEffect_3}), the same function was used as an empirical measure of the relaxation time (Fig.~\ref{Figure5}).
}}


\subsection*{Simulation method}
\matsukiyo{
We performed numerical simulations using the non-dimensional Beris-Edwards equation,
\begin{equation}
    \label{EdwardsBerisEqNondim_1}
    \frac{{\mathrm D}\bm{Q}}{{\mathrm D}t}
    = \lambda\bm{E}
    + \bm{Q}\cdot\bm{\Omega}
    - \bm{\Omega}\cdot\bm{Q}
    + \bm{\nabla}^2\bm{Q}
    + \left\{1-{\rm tr}(\bm{Q}^2)\right\}\bm{Q}
    + c_{\rm RG}\left(\bm{e}_\mathrm{RG}\bm{e}_\mathrm{RG}-\frac{\bm{1}}{2}\right),
\end{equation}
and the Stokes equation,
\begin{equation}
    \label{StokesEqNondim_1}
    0=-\bm{u}
    +\eta\bm{\nabla}^2\bm{u}
    -\zeta\bm{\nabla}\cdot\bm{Q},
\end{equation}
which are obtained by \ytmm{rescaling} Eqs.~(\ref{EdwardsBerisEq_maintext}) and (\ref{NSEqNondim_maintext}) using the nematic correlation length $l_\mathrm{N}=\sqrt{K/g}$ and the nematic relaxation time $\tau_\mathrm{N}=\gamma/g$ \ytmm{(Supplementary note 6)}. We used the same symbols as the dimensional quantities for simplicity.
}
We discretized these basic equations in space by the finite difference method, and calculated the time evolution by the 4th-order Runge-Kutta formula. \matsukiyoo{Simulations without the obstacle (Fig.~\ref{fig:Figure4}, A--C) were performed in the two-dimensional Cartesian coordinate system with the periodic boundary condition, and the initial orientation field was random.} Simulations with the obstacle (Fig.~\ref{fig:Figure4}, D--I) were performed in the two-dimensional polar coordinate system, whose origin is at the center of the obstacle. The tangential alignment and the alignment along the ridge direction were imposed on the director $\bm{n}$, respectively, on the surface of the obstacle and on the outer boundary far away from the obstacle ($>20R$). On both those boundaries, perfect nematic order $S=S_{0}$ and the nonslip condition $\bm{u}=0$ were imposed.
\matsukiyoo{The initial orientation was set to the equilibrium state of the corresponding passive nematics.}

The viscosity $\eta$ and the active stress coefficient $\zeta$ in Eq. (\ref{StokesEqNondim_1}) were determined by fitting the velocity fields obtained from the Stokes equation computed with the experimentally measured $\bm{Q}$, to the measured velocity fields around the obstacle (Supplementary note 7, fig. \ref{fig:Figure_parameter_fitting}).

\matsukiyo{
In the simulation with the obstacle, we determined the position of the defect core with sub-grid accuracy. We fitted the profile of $S$ obtained in the simulation with the second-order Taylor expansion around the defect core, which can be written as $S=Ax^2+By^2+Cxy+Dx+Ey+F$. We used lattice points that satisfy $S<0.5 S_{0}$ for the fitting. After determining the coefficients $A,B,\dots,F$ by the least squares method, we determined the position of the defect core as the solution of the simultaneous equations $\partial S/\partial x=\partial S/\partial y = 0$.
}
Further details are given in \matsukiyoo{Supplementary notes 6 and 7, fig. \ref{fig:Figure_parameter_fitting}, and Tables \ref{table:parameters_common}-\ref{table:parameters_polar}}.

\section*{Supplementary Materials}
This PDF file includes:\\
Supplementary Text\\
Figs. S1 to S11\\
Tables S1 to S3\\
Legends for movies S1 to S8\\[6pt]
Other Supplementary Material for this manuscript includes the following:\\
Movies S1 to S8


%
\renewcommand{\refname}{References}
\bibliography{main} 
\bibliographystyle{sciencemag}

\section*{Acknowledgements}

We thank H. Ebata for fruitful discussion. We would like to thank M. Sano for technical advice in microfabrication, and thank K. Kawaguchi and K. Aoki for establishing a C2C12 cell line. We acknowledge the use of large language models (LLMs), including Claude Opus 5.6, to assist with language editing and clarity of the manuscript text. All content generated with LLM support was reviewed, verified, and edited by the authors, who take full responsibility for the accuracy and integrity of the final manuscript.

\section*{Funding}

This work was supported by Grant-in-Aid for Scientific Research (B) (23K25841), Grant-in-Aid for Transformative Research Areas (B) (26K00015), Grant-in-Aid for Transformative Research Areas (A) (25H01779, 25H01620), Grant-in-Aid for Challenging Research (Exploratory) (24K21534), JST FOREST Grant (JPMJFR2239), The Nakatomi Foundation, The Nakatani Foundation (2023K106), JSPS Core-to-Core Program “Advanced core-to-core network for the physics of self-organizing active matter" (JPJSCCA20230002). R.I. acknowledges support from the JST-SPRING fellowship and the JSPS Research Fellowship (25KJ1592).

\section*{Author contributions}
Conceptualization: Y.T.M., R.I., H.M.
Methodology: R.I., H.M., K.B., J.F.
Investigation: R.I.
Formal analysis: R.I., H.M.
Software: H.M., R.I.
Visualization: R.I., H.M.
Funding acquisition: Y.T.M., R.I.
Supervision: Y.T.M.
Writing---original draft: Y.T.M., H.M., R.I.
Writing---review \& editing: R.I., H.M., K.B., J.F., Y.T.M.
Visualization: R.I., H.M., Y.T.M.
Project administration: Y.T.M.

\section*{Competing interests}

The authors declare no conflicts of interest associated with this manuscript. 

\section*{Data, code, and materials availability}

All data needed to evaluate the conclusions in the paper are present in the paper and/or the Supplementary Materials. The data that support the findings of this study will be publicly available in the Zenodo repository upon publication.


\newpage


\renewcommand{\thefigure}{S\arabic{figure}}
\renewcommand{\thetable}{S\arabic{table}}
\renewcommand{\theequation}{S\arabic{equation}}
\renewcommand{\thepage}{S\arabic{page}}
\setcounter{figure}{0}
\setcounter{table}{0}
\setcounter{equation}{0}
\setcounter{page}{1} 


\begin{center}
\section*{Supplementary Materials for\\ \scititle}
	Ryo~Ienaga$^{1,\dagger}$,
	Hiroki~Matsukiyo$^{1,\dagger}$,
	Kazusa~Beppu$^{1}$,
\matsukiyo{
Jun-ichi Fukuda$^{2}$,
}
Yusuke T. Maeda$^{1,\ast}$\\ 
\matsukiyo{
\small$^{1}$Department of Chemical Science and Engineering, Kyoto University, 615-8510, Japan.\\
\small$^{2}$Department of Physics, Faculty of Science, Kyushu University, 819-0395, Japan.\\
}
\small$^\ast$Corresponding author. Email: maeda@cheme.kyoto-u.ac.jp\\
	\small$^\dagger$These authors contributed equally to this work.
\end{center}

\subsubsection*{This PDF file includes:}
Supplementary Text\\
Figures S1 to \matsukiyoo{S11}\\
Tables S1 to S3\\
Legends for movies S1 to S8\\

\subsubsection*{Other Supplementary Materials for this manuscript:}
Movies S1 to S8\\

\newpage


\section*{Supplementary Text}
\subsection*{Supplementary note 1: Identification of ridge positions from images}
\begin{figure} 
	\centering
	\includegraphics[width=\linewidth]{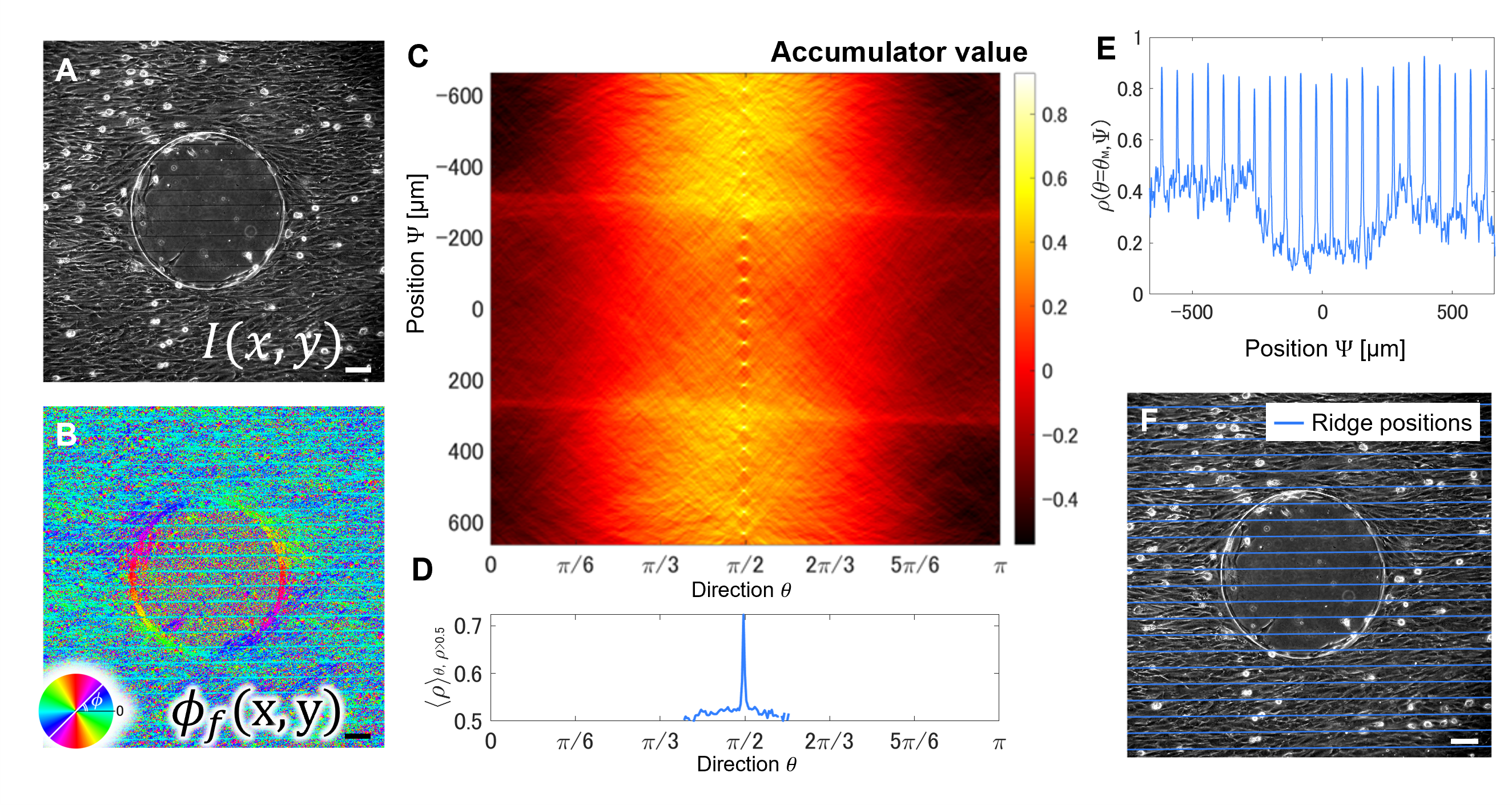} 
	\caption{\textbf{Automated detection of ridge positions.}
        (\textbf{A}) phase contrast image $I(x,y)$ of C2C12 cells on a ridge-patterned substrate with a circular nonadhesive obstacle. The obstacle boundary makes it difficult to identify the ridges by conventional edge detection.
        (\textbf{B}) Local orientation angle $\phi_f$ obtained from the structure tensor of $I(x,y)$ after smoothing with a Gaussian filter ($\sigma=\SI{3.2}{\micro\meter}$).
        (\textbf{C}) Angle-dependent Radon transform of the local orientation field, $\rho(\theta,\Psi)$ (Eqs.~S2 and S3).
        (\textbf{D}) Angular profile obtained by retaining values with $\rho>0.5$ and averaging along the position $\Psi$. The peak position, $\theta_M$, corresponds to the direction perpendicular to the ridges.
        (\textbf{E}) Cross-sectional profile $\rho(\theta_M,\Psi)$. Each periodic peak corresponds to the intersection of a ridge with the axis passing through the image center at angle $\theta_M$.
        (\textbf{F}) Detected ridge positions (blue lines) overlaid on the image in ({A}). The \SI{5}{\micro\meter}-wide ridge regions were excluded from the orientation analysis. Scale bars: \SI{100}{\micro\meter}.}
	\label{fig:FigureS1} 
\end{figure}

\begin{figure} 
	\centering
	\includegraphics[width=\linewidth]{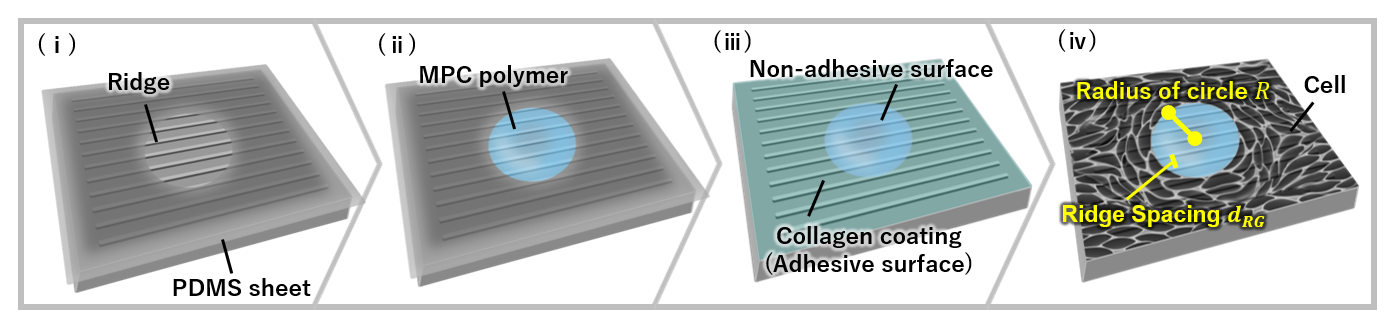} 
	\caption{\textbf{Fabrication method of the circular boundaries on the thin PDMS membrane.}
		(i) A thin PDMS membrane containing a circular opening was placed in conformal contact with the ridge-patterned substrate. (ii) MPC polymer solution was deposited into the circular opening and incubated for 5~min. (iii) After the PDMS sheet was removed, the substrate was coated with collagen to define the cell-adhesive region. (iv) After cell seeding, cell adhesion was suppressed in the MPC polymer--coated region, producing a circular nonadhesive obstacle of radius $R$ surrounded by parallel ridges with ridge spacing $d_{\mathrm{RG}}$.
        }
	\label{fig:FigureS2} 
\end{figure}

\ytmm{The local orientation angle $\phi(\bm{x},t)$ was obtained from phase contrast images by structure-tensor analysis~\cite{ienaga2023geometric,zhao2025integer}. On ridge-patterned substrates, the ridges were automatically detected and excluded from this analysis to avoid optical artifacts.} To identify the positions of the ridge structures in the microscopy images, we developed the following method. First, as in the calculation of the orientation field (Eq.~(\ref{Method_phi_f})), the fine-scale orientation field, $\phi_f$, was obtained from the phase contrast image of the ridge structures, $I(x,y)$  (Fig. \ref{fig:FigureS1}A and B), as follows.
\begin{equation}
\phi_f=\frac{1}{2}\tan^{-1}\Bigl(\frac{2\langle I_x,I_y\rangle_w}{\langle I_y,I_y\rangle_w - \langle I_x,I_x\rangle_w}\Bigr)
\end{equation}
\noindent\

Here, $I_x$ and $I_y$ denote the $x$- and $y$-components of the image intensity gradient, respectively, and $\langle{g,h}\rangle_{w}$ represents the local average of the product of $g$ and $h$ over a $\SI{2}{\um}\times\SI{2}{\um}$ window.

We next define the following angle-dependent Radon transform for the fine-scale orientation field, $\phi_f$.
\begin{gather}
\rho(\theta,\Psi)=\iint\left[{I_\phi(x,y,\theta)\delta(\Psi-x\cos(\theta)-y\sin(\theta))}\right]dxdy \\
I_\phi(x,y,\theta)=\cos[2(\phi_f(x,y)-\theta+\pi/2)]
\end{gather}
\noindent\

This transform defines an axis $\Psi$ for each angle $\theta$ and accumulates the weights $I_\phi(x,y,\theta)$ of points $(x,y)$ whose projected coordinates, $\Psi=x\cos\theta+y\sin\theta$, are the same.

The orientation-dependent weight $I_\phi(x,y,\theta)$ is defined to be maximal when the local orientation $\phi_f$ is perpendicular to the projection axis. Consequently, when the ridge direction is perpendicular to the axis at angle $\theta$, the largest peaks appear at the projected coordinates corresponding to the ridge positions.

Plotting the accumulator value obtained by this transform, $\rho(\theta,\Psi)$, in the $(\theta,\Psi)$ space yielded the distribution shown in Fig. \ref{fig:FigureS1}C. By retaining values satisfying $\rho(\theta,\Psi)>0.5$ and averaging them along the $\Psi$ direction, we obtained a signal with a sharp peak at $\theta_M$, the direction perpendicular to the ridges (Fig. \ref{fig:FigureS1}D).
Using the identified $\theta_M$, the cross-sectional profile $\rho(\theta_M,\Psi)$ yielded a signal with periodically spaced peaks corresponding to the ridge positions (Fig. \ref{fig:FigureS1}E).

Finally, the peak position $\Psi_M$ was identified, and a line perpendicular to the direction $\theta_M$ and passing through the corresponding point $(x_M, y_M)=(\Psi_M\cos\theta_M, \Psi_M\sin\theta_M)$ was overlaid on the original image. As shown in Fig. \ref{fig:FigureS1}F, the ridge positions were accurately detected.

\subsection*{Supplementary note 2: Analysis of chirality and the effects of Lat A treatment on single-cell migration}
\begin{figure} 
	\centering
	\includegraphics[width=\linewidth]{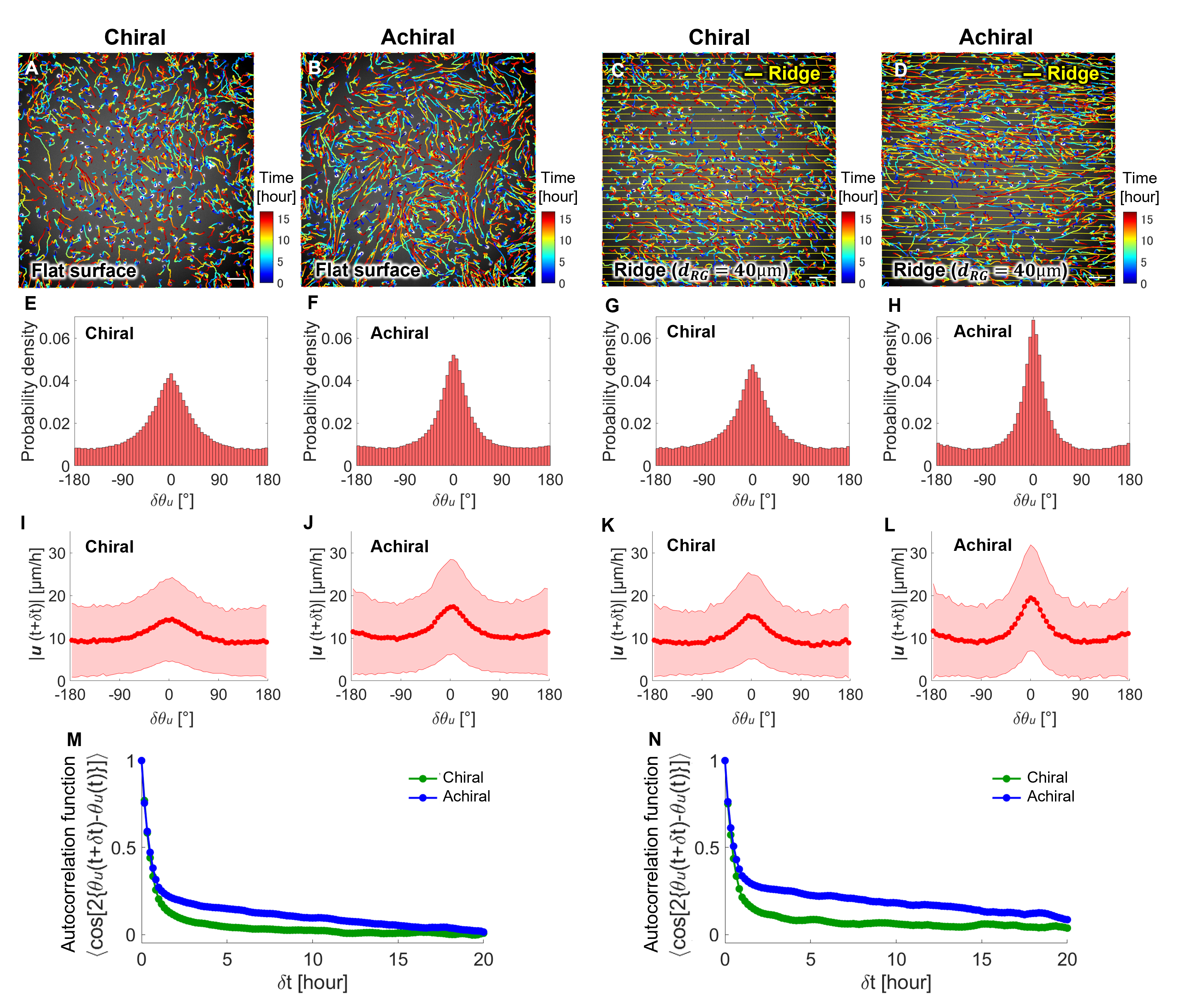} 

    \caption{\textbf{Effect of chirality suppression on the direction of single-cell migration.}
        (\textbf{A} to \textbf{L}) Single-cell migration during the low-density stage (6--\SI{24}{\hour} after cell seeding) for untreated cells (Chiral; \textbf{A}, \textbf{C}, \textbf{E}, \textbf{G}, \textbf{I}, and \textbf{K}) and chirality-suppressed cells treated with 100~nM Lat A (Achiral; \textbf{B}, \textbf{D}, \textbf{F}, \textbf{H}, \textbf{J}, and \textbf{L}) on a flat substrate (\textbf{A}, \textbf{B}, \textbf{E}, \textbf{F}, \textbf{I}, and \textbf{J}) and on parallel ridges with $d_{\mathrm{RG}}=\SI{40}{\micro\meter}$ (\textbf{C}, \textbf{D}, \textbf{G}, \textbf{H}, \textbf{K}, and \textbf{L}).
        ({A} to {D}) Nuclear trajectories over \SI{15}{\hour}, color-coded by elapsed time.
        ({E} to {H}) Probability distributions of the change in migration direction, \ienagaa{$\delta\theta_u=\theta_u(t+\delta t)-\theta_u(t)$}, where the migration direction \ienagaa{$\theta_u(t)=\arg\bm{u}(t)$} was calculated from nuclear displacements over $\delta t=\SI{1}{\hour}$. Data are from three independent positions on the same substrate, and shaded regions indicate standard deviation.
        ({I} to {L}) Migration speed after the change in direction, $|\bm{u}(t+\delta t)|$, averaged for each value of $\delta\theta_u$. Shaded regions indicate standard deviations.
        (\textbf{M} and \textbf{N}) Nematic temporal autocorrelation of the migration direction, \ienagaa{$\langle\cos[2\{\theta_u(t+\delta t)-\theta_u(t)\}]\rangle$}, for chiral (green) and achiral (blue) cells on ({M}) a flat substrate and ({N}) parallel ridges with $d_{\mathrm{RG}}=\SI{40}{\micro\meter}$.
        Scale bars: \SI{100}{\micro\meter}.
        }
	\label{fig:FigureS3} 
\end{figure}

To investigate the characteristics of cell migration and the effects of chirality inhibition,  the single-cell motion was analyzed during the low-density stage (6–24 h after cell seeding).
We examined cell nucleus trajectories in untreated (Chiral) C2C12 cells and chirality-suppressed (Achiral) cells treated with Latrunculin A (Lat A) on a two-dimensional substrate (Fig. \ref{fig:FigureS3}A and B) and on ridges with $d_\mathrm{RG}=\SI{40}{\micro\meter}$ (Fig. \ref{fig:FigureS3}C and D).
Individual cells migrated while continuously changing their direction of motion, and on both substrates, the trajectories of the achiral cells were straighter than those of the chiral cells.
To quantify these temporal changes in the migration direction, we calculated the cell velocity \ienagaa{$\bm{u}(t)$} and its direction, \ienagaa{$\theta_u(t)=\arg(\bm{u}(t))$}, from the displacement over $\delta t=\SI{1}{\hour}$, and determined the probability distribution of the temporal change in the migration direction, \ienagaa{$\delta\theta_u=\theta_u(t+\delta t)-\theta_u(t)$} (Fig. \ref{fig:FigureS3}E-H).
In all conditions, the distributions were symmetric about a peak at \ienagaa{$\delta\theta_u=0$}, indicating that no breaking of mirror symmetry could be detected from the temporal evolution of cell migration, even for chiral cells. On the other hand, the peak height increased upon chirality inhibition and on the ridged substrate, demonstrating that both chirality inhibition and interactions with the ridges promoted more persistent, straighter cell migration.

Another possible source of mirror-symmetry breaking is a difference in migration speed after a change in direction. We calculated the migration speed of single cell \ienagaa{$|u(t+\delta t)|$} for directional change \ienagaa{$\delta\theta_u$} but the profiles of \ienagaa{$|u(t+\delta t)|$} were symmetric between positive and negative $\delta\theta_u$ around the highest peak at \ienagaa{$\delta\theta_u=0$}~(Fig. \ref{fig:FigureS3}I-L). Mirror-symmetry breaking was not observed in the dependence of migration speed on directional changes. Furthermore, to quantify the changes in migration-direction dynamics induced by chirality inhibition, we calculated the nematic autocorrelation function of the migration direction, \ienagaa{$\langle\cos[2\{\theta_u(t+\delta t)-\theta_u(t)\}]\rangle$}, and plotted it as a function of $\delta t$ (Fig. \ref{fig:FigureS3}, M and N). On both the two-dimensional substrate (Fig. \ref{fig:FigureS3}M) and the ridge-induced confinement \matsukiyoo{(Fig. \ref{fig:FigureS3}N)}, achiral cells exhibited approximately twice the autocorrelation of chiral cells.

\begin{figure} 
	\centering
	\includegraphics[width=\linewidth]{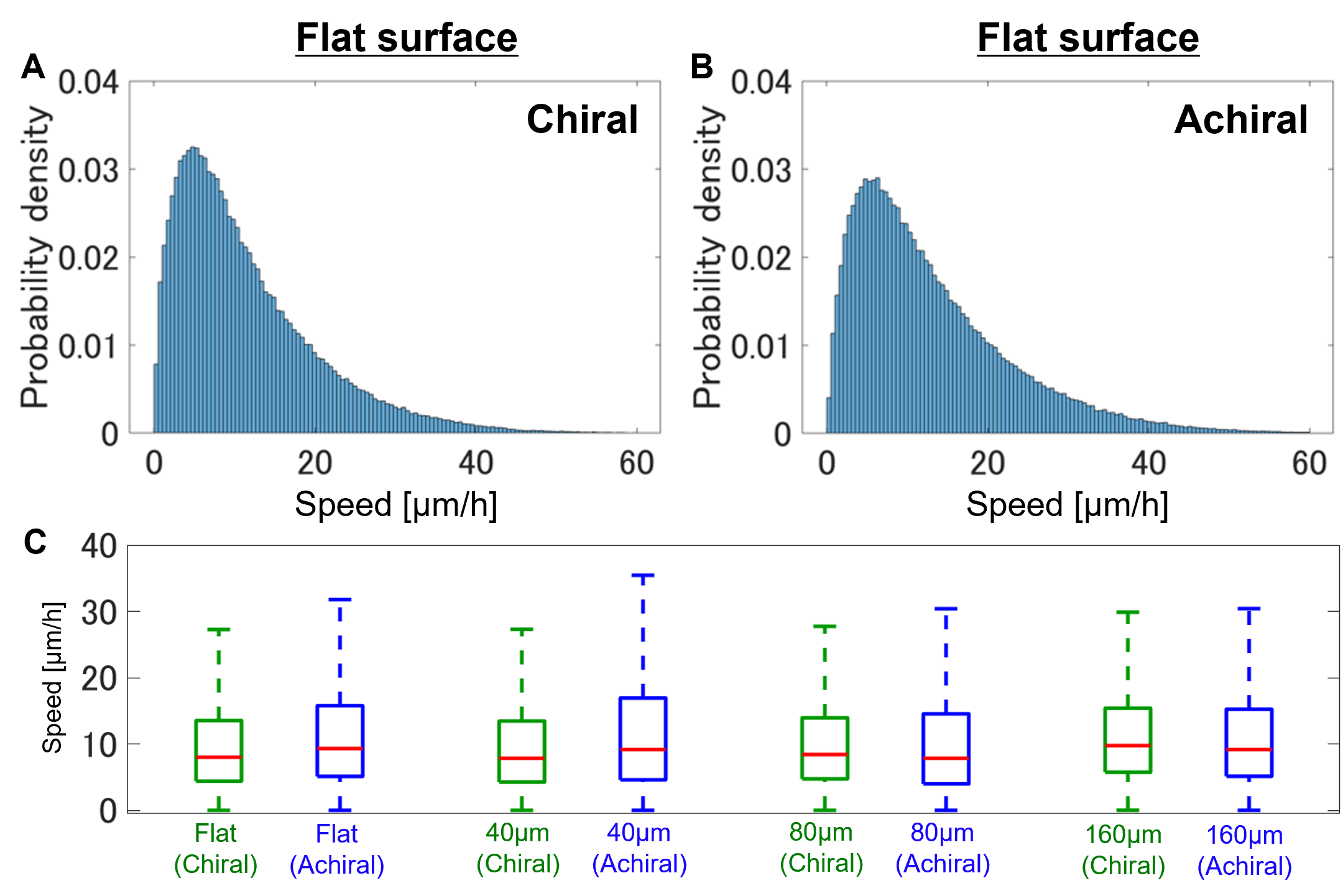} 

        \caption{\textbf{Migration speed of chiral and chirality-suppressed cells.}
		(\textbf{A} and \textbf{B}) Probability distributions of single-cell migration speed on a flat substrate for ({A}) untreated cells (Chiral) and ({B}) chirality-suppressed cells treated with 100~nM Lat A (Achiral). Speeds were calculated from nuclear displacements over \SI{1}{\hour} during the low-density stage after cell seeding.
        (\textbf{C}) Migration speed of chiral (green) and achiral (blue) cells on a flat substrate and on parallel ridges with $d_{\mathrm{RG}}=40$, 80, and \SI{160}{\micro\meter}. Boxes indicate the first and third quartiles, whiskers indicate the data range, and red lines indicate the mean values. 
        Lat A treatment had no substantial effect on short-term cell motility under any condition examined.
        }
	\label{fig:FigureS4} 
\end{figure}

\begin{figure} 
	\centering
	\includegraphics[width=\linewidth]{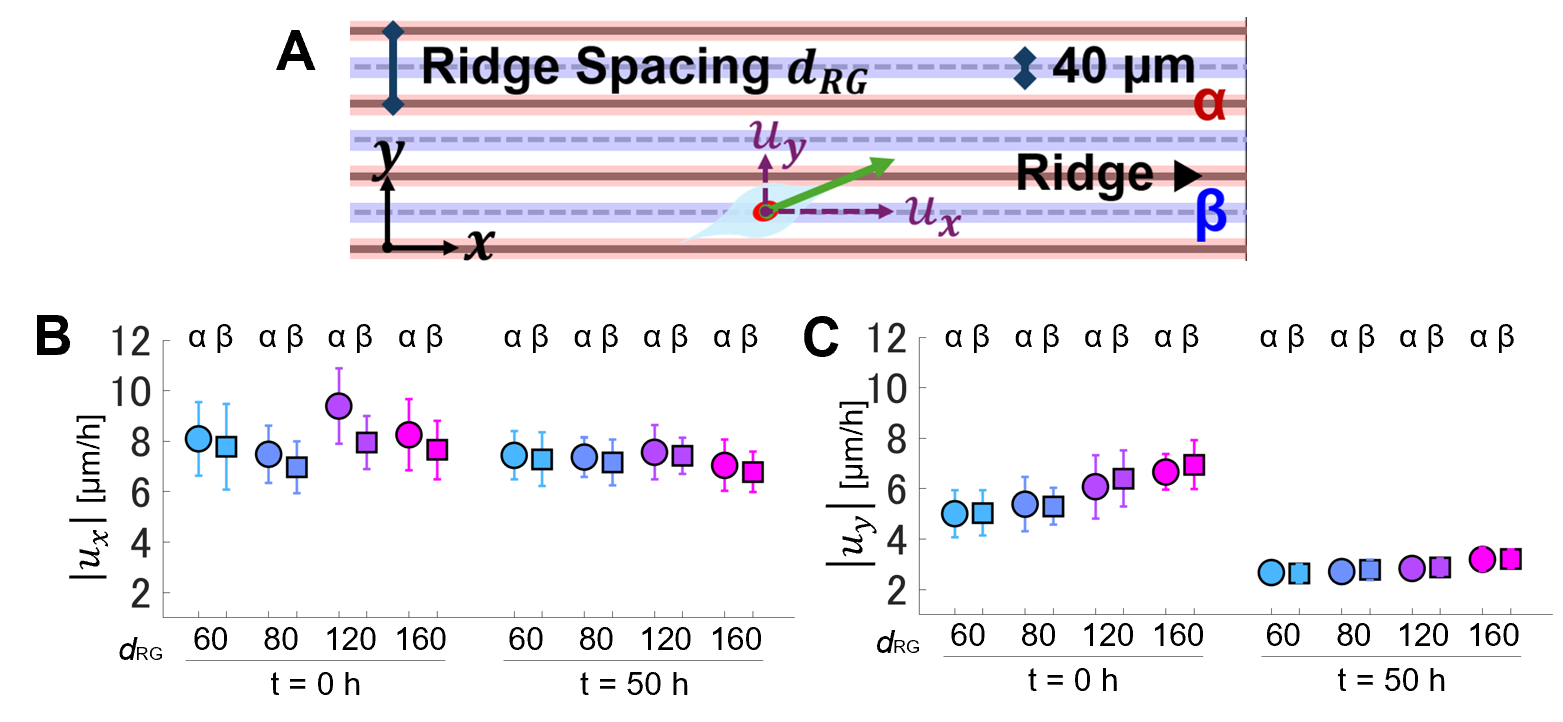} 

    \caption{\textbf{Spatial homogeneity of ridge-guided cell migration.}
        (\textbf{A}) Definition of the ridge-proximal region $\alpha$ (\SI{40}{\micro\meter} wide, centered on each ridge) and the ridge-distal region $\beta$ (\SI{40}{\micro\meter} wide, centered midway between adjacent ridges). The velocity components parallel ($u_x$) and perpendicular ($u_y$) to the ridges were obtained from nuclear trajectories in each region.
        (\textbf{B} and \textbf{C}) Mean magnitudes of ({B}) $|u_x|$ and ({C}) $|u_y|$ in regions $\alpha$ (circles) and $\beta$ (squares) for $d_{\mathrm{RG}}=60$, 80, 120, and \SI{160}{\micro\meter} at $t = 0$ and $50$ h for chirality-suppressed cells. $t = 0$ denotes the onset of imaging, approximately 6 h after cell seeding.
        Data from three independent experiments, and error bars indicate standard deviations. As nematic order developed, the difference between regions $\alpha$ and $\beta$ became negligible, indicating that ridge guidance acts as a spatially homogeneous orientational constraint.
        }
	\label{fig:FigureS5} 
\end{figure}

\begin{figure} 
	\centering
	\includegraphics[width=\linewidth]{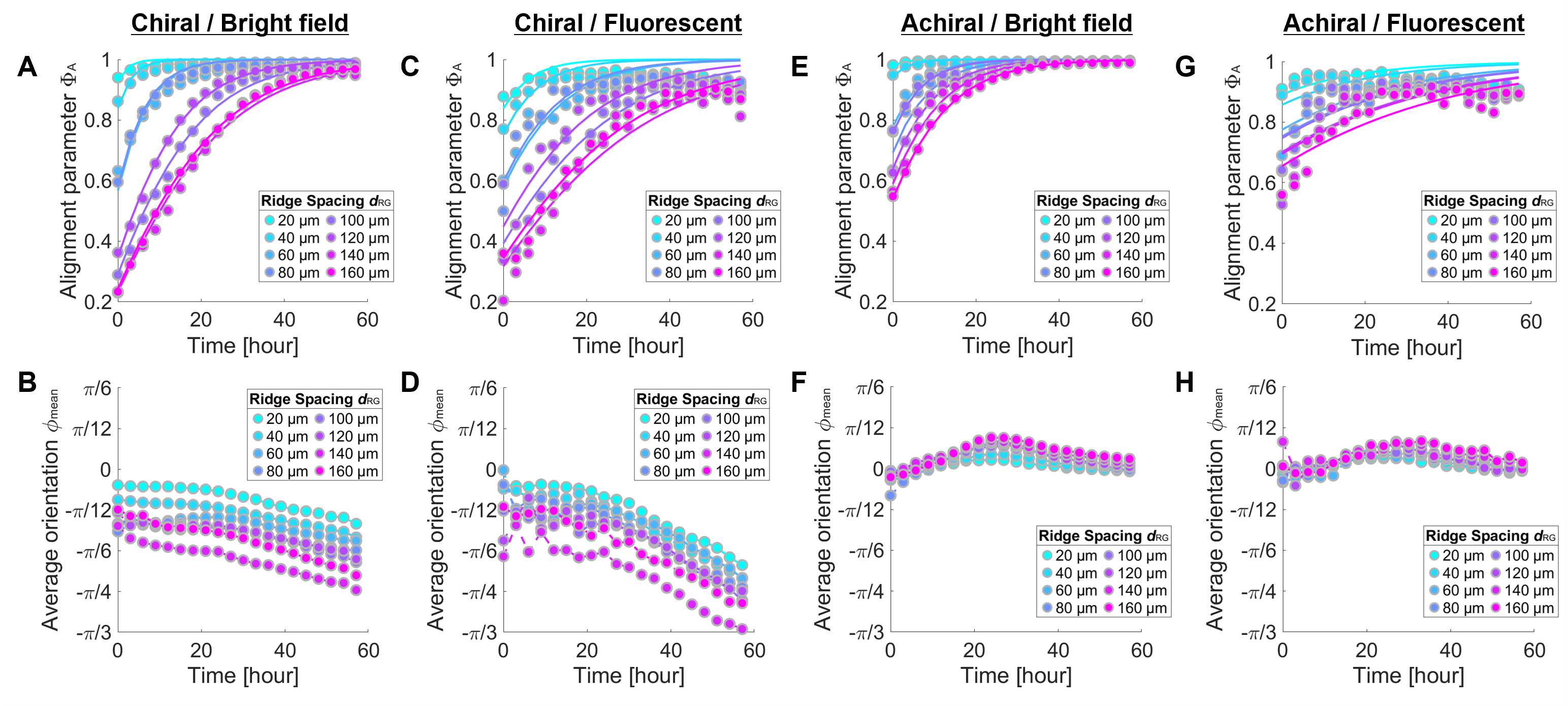} 

	\caption{\textbf{The alignment parameter and mean director angle of untreated chiral cells and chirality-suppressed cells.}
		The alignment parameter $\Phi_A=|\langle e^{2i\phi}\rangle|$ and mean director angle ${\phi}_{\text{mean}}=\tfrac{1}{2}\arg\langle e^{2i\phi}\rangle$, averaged over three positions on the same substrate, on parallel ridges with $d_{\mathrm{RG}}$ from 20 to \SI{160}{\micro\meter}. Angle brackets denote a spatial average over a 1.3 mm × 1.3 mm observation area.
        (\textbf{A} to \textbf{D}) Untreated cells (Chiral). $\Phi_A$ and ${\phi}_{\text{mean}}$ were calculated from orientation fields obtained from phase contrast images ({A} and {B}, respectively) and from fluorescence images of cell membranes ({C} and {D}, respectively).
        (\textbf{E} to \textbf{H}) Chirality-suppressed cells treated with 100~nM Lat A (Achiral), analyzed in the same manner from phase contrast images ({E} and {F}) and fluorescence images of cell membranes ({G} and {H}). The time evolution was measured for \SI{57}{\hour}  from the onset of imaging ($t = 0$), approximately  \SI{6}{\hour}  after cell seeding. Data from three positions on the same substrate were averaged. Solid curves in ({A}), ({C}), ({E}), and ({G}) show fits to $\Phi_A(t)=\tanh[(t+t_0)/\tau]$.
        }
	\label{fig:FigureS6} 
\end{figure}

In contrast, comparison of the probability distributions of migration speed revealed little difference between the chiral case and the achiral case (Fig. \ref{fig:FigureS4}A and B).
The comparison of the migration speeds using box plots on the two-dimensional substrate and on ridged substrates with $d_\mathrm{RG}=40, 80,$ and $\SI{160}{\micro\meter}$ revealed no consistent difference between the chiral case and the achiral case under any of the conditions examined (Fig. \ref{fig:FigureS4}C). Taken together, these results indicate that although chirality inhibition alters the migration direction of the cells, it does not impair their intrinsic motility.

\begin{figure} 
	\centering
	\includegraphics[width=\linewidth]{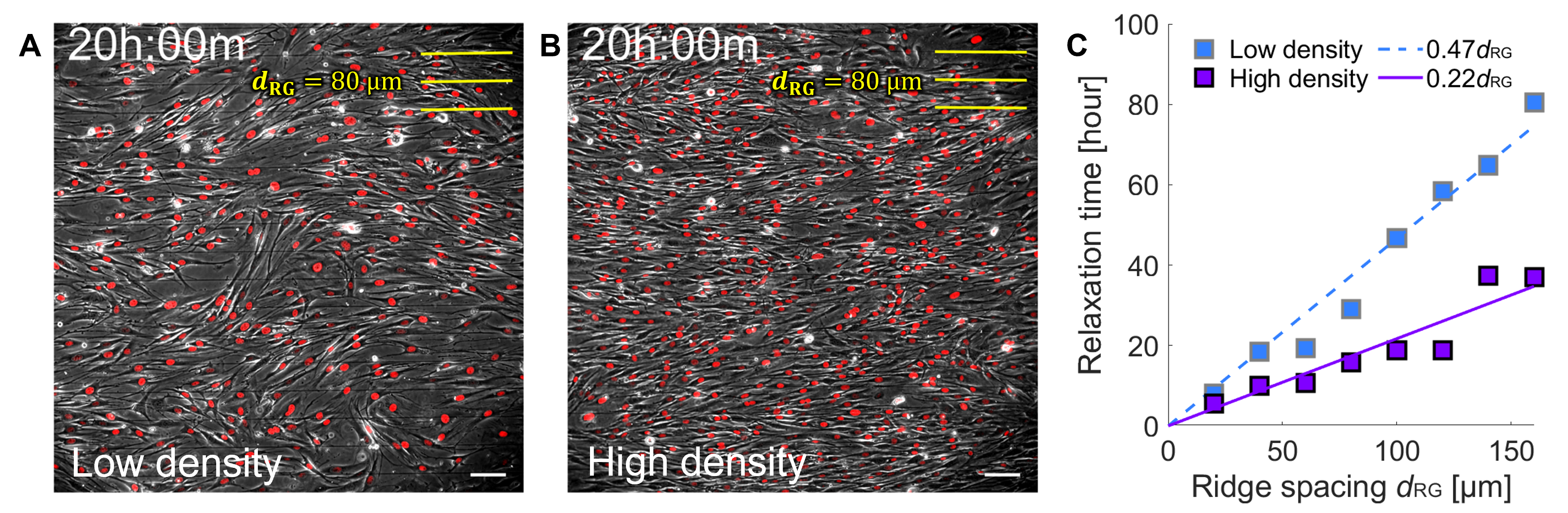} 

		\caption{
        \ienagaa{
        \textbf{Relaxation time of cell alignment under cell-division inhibition.}}
        (\textbf{A} and \textbf{B}) phase contrast images (gray) and fluorescence images of cell nuclei (red) of Chirality-suppressed cells (100 nM Lat A) treated with \SI{10}{\micro{M}} mitomycin C to inhibit cell division.
        Images were acquired \SI{20}{\hour} after seeding cells on parallel ridges with a spacing of \SI{80}{\micro\meter} at densities of ({A}) $1.0\times10^5$ cells/mL (low density) and ({B}) $2.0\times10^5$ cells/mL (high density).
        (\textbf{C}) Alignment relaxation time $\tau$ obtained by fitting $\Phi_A=\tanh[(t+t_0)/\tau]$ to the temporal evolution of the alignment parameter $\Phi_A$ over the first \SI{30}{\hour}. Scale bars: \SI{100}{\micro\meter}.}      
	\label{fig:FigureS11} 
\end{figure}

\begin{figure} 
	\centering
	\includegraphics[width=1.1\linewidth]{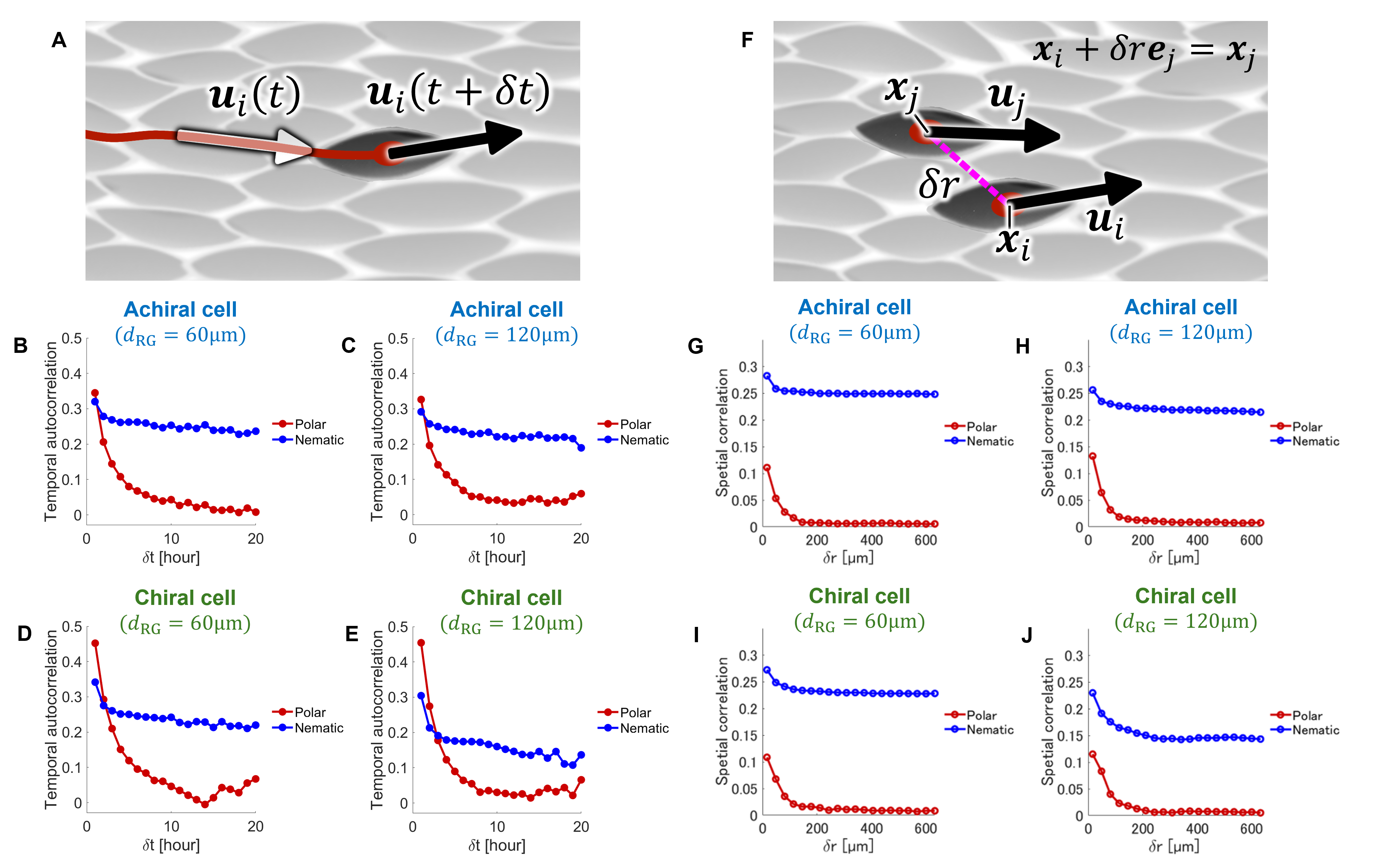} 

		\caption{\textbf{Temporal and spatial correlations of cell migration in chiral and chirality-suppressed cell layers.}
        Correlations of the migration direction were analyzed for chirality-suppressed cells treated with 100~nM Lat A (Achiral) and untreated cells (Chiral) after nematic order had developed ($t=\SI{33}{\hour}$). $t = 0$ denotes the onset of imaging, approximately \SI{6}{\hour} after cell seeding. %
        Migration velocities $\bm{u}_i$ were calculated from nuclear displacements over \SI{1}{\hour} along nuclear trajectories tracked for \SI{25}{\hour}, and $\theta_{u,i}=\arg\bm{u}_i$ denotes the migration direction of cell $i$.
        (\textbf{A} to \textbf{E}) Analysis of temporal autocorrelations. ({A}) The polar temporal autocorrelation $C_{\mathrm{P}}\left(\delta t\right)=\frac{1}{N}\sum^{i,t}\left(\cos\left[\theta_{u,i}\left(t+\delta t\right)-\theta_{u,i}\left(t\right)\right]\right)$ and nematic temporal autocorrelation $C_{\mathrm{N}}\left(\delta t\right)=\frac{1}{N}\sum^{i,t}\cos\left[2\left(\theta_{u,i}\left(t+\delta t\right)-\theta_{u,i}\left(t\right)\right)\right]$ were calculated from the migration directions $\theta_{u,i}(t)$.
        ({B} and {C}) Temporal autocorrelations of achiral cells and ({D} and {E}) those of chiral cells on ridge-patterned substrates with $d_{\rm RG}=60,\SI{120}{\um}$.
        (\textbf{F} to \textbf{J}) Analysis of spatial correlations. ({F}) The polar spatial correlation $C_{\mathrm{P}}\left(\delta r\right)=\frac{1}{N}\sum^{\mathrm{i}\neq j}\left(\cos\left[\theta_{u,i}\left(\boldsymbol{x}_{i}\right)-\theta_{u,j}\left(\boldsymbol{x}_{i}+\delta r \boldsymbol{e}_{j}\right)\right]\right)$ and nematic spatial correlation $C_{\mathrm{N}}\left(\delta r\right)=\frac{1}{N}\sum^{\mathrm{i}\neq j}\left(\cos\left[2\left(\theta_{u,i}\left(\boldsymbol{x}_{i}\right)-\theta_{u,j}\left(\boldsymbol{x}_{i}+\delta r \boldsymbol{e}_{j}\right)\right)\right]\right)$ were calculated from the migration directions of different cells at the same time point as functions of the intercellular distance $\delta{r}$.
        (\textbf{G} and \textbf{H}) Achiral and (\textbf{I} and \textbf{J}) chiral cells on parallel ridges with $d_{\mathrm{RG}}=\SI{60}{\micro\meter}$ ({G} and {I}) and \SI{120}{\micro\meter} ({H} and {J}).
        Under all conditions, $C_{\mathrm{P}}(\delta r)$ decays to nearly zero within $\delta r\approx 100$--\SI{150}{\micro\meter}, much shorter than the obstacle radii ($R=300$ and \SI{500}{\micro\meter}), whereas $C_{\mathrm{N}}(\delta r)$ remains finite up to $\delta r=\SI{600}{\micro\meter}$. 
        }
	\label{fig:FigureS7} 
\end{figure}

\ienagaa{
\subsection*{Supplementary note 3: Density dependence of alignment relaxation under cell division inhibition}
The development of ridge-induced alignment is characterized by the alignment relaxation time $\tau$ extracted from the temporal evolution of the alignment parameter $\Phi_A \equiv \left|\langle e^{2i\phi} \rangle\right|$, as described in Fig. 2.
To examine the dependence of this relaxation dynamics on cell density, we inhibited cell division by treatment with \SI{10}{\micro{M}} Mitomycin C and suppressed cellular chirality with \SI{100}{nM} Latrunculin A.
Cells were seeded on parallel ridges at two densities: $1.0\times10^5$ cells/mL (low density) and $2.0\times10^5$ cells/mL (high density).
At low density, alignment along the ridges was observed even below confluence (Fig. \ref{fig:FigureS11}A).
At high density, stronger nematic order developed over the same period (Fig. \ref{fig:FigureS11}B).
The relaxation time $\tau$ scaled linearly with the ridge spacing $d_{\rm RG}$ as $\tau\approx0.47d_{\rm RG}$ at low density and $\tau\approx0.22d_{\rm RG}$ at high density, indicating an approximately twofold difference in the relaxation time at a given ridge spacing (Fig. \ref{fig:FigureS11}C).
These results suggest that the increase in cell density through cell proliferation accelerates the development of unidirectional alignment.
Nevertheless, the linear scaling between the relaxation time and ridge spacing persisted even at sub-confluent cell densities.
}

\subsection*{Supplementary note \matsukiyoo{4}: Derivation of the equation to determine the defect position}
\label{derivation_of_the_equation_to_determine_the_defect_position}
The Halperin-Mazenko (HM) formalism gives the defect velocity in terms of the order parameter.
According to the HM formalism applied to the nematic order parameter in Ref.~\cite{angheluta2021role}, the defect velocity can be written as
\begin{equation}
	\label{hm_formula}
	v=
	\left.\frac{
		- \bar{\partial}\bar{\psi}\partial_{t}\psi + \bar{\partial}\psi\partial_{t}\bar{\psi}
	}{
		\partial\psi\bar{\partial}\bar{\psi} - \partial\bar{\psi}\bar{\partial}\psi
	}\right|_{z=z_{\rm d}},
\end{equation}
where $v=v_x + i v_y$ is the complex velocity of the defect core, $z=x+iy$ is the complex spatial coordinate, a simplified notation of the spatial derivatives ($\partial\equiv\partial/\partial z$, $\bar{\partial}\equiv\partial/\partial\bar{z}$) is used, $\psi=Q_{xx}+iQ_{xy}$ is the complex nematic order parameter, and $|_{z=z_{\rm d}}$ indicates that the right hand side (r.h.s.) of Eq.~(\ref{hm_formula}) is evaluated at the focused defect core $z=z_{\rm d}$.

The time derivatives, $\partial_t \psi$ and $\partial_t \bar{\psi}$, in the r.h.s. of Eq.~(\ref{hm_formula}) are evaluated by the Beris-Edwards equation rewritten in terms of the complex order parameter $\psi$ and the complex flow field $u\equiv u_x + i u_y$:
\matsukiyoo{
\begin{equation}
\label{be_complex}
    \left.\partial_t \psi\right|_{z=z_{\rm d}} = \left.\left(
    -u\partial\psi -\bar{u}\bar{\partial}\psi + \lambda\bar{\partial}u
    + 4\partial\bar{\partial}\psi +\frac{c_{\rm{RG}}}{2}e^{2i\varphi_{\mathrm{c}}}
    \right)\right|_{z=z_{\rm d}},
\end{equation}
}
where $\varphi_{\mathrm{c}}$ is the angle between the ridge direction and the $x$ axis.

Similar to Refs.~\cite{angheluta2021role,matsukiyo2026defect}, the spatial derivatives of $\psi$ in Eqs.~(\ref{hm_formula}) and (\ref{be_complex})
are evaluated under the assumption that
\matsukiyoo{
\begin{enumerate}
    \item the scalar order parameter has a linear profile near the defect core ($S=\left|z-z_{\rm d}\right|$), and
    \item the director angle $\phi$ has the following form
    \begin{equation}
        \label{minimizer_of_Frank}
        \phi = \phi_\mathrm{Frank} + \phi_\mathrm{chiral},\quad\text{where}\quad
        \phi_\mathrm{Frank} = \frac{i}{2}\sum_{j=0}^{4}q_j \log\left(
        \frac{
            \overline{z-z_j}
        }{
            z-z_j
        }
        \right)+\phi_{0}
    \end{equation}
    and $\phi_\mathrm{chiral}$ is the correction term to $\phi_\mathrm{Frank}$ due to the chirality. We assume $|\phi_\mathrm{chiral}|\ll 1$.
    $\phi_\mathrm{Frank}$ in Eq.~(\ref{minimizer_of_Frank}) minimizes the Frank free energy $\propto\int dV (\bm{\nabla}\phi)^2$,
    i.e., it is a solution of the Laplace equation $\bm{\nabla}^{2}\phi=0$ which satisfies the tangential anchoring on the surface of the obstacle. The parameters in $\phi_\mathrm{Frank}$ are
    $q_0=q_1=q_3=q_4=-1/2$, $q_2=+2$,
    $z_0=z_{\rm d}=R_{\mathrm{d}}$,
    $z_1 = R^2/R_{\mathrm{d}}$,
    $z_2=0$,
    $z_3=-R^2/R_{\mathrm{d}}$,
    $z_4=-R_{\mathrm{d}}$
    and $\phi_0=0$.
    Although applicable only to cases in the absence of ridge confinement and active flow, \matsukiyoo{Eq.(\ref{minimizer_of_Frank})} provides a tractable reference configuration for evaluating their perturbative contributions to defect positioning.
\end{enumerate}
}

Under the above assumptions, we can obtain the following expressions.
\matsukiyoo{
\begin{equation}
\begin{split}
    \label{spatial_derivatives}
    \left.\partial\psi\right|_{z=z_{\mathrm{d}}}&=0,\\
    \left.\bar{\partial}\psi\right|_{z=z_{\mathrm{d}}}&=\left.e^{2i\tilde{\phi}_\mathrm{Frank}+2i\phi_\mathrm{chiral}}\right|_{z=z_{\mathrm{d}}},\\
    \left.\partial\bar{\partial}\psi\right|_{z=z_{\mathrm{d}}}
    &=\left.2i\left(\partial\tilde{\phi}_\mathrm{Frank}+\partial\phi_\mathrm{chiral}\right)
    e^{2i\tilde{\phi}_\mathrm{Frank}+2i\phi_\mathrm{chiral}}\right|_{z=z_{\mathrm{d}}},\\
    \left.e^{2i\tilde{\phi}_\mathrm{Frank}+2i\phi_\mathrm{chiral}}\right|_{z=z_{\mathrm{d}}}&
    =\left.+e^{2i\phi_\mathrm{chiral}}\right|_{z=z_\mathrm{d}},
\end{split}
\end{equation}
}
where
\begin{equation}
    \label{Theta_tilde}
        \tilde{\phi}_\mathrm{Frank} = \frac{i}{2}\sum_{j=1}^{4}q_j \log\left(
        \frac{
            \overline{z-z_j}
        }{
            z-z_j
        }
        \right)
        +\phi_{0}.
\end{equation}
Substituting Eqs.(\ref{be_complex}) and (\ref{spatial_derivatives}) into Eq.~(\ref{hm_formula}), we can obtain
\matsukiyoo{
\begin{equation}
	\label{hm_formula2}
	v = \left.\left\{+8i\left(\bar{\partial}\tilde{\phi}_\mathrm{Frank}+\bar{\partial}\phi_\mathrm{chiral}\right) - \frac{c_{\rm{RG}}}{2}e^{-2i\varphi_{\mathrm{c}}}+u
    -e^{2i\phi_\mathrm{chiral}}\lambda\partial\bar{u}\right\}\right|_{z=z_d},
\end{equation}
where we made the approximation that $e^{2i\phi_\mathrm{chiral}}(c_\mathrm{RG}/2)e^{-2i\varphi_\mathrm{c}}\simeq (c_\mathrm{RG}/2)e^{-2i\varphi_\mathrm{c}}$, i.e., ignored the higher-order terms with respect to $\phi_\mathrm{chiral}$ and $c_\mathrm{RG}$.

The correction due to the chirality $\phi_\mathrm{chiral}$ can be calculated as follows:
The time evolution of $\phi$ can be approximately written as, in the dimensionless form,
\begin{equation}
    \partial_t \phi = - \frac{\delta F}{\delta\phi} + \frac{c_\mathrm{chiral}}{2},\quad
    F \equiv \int dV \left\{
    4S_{0}^{2}\left(\bm{\nabla}\phi\right)^{2} - 2S_{0}c_\mathrm{RG}\cos^{2}\phi
    \right\},
\end{equation}
where $c_\mathrm{chiral}$ is the strength of chirality (see Supplementary note 5).
The stationary profile is given by $\partial_{t}\phi=0$, which yields
\begin{equation}
    \label{stationary_phi}
    \bm{\nabla}^{2}\phi - \frac{c_\mathrm{RG}}{4S_{0}} \sin\left(2\phi\right) + \frac{c_\mathrm{chiral}}{16S_{0}^{2}} = 0.
\end{equation}
Substituting $\phi = \phi_\mathrm{Frank} + \phi_\mathrm{chiral}$ into Eq. (\ref{stationary_phi}), we obtain
\begin{equation}
    \label{equation_phi_chiral}
    \bm{\nabla}^{2}\phi_\mathrm{chiral} + \frac{c_\mathrm{chiral}}{16S_{0}^{2}} \simeq 0\quad
    \text{on $x$ axis},
\end{equation}
where we have ignored the higher-order terms of $\phi_\mathrm{chiral}$ and $c_\mathrm{RG}$.
We assume $\phi_\mathrm{chiral}$ does not depend on the azimuthal coordinate $\theta$; $\phi_\mathrm{chiral} = \phi_\mathrm{chiral}\left(r\right)$ since the chiral term uniformly rotates the director field. Under this assumption, we can integrate Eq. (\ref{equation_phi_chiral}) to obtain
\begin{equation}
    \phi_\mathrm{chiral}\simeq -\frac{c_\mathrm{chiral}}{64S_{0}^{2}}r^{2} + \mathcal{A}\ln{r} + \mathcal{B},
\end{equation}
where $\mathcal{A}$ and $\mathcal{B}$ are constants.
Imposing the boundary condition $\phi_\mathrm{chiral}\left(r=R\right)=0$, and
requiring that $\phi_\mathrm{chiral}$ vanishes when $c_\mathrm{chiral}=0$,
we obtain
\begin{equation}
    \label{phi_chiral}
    \phi_\mathrm{chiral} \simeq -\frac{c_\mathrm{chiral}}{64S_{0}^{2}}\left(r^{2}-R^{2}\right)
    + \frac{c_\mathrm{chiral}\mathcal{C}^{2}}{64S_{0}^{2}}\ln{\frac{r^2}{R^2}}
    = \frac{c_\mathrm{chiral}}{64S_{0}^{2}}
    \left\{
    - \left(z\bar{z}-R^{2}\right) + \mathcal{C}^{2}\ln{\frac{z\bar{z}}{R^{2}}}
    \right\}
\end{equation}
up to the first order of $c_\mathrm{chiral}$,
where $\mathcal{C}$ is a constant defined by $c_\mathrm{chiral}\mathcal{C}^{2}/(32S_{0}^{2})\equiv\mathcal{A}$.
}

We then evaluate the flow field at $z=z_{\mathrm{d}}=z_{0}=R_{\mathrm{d}}$ as the one generated by the nearest \ytmm{image} defect at $z=z_1=R^2/R_{\mathrm{d}}$.
For this calculation, it is convenient to introduce the complex coordinate $\hat{z}\equiv z-z_{1}$ whose origin is at the core of the defect $j=1$. Hereafter, the quantities in this coordinate system are denoted by a hat.

For simplicity, we use the Stokes equation without viscosity,
\matsukiyoo{
\begin{equation}
    \label{stokes_complex}
    \hat{u}=-2\zeta\hat{\partial}\hat{\psi}=-2\zeta\hat{\partial}\left(\hat{S}e^{2i\hat{\phi}}\right)
    \quad(\hat{\partial}\equiv\partial/\partial\hat{z}),
\end{equation}
}
and ignore the deformation of the defect $j=1$ due to the other defects, that is, we assume the following orientation field $\hat{\phi}$ around the defect $j=1$:
\begin{equation}
    \hat{\phi}=\frac{i}{2}\left(-\frac{1}{2}\right)\log\left(\frac{\bar{\hat{z}}}{\hat{z}}\right)+\frac{\pi}{2}.
    \label{eq:phi_1}
\end{equation}
Substituting $\hat{S}=S_{0}$ and Eq.~(\ref{eq:phi_1}) into Eq.~(\ref{stokes_complex}) yields
\begin{equation}
    \label{uhat}
    u\left(z,\bar{z}\right)
    =\hat{u}\left(\hat{z},\bar{\hat{z}}\right)
    =-\zeta S_{0}\frac{e^{i\arg\bar{\hat{z}}}}{\hat{z}}
    \quad (\hat{z}=z-z_1).
\end{equation}
Setting $z=z_{0}$, that is, $\hat{z}=z_{0}-z_{1}=R_{\mathrm{d}}-R^{2}/R_{\mathrm{d}}$, in Eq.~(\ref{uhat}), we obtain
\begin{equation}
    \label{uhat2}
    \left.u\right|_{z=z_{0}}
    = \left.\hat{u}\right|_{\hat{z}=z_{0}-z_{1}}
    = -\frac{\zeta S_{0}}{R_{\mathrm{d}}-R^{2}/R_{\mathrm{d}}}.
\end{equation}
\matsukiyoo{Substituting Eqs. (\ref{Theta_tilde}), (\ref{phi_chiral}), (\ref{uhat}) and (\ref{uhat2}) into Eq.~(\ref{hm_formula2}), neglecting the spatial-derivative term of $u$ and imposing the stationary condition $v=0$, we obtain the force-balance relation
\begin{equation}
\begin{split}
    \label{hm_formula3}
    &-4\left(
	\frac{-1/2}{R_{\mathrm{d}} - R^2/R_{\mathrm{d}}}
	+\frac{+2}{R_{\mathrm{d}}}
	+\frac{-1/2}{R_{\mathrm{d}} + R^2/R_{\mathrm{d}}}
	+\frac{-1/2}{2R_{\mathrm{d}}}
	\right)\\
    &+i\frac{c_\mathrm{chiral}}{8S_{0}^{2}}\left(-R_\mathrm{d}+\frac{\mathcal{C}^{2}}{R_\mathrm{d}}\right)
	- \frac{c_{\rm{RG}}}{2}e^{-2i\varphi_{\mathrm{c}}}
	-\frac{S_0 \zeta}{R_{\mathrm{d}} - R^2/R_{\mathrm{d}}}
	=0.
\end{split}
\end{equation}}
The real part of Eq. (\ref{hm_formula3}) is the equation to determine the defect position $R_{\mathrm{d}}$
for given \ytmm{ridge coupling strength} $c_{\rm{RG}}$, chirality $\varphi_{\mathrm{c}}$ and activity $\zeta$.
\begin{equation}
	\label{hm_formula4}
	-4\left(
	\frac{-1/2}{R_{\mathrm{d}} - R^2/R_{\mathrm{d}}}
	+\frac{+2}{R_{\mathrm{d}}}
	+\frac{-1/2}{R_{\mathrm{d}} + R^2/R_{\mathrm{d}}}
	+\frac{-1/2}{2R_{\mathrm{d}}}
	\right)
	- \frac{c_{\rm{RG}}}{2}\cos\left(2\varphi_{\mathrm{c}}\right)
	-\frac{S_0 \zeta}{R_{\mathrm{d}} - R^2/R_{\mathrm{d}}}
	=0.
\end{equation}
The numerical solutions of Eq.~(\ref{hm_formula4}) by the bisection method are shown in Fig.~\ref{fig:calc_result_force_balance}.
For the equilibrium liquid crystal ($c_{\rm{RG}}=0$ and $\zeta=0$), Eq.~(\ref{hm_formula4}) reduces to
\begin{equation}
	\label{hm_formula_passive_without_ridge}
	\frac{-1/2}{R_{\mathrm{d}} - R^2/R_{\mathrm{d}}}
	+\frac{+2}{R_{\mathrm{d}}}
	+\frac{-1/2}{R_{\mathrm{d}} + R^2/R_{\mathrm{d}}}
	+\frac{-1/2}{2R_{\mathrm{d}}}
	=0.
\end{equation}
Eq.~(\ref{hm_formula_passive_without_ridge}) can be solved analytically, and gives the $-1/2$ physical defect position at the steady state as
\begin{equation}
    R_{\mathrm{d},0} = \sqrt[4]{7/3}R.
\end{equation}
\matsukiyoo{The imaginary part of the l.h.s. of Eq. (\ref{hm_formula3}) reads
\begin{equation}
    \label{force_balance_imag_part}
    \frac{c_\mathrm{chiral}}{8S_{0}^{2}}\left(-R_\mathrm{d}+\frac{\mathcal{C}^{2}}{R_\mathrm{d}}\right)
    + \frac{c_\mathrm{RG}}{2}\sin\left(2\varphi_\mathrm{c}\right)=0,
\end{equation}
where $\mathcal{C}>R_\mathrm{d}$.
Eq. (\ref{force_balance_imag_part}) represents the balance between the chirality-induced elastic force that rotates the defect, and the ridge-alignment force that restores the defect to the achiral position.
}

\subsection*{Supplementary note \matsukiyoo{5}: Numerical simulation of orientation dynamics with chiral rotation}
As discussed in the main text, the chiral cell layer exhibits chiral rotation and the director field tilts compared to the achiral cell. To incorporate this chirality of the cell into our numerical simulation, we introduce the following term to the r.h.s. of Eq.~(\ref{EdwardsBerisEq_maintext}).
\begin{equation}
    c_{\mathrm{chiral}}\bm{Q}\cdot\bm{\epsilon},
\end{equation}
where $c_{\mathrm{chiral}}$ is the strength of chirality and $\bm{\epsilon}$ is the Levi-Civita symbol, defined by $\epsilon_{xy}=+1$, $\epsilon_{yx}=-1$, $\epsilon_{xx}=\epsilon_{yy}=0$.

Fig. \ref{fig:simulation_chiral} shows the dependence of the defect distance $R_{\mathrm{d}}$ (Fig. \ref{fig:simulation_chiral}A) and the angular defect position $\theta_{\mathrm{d}}$ (Fig. \ref{fig:simulation_chiral}B) on the reciprocal of the \ytmm{ridge coupling strength} $1/c_{\mathrm{RG}}$.
The defect position $R_{\mathrm{d}}$ increased with the increase of $1/c_{\mathrm{RG}}$ in both chiral and achiral cases, as observed in the achiral case (Fig. \ref{fig:Figure4}F). 

\begin{figure}
    \centering
    \includegraphics[width=0.99\linewidth]{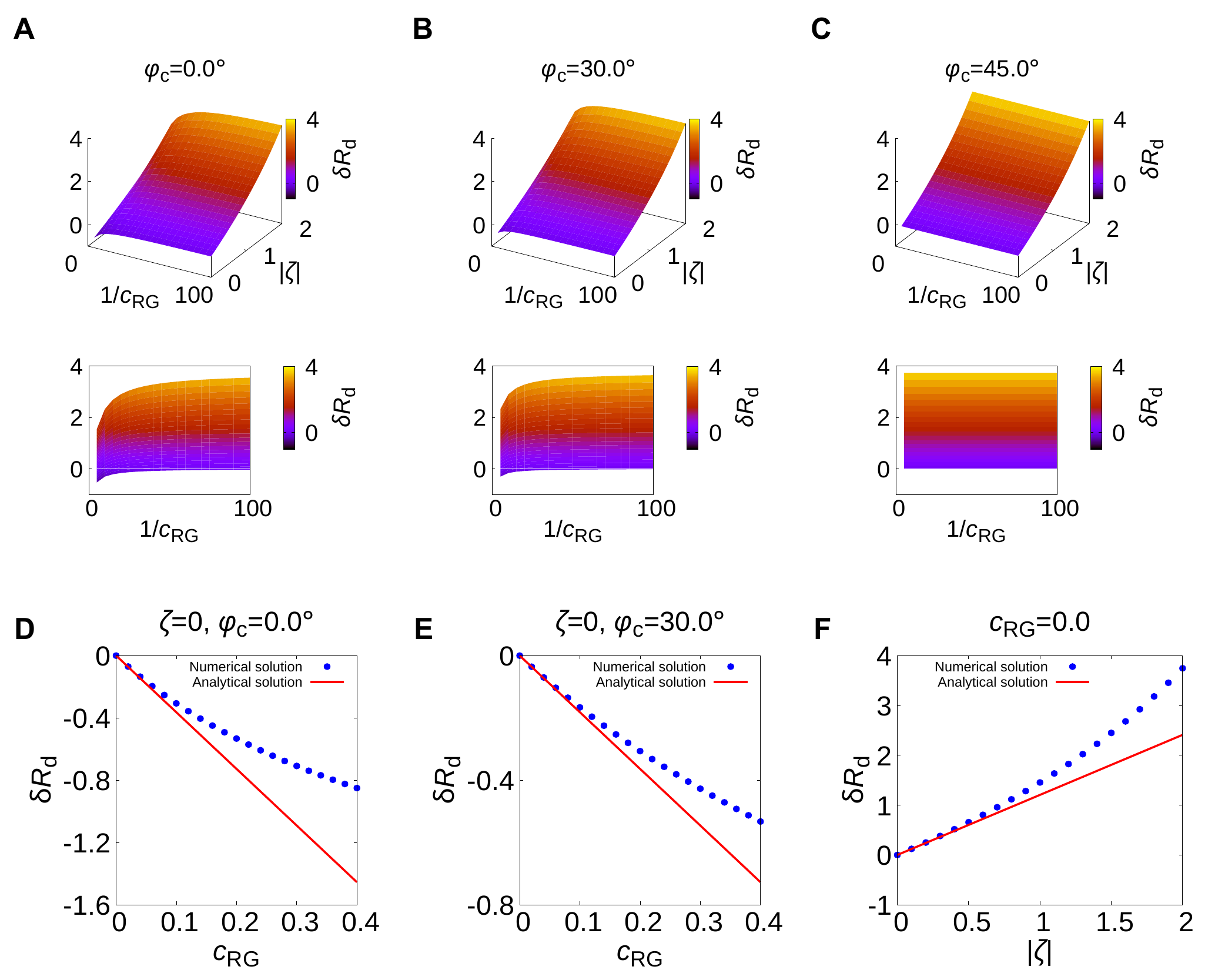}
    \caption{
    \textbf{Numerical solutions of the force balance \matsukiyoo{equation}, Eq. (\ref{hm_formula4}).} We solved Eq. (\ref{hm_formula4}) by the bisection method, varying the ridge-alignment strength $c_{\mathrm{RG}}$, the chirality $\varphi_{\mathrm{c}}$ and the activity $\zeta$. (\textbf{A} to \textbf{C}) Upper figures show the dependence of $\delta R_{\mathrm{d}}\equiv R_{\mathrm{d}}-R_{\mathrm{d},0}$ on $c_{\mathrm{RG}}$ and $\zeta$ for three values of \matsukiyoo{$\varphi_\mathrm{c}$:} ({A}) $\varphi_{\mathrm{c}}=0^{\circ}$, ({B}) $\varphi_{\mathrm{c}}=30^{\circ}$, and ({C}) $\varphi_{\mathrm{c}}=45^{\circ}$. The lower figures show the same colormap viewed from the negative side of the $|\zeta|$ axis. The white horizontal lines indicate the passive reference $\delta R_{\mathrm{d}}=0$. (\textbf{D} to \textbf{F}) Comparison of the numerical solution (blue dots) and the analytical solution \matsukiyoo{Eq. (\ref{force_balance_first_order_chiral})} up to the first order (red line) for ({D}) $\zeta=0$ and $\varphi_{\mathrm{c}}=0^{\circ}$, ({E}) $\zeta=0$ and $\varphi_{\mathrm{c}}=30^{\circ}$, ({F}) $c_{\mathrm{RG}}=0$.
    }
    \label{fig:calc_result_force_balance}
\end{figure}

\begin{figure}
    \centering
    \includegraphics[width=0.99\linewidth]{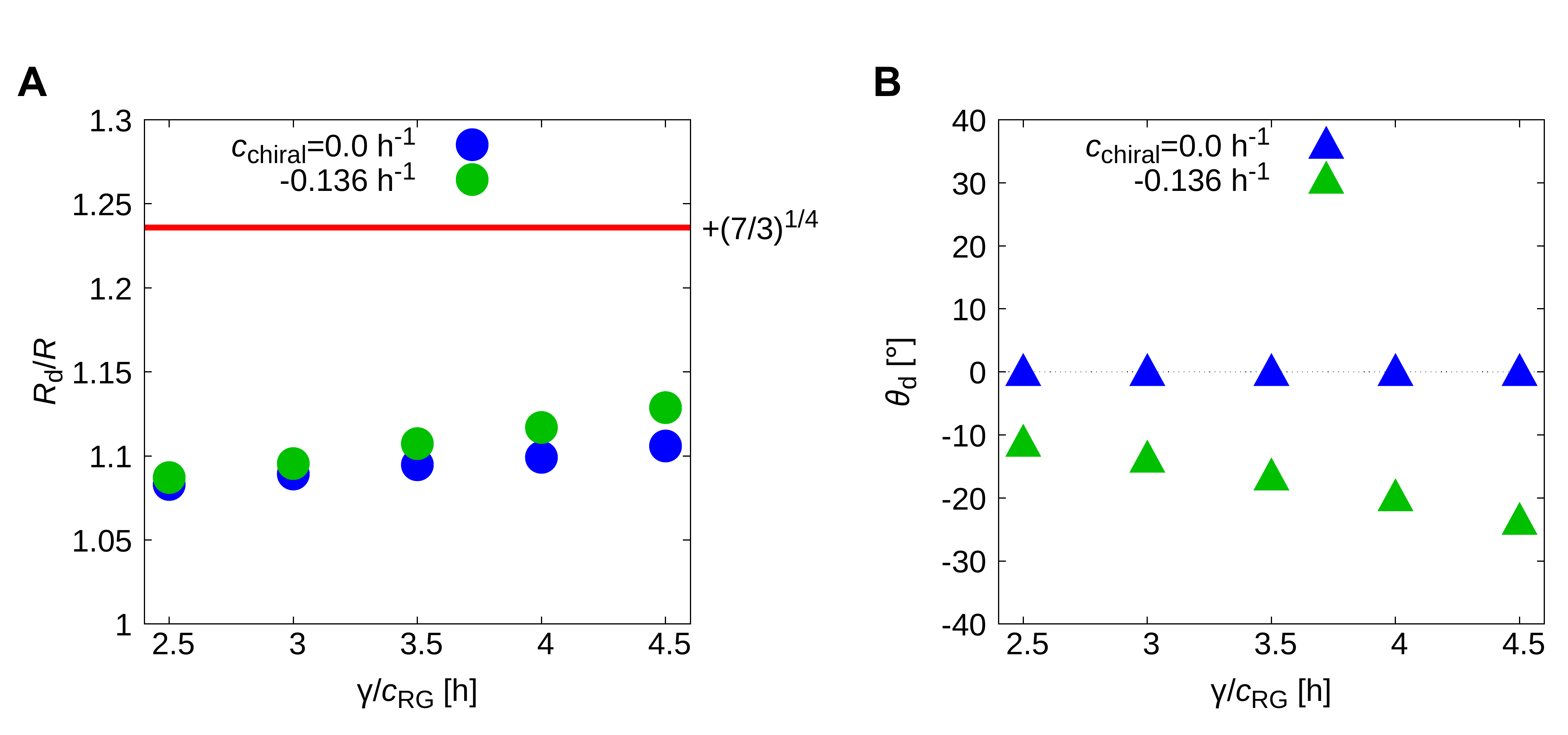}
    \caption{
    \textbf{Numerical simulation of defect positioning coupled with chiral rotation.}
    (\textbf{A}) The dependence of $R_{\mathrm{d}}$ on the inverse of the ridge-alignment strength $c_{\mathrm{RG}}$ in the chiral (\matsukiyoo{$c_{\mathrm{chiral}}=\SI{-0.136}{\hour^{-1}}$}, green dots) and the achiral (\matsukiyoo{$c_{\mathrm{chiral}}=\SI{0}{\hour^{-1}}$}, blue dots) cases. The red horizontal line indicates the ridge-free passive reference $R_{\mathrm{d},0}=\sqrt[4]{7/3}R$.
    (\textbf{B}) The dependence of $\theta_{\mathrm{d}}$ on the inverse of the ridge-alignment strength $c_{\mathrm{RG}}$ in the chiral (\matsukiyoo{$c_{\mathrm{chiral}}=\SI{-0.136}{\hour^{-1}}$}, green triangles) and the achiral (\matsukiyoo{$c_{\mathrm{chiral}}=\SI{0}{\hour^{-1}}$}, blue triangles) cases. \matsukiyo{({A}) and ({B}) are obtained at \matsukiyoo{$t=\SI{2000}{\hour}$}, at which the system has settled in a stationary state.}
    }
    \label{fig:simulation_chiral}
\end{figure}

$R_{\rm d}$ in the chiral case was larger than that in the achiral case, consistent with the force-balance equation~(Fig. \ref{fig:calc_result_force_balance}). In addition, the magnitude of the angular defect position $\theta_{\mathrm{d}}$ increased with the increase of $1/c_{\mathrm{RG}}$ in the chiral case (Fig.~\ref{fig:simulation_chiral}B).

\ytmm{At sufficiently weak ridge coupling, chiral rotation can destabilize the stationary defect configuration, resulting in oscillatory or rotational defect dynamics. We therefore restricted the comparison in Fig.~\ref{fig:simulation_chiral} to the parameter range in which the defect pair relaxed to a stationary tilted configuration. This allows the effect of chirality on the
stationary defect position to be evaluated.}

\subsection*{Supplementary note \matsukiyoo{6}: Details of numerical simulation}
\subsubsection*{Basic equations}
In the continuum description of the C2C12 cell population,
the orientational order and the translational collective motion can be described, respectively,
by the tensor order parameter $\bm{Q}$ and the velocity field $\bm{u}$.
In the two dimensional system, the tensor order parameter $\bm{Q}$ is defined by $\bm{Q}=S\left( 2\bm{n}\bm{n}-\bm{1} \right)$,
where $S$, $\bm{n}$ and $\bm{1}$ are the scalar order parameter, the director and the unit tensor, respectively.
The scalar order parameter $S$ represents the degree of the orientational order.
In our choice of coefficients, $S=0$ and $S=1/\sqrt{2}$ correspond to, respectively, the isotropic state and the perfect nematic order state.
The director $\bm{n}$ represents the mean direction of constituents and
has no distinction between head and tail, which allows topological defects of half-integer charges.
Note that this head-tail symmetry is automatically satisfied in the tensor formalism.

The time evolution of $\bm{Q}$ is governed by the \matsukiyoo{Beris-Edwards (BE)} equation
supplemented by the terms representing the ridge effect and the chirality of the cell:

\begin{equation}
	\begin{split}
		\label{EdwardsBerisEq}
		(\partial_t + \bm{u}\cdot\bm{\nabla})\bm{Q}
		=& \lambda\bm{E} + \bm{Q}\cdot\bm{\Omega} - \bm{\Omega}\cdot\bm{Q}
		- \frac{1}{\gamma}\left(
		\frac{\delta\mathcal{F}}{\delta\bm{Q}}
		- \frac{\bm{1}}{2}{\rm{tr}}\frac{\delta\mathcal{F}}{\delta\bm{Q}}
		\right)
		+c_{\rm{chiral}}\bm{Q}\cdot\bm{\epsilon}\\
		=& \lambda\bm{E} + \bm{Q}\cdot\bm{\Omega} - \bm{\Omega}\cdot\bm{Q}\\
		&+ \frac{1}{\gamma}
		\left[ K\bm{\nabla}^2\bm{Q} + g\left\{ 1 - {\rm{tr}}\left( \bm{Q}^2 \right)\right\}\bm{Q}
		+c_{\rm{RG}}\left( \bm{e}_{\rm{RG}}\bm{e}_{\rm{RG}} - \frac{\bm{1}}{2} \right)
		\right]
		+c_{\rm{chiral}}\bm{Q}\cdot\bm{\epsilon},
	\end{split}
\end{equation}
where
\begin{equation}
	\label{FreeEnergyEBeq}
	\mathcal{F} = \int dV \left[
		\frac{K}{2}\left( \partial_i Q_{jk} \right) \left( \partial_i Q_{jk} \right)
		+ \frac{g}{4}\left\{ 1 - {\rm{tr}}\left(\bm{Q}^{2}\right) \right\}^{2}
		- c_{\rm{RG}} \bm{e}_{\rm{RG}} \cdot \bm{Q} \cdot \bm{e}_{\rm{RG}}
		\right].
\end{equation}
In Eqs.~(\ref{EdwardsBerisEq}) and (\ref{FreeEnergyEBeq}),
$\bm{E}=\left(1/2\right)\left\{\bm{\nabla}\bm{u} + \left(\bm{\nabla}\bm{u}\right)^{T} -\left(\bm{\nabla}\cdot\bm{u}\right)\bm{1}\right\}$
is the symmetric traceless part of the flow strain rate,
$\bm{\Omega} = \left(1/2\right)\left\{\bm{\nabla}\bm{u} - \left(\bm{\nabla}\bm{u}\right)^{T}\right\}$ is the vorticity,
$\lambda$ is the flow alignment parameter,
$K$ is the elastic constant,
$\gamma$ is the rotational \matsukiyoo{viscosity},
$g$ is the strength of the ordering,
$c_{\rm{RG}}$ is the strength of the ridge effect,
$\bm{e}_{\rm{RG}}$ is the unit vector representing the ridge direction,
$c_{\rm{chiral}}$ is the strength of the chirality
and $\bm{\epsilon}$ is the Levi-Civita symbol, defined by $\epsilon_{xx}=\epsilon_{yy}=0$, $\epsilon_{xy}=+1$, $\epsilon_{yx}=-1$.
The functional $\mathcal{F}$ is composed of three terms, the elastic term, the Landau-de Gennes term driving the system to the perfect nematic order, and the ridge term.

The velocity field $\bm{u}$ is determined by the Stokes equation:
\begin{equation}
	\begin{split}
		\label{StokesEq}
		0 = \matsukiyoo{-\bm{u}}+\eta\bm{\nabla}^{2}\bm{u}-\zeta\bm{\nabla}\cdot\bm{Q},
	\end{split}
\end{equation}
where \matsukiyoo{$-\bm{u}$ represents the friction between cells and the substrate, $\eta\bm{\nabla}^{2}\bm{u}$ represents the viscous dissipation, \matsukiyoo{and} $-\zeta\bm{\nabla}\cdot\bm{Q}$ is \matsukiyoo{the force density arising from the active stress}. Note that $\eta$ and $\zeta$ are, respectively, the viscosity and the strength of activity divided by the friction coefficient.
}
$\zeta<0$ and $\zeta>0$ correspond to, respectively, the contractile and the extensile active nematics. We use $\zeta<0$ for contractile active stress throughout the paper. As in several previous studies \matsukiyoo{\cite{angheluta2021role,matsukiyo2026defect,pokawanvit2022active,srivastava2016negative}},
we use the compressible but constant density limit, and the pressure term does not appear in Eq.~(\ref{StokesEq}).

\subsubsection*{Non-dimensionalization}
\matsukiyoo{
We non-dimensionalize the basic equations, Eqs.~(\ref{EdwardsBerisEq}) and (\ref{StokesEq}), by the nematic correlation length $l_{\mathrm{N}}=\sqrt{K/g}$ and the nematic relaxation time $\tau_{\mathrm{N}}=\gamma/g$. Tildes denote dimensionless quantities in the following discussion.
Substituting
\begin{equation}
\begin{split}
    \partial_t \equiv \frac{1}{\tau_\mathrm{N}}\partial_{\tilde{t}},\quad
    \bm{\nabla} \equiv \frac{1}{l_\mathrm{N}}\tilde{\bm{\nabla}},\quad
    \bm{u} \equiv \frac{l_\mathrm{N}}{\tau_\mathrm{N}}\tilde{\bm{u}},\quad
    \bm{E} \equiv \frac{1}{\tau_\mathrm{N}}\tilde{\bm{E}},\quad
    \bm{\Omega} \equiv \frac{1}{\tau_\mathrm{N}}\tilde{\bm{\Omega}},\\
    \frac{c_\mathrm{RG}}{\gamma} \equiv \frac{1}{\tau_\mathrm{N}}\tilde{c}_\mathrm{RG},\quad
    c_\mathrm{chiral} \equiv \frac{1}{\tau_\mathrm{N}}\tilde{c}_\mathrm{chiral},\quad
    \eta \equiv l_\mathrm{N}^{2} \tilde{\eta},\quad
    \text{and}\quad
    \zeta \equiv \frac{l_\mathrm{N}^{2}}{\tau_\mathrm{N}}\tilde{\zeta}
\end{split}
\end{equation}
into Eqs.~(\ref{EdwardsBerisEq}) and (\ref{StokesEq}),
and multiplying Eqs.~(\ref{EdwardsBerisEq}) and (\ref{StokesEq}), respectively, by $\tau_\mathrm{N}$ and $\tau_\mathrm{N}/l_\mathrm{N}$,
we obtain the dimensionless BE equation
\begin{equation}
	\begin{split}
		\label{EdwardsBerisEq_2}
		(\partial_{\tilde{t}} + \tilde{\bm{u}}\cdot\tilde{\bm{\nabla}})\bm{Q}
		= \lambda\tilde{\bm{E}} + \bm{Q}\cdot\tilde{\bm{\Omega}} - \tilde{\bm{\Omega}}\cdot\bm{Q}
		+ \tilde{\bm{\nabla}}^{2}\bm{Q}
        + \left\{ 1 - {\rm{tr}}\left( \bm{Q}^2 \right)\right\}\bm{Q}
		+ \tilde{c}_\mathrm{RG}\left( \bm{e}_{\rm{RG}}\bm{e}_{\rm{RG}} - \frac{\bm{1}}{2} \right)
		+ \tilde{c}_{\rm{chiral}}\bm{Q}\cdot\bm{\epsilon}
	\end{split}
\end{equation}
and the dimensionless Stokes equation
\begin{equation}
	\begin{split}
		\label{StokesEq_2}
		0
        = - \tilde{\bm{u}}
        +\tilde{\eta}\tilde{\bm{\nabla}}^{2}\tilde{\bm{u}}
        -\tilde{\zeta}\tilde{\bm{\nabla}}\cdot\bm{Q},
	\end{split}
\end{equation}
where we used $\tau_{\mathrm{N}}K/(l_{\mathrm{N}}^{2}\gamma)=1$ and $\tau_{\mathrm{N}}g/\gamma=1$.
For simplicity, the tildes are omitted in Eqs.~(\ref{EdwardsBerisEqNondim_1}) and (\ref{StokesEqNondim_1}) (Materials and methods), and in the following discussion to rewrite Eqs.~(\ref{EdwardsBerisEq_2}) and (\ref{StokesEq_2}) in terms of the polar coordinates.
}

\subsubsection*{\matsukiyo{Basic equations in 2D polar coordinates}}
\matsukiyo{We performed numerical simulations with the obstacle using the two dimensional polar coordinates $\left( r, \theta \right)$ whose origin ($r=0$) is at the center of the obstacle.}
To avoid the anisotropy of numerical grids, we introduce $\xi\equiv\ln\left(r/R\right)$ ($R$: the radius of the obstacle), and
set the lattice spacing $\Delta\xi=\ln\left(1+\Delta\theta\right)$, where $\Delta\theta$ is the constant lattice spacing in $\theta$ direction.
It can be shown that the above choice of $\Delta\xi$ makes numerical grids isotropic throughout the system;
$
\left(r_{n+1}-r_{n}\right)/\left(r_n \Delta\theta\right)
=\{ R e^{(n+1)\Delta\xi} - R e^{n\Delta\xi} \}/(R e^{n\Delta\xi}\Delta\theta)
=1
$, where $n$ is the lattice label in the radial direction.

Rewriting Eqs.~(\ref{EdwardsBerisEq_2}) and (\ref{StokesEq_2}) in terms of $\left(\xi,\theta\right)$ \matsukiyo{coordinates},
we obtain the following equations:
\begin{equation}
	\begin{split}
		\label{EdwardsBerisEqNondim_rr}
		\partial_{{t}}Q_{rr} =&
		-\frac{e^{-\xi}}{\matsukiyoo{R}}{u}_{r}Q_{rr,\xi}
		-\frac{e^{-\xi}}{\matsukiyoo{R}}{u}_{\theta}\left(Q_{rr,\theta}-2Q_{r\theta}\right)
		+\frac{e^{-\xi}}{\matsukiyoo{R}}\frac{\lambda}{2}\left\{{u}_{r,\xi}-({u}_{r}+{u}_{\theta,\theta})\right\}\\
		& + \frac{e^{-\xi}}{\matsukiyoo{R}}\left(-{u}_{\theta,\xi}+{u}_{r,\theta}-{u}_{\theta}\right)Q_{r\theta}
		+\frac{e^{-2\xi}}{\matsukiyoo{R}^2}(\partial_{\xi\xi}+\partial_{\theta\theta}) Q_{rr}
		-\frac{4e^{-2\xi}}{\matsukiyoo{R}^2}(Q_{r\theta,\theta}+Q_{rr})
		+ \left(1-{\rm{tr}}{\bm Q}^2\right)Q_{rr}\\
		& \matsukiyo{+}\frac{c_{\rm{RG}}}{2}\cos\left(2\theta\right) - c_{\rm{chiral}}Q_{r\theta},
	\end{split}
\end{equation}
\begin{equation}
	\begin{split}
		\label{EdwardsBerisEqNondim_rtheta}
		\partial_{{t}}Q_{r\theta} =&
		-\frac{e^{-\xi}}{\matsukiyoo{R}}{u}_{r}Q_{r\theta,\xi}
		-\frac{e^{-\xi}}{\matsukiyoo{R}}{u}_{\theta}\left(Q_{r\theta,\theta}+2Q_{rr}\right)
		+\frac{e^{-\xi}}{\matsukiyoo{R}}\frac{\lambda}{2}\left\{ {u}_{\theta,\xi}+({u}_{r,\theta}-{u}_{\theta})\right\}\\
		& +\frac{e^{-\xi}}{\matsukiyoo{R}} \left({u}_{\theta,\xi}-{u}_{r,\theta}+{u}_{\theta}\right)Q_{rr}
		+\frac{e^{-2\xi}}{\matsukiyoo{R}^2}(\partial_{\xi\xi}+\partial_{\theta\theta}) Q_{r\theta}
		+\frac{4e^{-2\xi}}{\matsukiyoo{R}^2}(Q_{rr,\theta}-Q_{r\theta})
		+ \left(1-{\rm{tr}}{\bm Q}^2\right)Q_{r\theta}\\
		& \matsukiyo{-}\frac{c_{\rm{RG}}}{2}\sin\left(2\theta\right) + c_{\rm{chiral}}Q_{rr},
	\end{split}
\end{equation}
\matsukiyo{where $\bm{e}_{\mathrm{RG}}=\bm{e}_{x}$ is used,}
\begin{equation}
	\label{StokesEqNondim_r}
	0=-{u}_{r}
	+\frac{e^{-2\xi}}{\matsukiyoo{R}^2}{\eta}\left\{
		(\partial_{\xi\xi}+\partial_{\theta\theta}){u}_{r}-{u}_{r}-2{u}_{\theta,\theta}
		\right\}
	-\frac{e^{-\xi}}{\matsukiyoo{R}}{\zeta}\left(
	Q_{rr,\xi}+Q_{r\theta,\theta}+2Q_{rr}
	\right)
\end{equation}
and
\begin{equation}
	\label{StokesEqNondim_theta}
	0=-{u}_{\theta}
	+\frac{e^{-2\xi}}{\matsukiyoo{R}^2}\eta\left\{
		(\partial_{\xi\xi}+\partial_{\theta\theta}){u}_{\theta}-{u}_{\theta}+2{u}_{r,\theta}
		\right\}
	-\frac{e^{-\xi}}{\matsukiyoo{R}}{\zeta}\left(
	Q_{r\theta,\xi}-Q_{rr,\theta}+2Q_{r\theta}
	\right).
\end{equation}
The time evolution of $\bm{Q}$ is calculated by the fourth order Runge-Kutta formula \matsukiyoo{based on Eqs. (\ref{EdwardsBerisEqNondim_rr}) and (\ref{EdwardsBerisEqNondim_rtheta})}.
The Stokes equation, Eqs. (\ref{StokesEqNondim_r}) and (\ref{StokesEqNondim_theta}), is solved by eigen (a C++ template library for linear algebra).
To reduce the computation time, we solve the Stokes equation every 100 time steps,
which is justified because we focus on the final stationary state.
\subsubsection*{Parameter values}
\matsukiyoo{Unless otherwise specified, we used the parameters listed in Tables \ref{table:parameters_common}-\ref{table:parameters_polar} in our simulations.}
\matsukiyoo{
The activity and viscosity were determined based on the experimental data (Supplementary note 7), and were converted to the values in the simulation unit. The nematic relaxation time $\tau_\mathrm{N}$ was set to $1 \mathrm{h}$.
}
\begin{table}[htbp]
\centering
\caption{
\matsukiyo{
Common parameters.
\matsukiyoo{
$R$ is the radius of the obstacle in the simulation (see Table \ref{table:parameters_polar}).
$R^{\mathrm{ex}}=300$ ($\qty{}{\micro\meter}$) is the radius of the obstacle in experiments
whose results were used for the parameter determination (see Supplementary note 7).
}
}
}
\label{table:parameters_common}
\matsukiyo{
\begin{tabular}{l|l}
    \hline
    Activity $\zeta^{\mathrm{ex}}$ (in the experimental unit $\qty{}{(\micro\meter)^{2}/h}$) & $-4.5\times 10^4$ \\
    Viscosity $\eta^{\mathrm{ex}}$ (in the experimental unit $\qty{}{(\micro\meter)^{2}}$) & $8.5\times 10^5$ \\
    \matsukiyoo{Activity $\zeta$ (in the simulation unit)} & \matsukiyoo{$\zeta^{\mathrm{ex}}\left(R/R^{\mathrm{ex}}\right)^{2}$}\\
    \matsukiyoo{Viscosity $\eta$ (in the simulation unit)} & \matsukiyoo{$\eta^{\mathrm{ex}}\left(R/R^{\mathrm{ex}}\right)^{2}$}\\
    Flow alignment parameter $\lambda$ & $1.5$ \\
    \matsukiyoo{Time increment (in the simulation unit)} & \matsukiyoo{$10^{-2}$} \\
    \hline
\end{tabular}
}
\end{table}
\begin{table}[htbp]
\centering
\caption{Parameters of simulations in the Cartesian \matsukiyo{coordinates}.}
\label{table:parameters_cartesian}
\matsukiyo{
\begin{tabular}{l|l}
    \hline
    Number of lattice points in each direction & 100 \\
    Lattice spacing (in the simulation unit) & 0.4 \\
    \hline
\end{tabular}
}
\end{table}
\begin{table}[htbp]
\centering
\caption{\matsukiyoo{Parameters of simulations in the polar coordinates.}}
\label{table:parameters_polar}
\matsukiyo{
\begin{tabular}{l|l}
    \hline
    Number of lattice points in $\theta$ direction $M$ & 200\\
    Number of lattice points in $\xi$ direction & 98\\
    Lattice spacing in $\theta$ direction $\Delta\theta$ & $2\pi/M$ \\
    Lattice spacing in $\xi$ direction & $\ln(1+\Delta\theta)$ \\
    Radius of the obstacle $R$ (in the simulation unit) & $10$ \\
    \hline
\end{tabular}
}
\end{table}
\subsection*{Supplementary note \matsukiyoo{7}: Determination of the parameters in the Stokes equation}
We determined the values of the viscosity $\eta$ and the activity $\zeta$ based on the experimental observation. \matsukiyo{Here}, we describe the outline of the procedure and present the result of the parameter determination.

Let $\bm{Q}^{\rm{ex}}\left(\bm{x},i\right)$ and $\bm{u}^{\rm{ex}}\left(\bm{x},i\right)$
denote the tensor order parameter and the velocity field observed in the experiment,
where $\bm{x}$ is the spatial \matsukiyoo{coordinates} and $i$ is the sample label.
Then we solved the Stokes equation, \matsukiyoo{Eq. (\ref{StokesEq})}, using $\bm{Q}^{\rm{ex}}\left(\bm{x},i\right)$ to obtain the solution $\bm{u}_{1}\left(\bm{x},i;\zeta,\eta\right)$.
Next, we introduced a loss function of $i$th sample defined by
\begin{equation}
	\label{loss_function_sample_i}
	\Delta_{i}\left(\zeta, \eta\right) \equiv
	\dfrac{
		\int_{R_0}^{r_{\rm{max}}}\int_{0}^{2\pi}{\rm{d}}rr{\rm{d}}\theta
		\dfrac{
			\left| \bm{u}_{1}\left(\bm{x},i;\zeta,\eta\right) - \bm{u}^{\rm{ex}}\left(\bm{x},i\right) \right|^{2}
		}{
			\left| \bm{u}_{1}\left(\bm{x},i;\zeta,\eta\right) \right|
			\left| \bm{u}^{\rm{ex}}\left(\bm{x},i\right) \right|
		}
	}{
		\int_{R_0}^{r_{\rm{max}}}\int_{0}^{2\pi}{\rm{d}}rr{\rm{d}}\theta
	},
\end{equation}
which represents the difference between the velocity fields observed in the experiment ($\bm{u}^{\rm{ex}}$) and that obtained by the Stokes equation ($\bm{u}_{1}$).
The above discussion can be schematically summarized as follows.
\begin{equation}
	\label{schematics_of_concept}
	\begin{array}{ccccl}
		\bm{Q}^{\rm{ex}}\left(\bm{x}, i\right)&\rightarrow&\mathtt{Experiment}&\rightarrow&\bm{u}^{\rm{ex}}\left(\bm{x}, i\right)\quad\\
		& & & & \updownarrow\mathtt{Difference}~\Delta_{i}\left(\zeta, \eta\right)\\
		\bm{Q}^{\rm{ex}}\left(\bm{x}, i\right)&\rightarrow&\mathtt{Stokes~equation}&\rightarrow&\bm{u}_{1}\left(\bm{x}, i;\zeta,\eta\right)
	\end{array}
\end{equation}
Averaging the above loss function, Eq.(\ref{loss_function_sample_i}), over all samples,
we obtain
\begin{equation}
	\label{loss_function}
	\Delta\left(\zeta, \eta\right) = \frac{1}{N_{\rm{samp}}}\sum_{i=1}^{N_{\rm{samp}}}\Delta_{i}\left(\zeta, \eta\right),
\end{equation}
where \matsukiyoo{$N_{\rm{samp}}=272$} is the total number of samples.
The values of $\zeta$ and $\eta$ which minimize $\Delta\left(\zeta, \eta\right)$ can be regarded as their experimental values, and let us denote them by $\zeta^{\rm{ex}}$ and $\eta^{\rm{ex}}$.

\begin{figure} 
	\centering
	\includegraphics[width=0.99\linewidth]{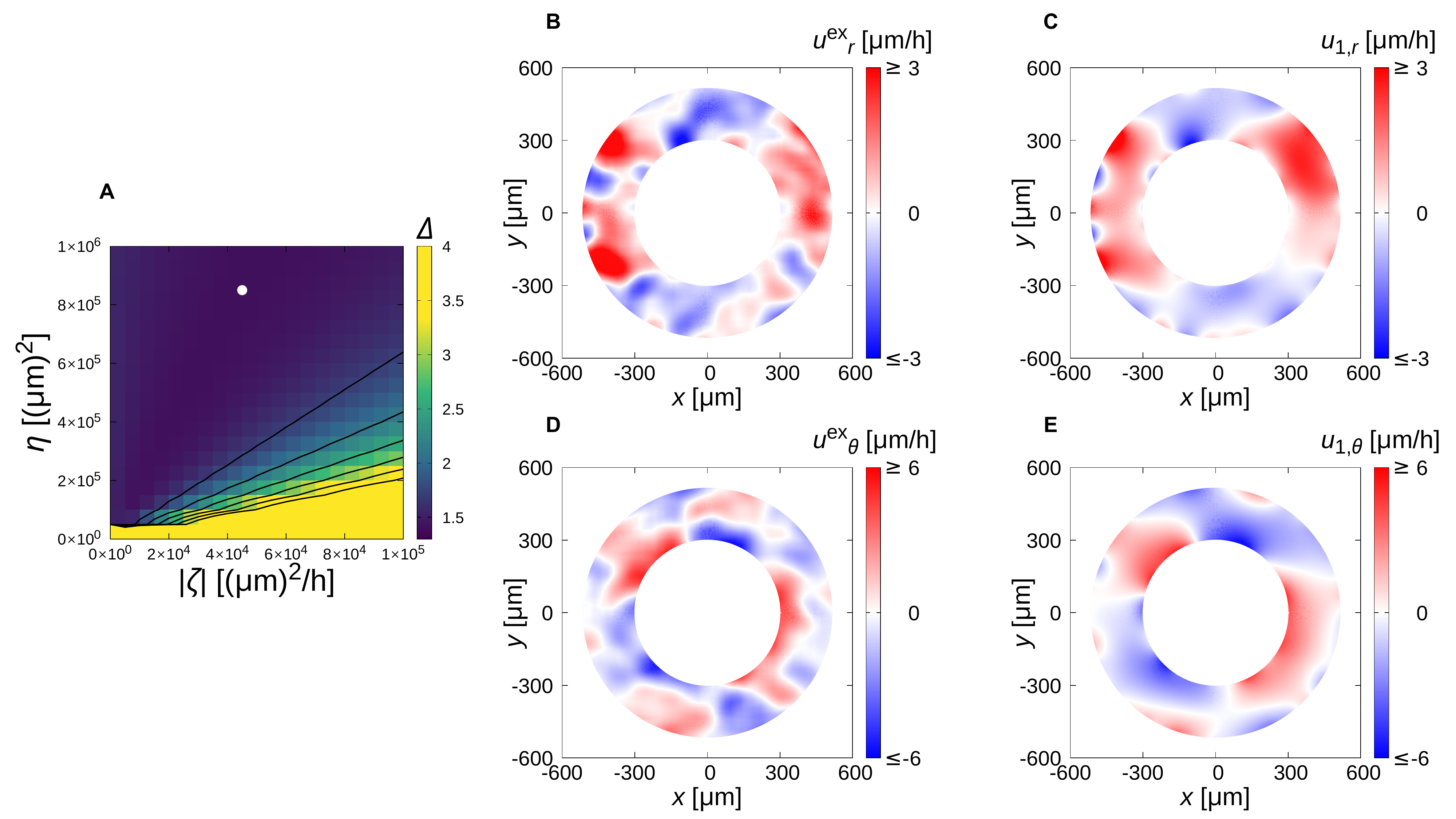}

	\caption{\textbf{Result of parameter determination.}
	(\textbf{A}) \matsukiyoo{Profile} of the sample-averaged loss function $\Delta$ defined by Eq. (\ref{loss_function}). \matsukiyoo{$\Delta$ is minimized at the white point.}
	(\textbf{B} \matsukiyoo{and} \textbf{C}) Representative examples of the radial component $u_r$ of the velocity field observed in experiment ({B}) and that obtained by the Stokes equation \matsukiyoo{Eq. (\ref{StokesEq})} with $\bm{Q}^{\mathrm{ex}}$ ({C}).
	(\textbf{D} \matsukiyoo{and} \textbf{E}) Representative examples of the azimuthal component $u_{\theta}$ of the velocity field observed in experiment ({D}) and that obtained by the Stokes equation \matsukiyoo{Eq. (\ref{StokesEq})} with $\bm{Q}^{\mathrm{ex}}$ ({E}).
	}
	\label{fig:Figure_parameter_fitting} 
\end{figure}

The resulting profile of the sample-averaged loss function $\Delta\left(\zeta,\eta\right)$ is shown in Fig.~\ref{fig:Figure_parameter_fitting}A. We identified the values of $\zeta$ and $\eta$ that minimize $\Delta\left(\zeta,\eta\right)$ \matsukiyo{as $(\zeta^{\rm{ex}},~\eta^{\rm{ex}})=(\qty{-4.5e4}{(\micro\meter)^2/h},~\qty{8.5e5}{(\micro\meter)^2})$.} Figs.~\ref{fig:Figure_parameter_fitting}B \matsukiyoo{and} D show the velocity field observed in the experiment, and Figs.~\ref{fig:Figure_parameter_fitting}C \matsukiyoo{and} E show that obtained by the Stokes equation with $\bm{Q}^{\mathrm{ex}}$. These velocity profiles agree with each other, which demonstrates that our scheme works well.

\newpage


\clearpage
\subsection*{Legends for Supplementary Movies}
\noindent\textbf{Movie S1. Ridge-guided alignment of a chirality-suppressed C2C12 cell layer.}
Time-lapse movie of chirality-suppressed C2C12 cells treated with 100~nM Lat~A (Achiral) on parallel ridges with $d_{\rm RG}=\SI{120}{\micro\meter}$ (ridges along the horizontal direction). Left: phase-contrast images overlaid with the local nematic director (blue lines), $+1/2$ defects (red comet-shaped symbols), and $-1/2$ defects (cyan trefoil symbols). The yellow lines indicate the ridge spacing. Center: map of the orientation angle $\phi$. Right: fluorescence images of cell nuclei (H2B-mCherry, red) and cell membranes (mNeonGreen-KRasCT, cyan, 20\% of the cells). Time stamps (h:min) are measured from the onset of imaging, approximately 6~h after cell seeding. Scale bars: \SI{100}{\micro\meter}.\\

\noindent\textbf{Movie S2. Formation of a $-1/2$ defect pair around a circular obstacle in a chirality-suppressed cell layer.}
Time-lapse movie of chirality-suppressed C2C12 cells (100~nM Lat~A) on parallel ridges ($d_{\rm RG}=\SI{120}{\micro\meter}$) surrounding a circular nonadhesive obstacle ($R=\SI{300}{\micro\meter}$). Panels and symbols are as in movie S1. The obstacle is shown in black in the center panel. Time stamps (h:min) are measured from the onset of imaging, approximately 24~h after cell seeding. Scale bars: \SI{100}{\micro\meter}.\\

\noindent\textbf{Movie S3. Simulated ridge-guided alignment of an achiral active nematic.}
\matsukiyoo{Numerical simulation based on the Beris--Edwards and the Stokes equations, Eqs. (\ref{EdwardsBerisEq_2}) and (\ref{StokesEq_2}), under the periodic boundary condition without an obstacle, starting from a random orientation field ($c_{\rm RG}/\gamma=\SI{0.01}{\hour^{-1}}$, $\zeta=-4.5\times10^4\SI{}{(\micro\meter)^2/\hour}$, and $c_{\rm chiral}=0$. See Tables \ref{table:parameters_common} and \ref{table:parameters_cartesian} for other parameters).
The ridge direction is along the horizontal axis.
The numbers of $+1/2$ and $-1/2$ defects denoted by $n_+$ and $n_-$, respectively, and their difference $n_+ - n_-$ are shown at the top.
(Left panel) Blue lines indicate the director, and red and cyan symbols indicate $+1/2$ and $-1/2$ defects, respectively.
(Right panel) Color map of the director angle $\phi$ with the same color code as Fig. \ref{fig:Figure4}B.}\\

\noindent\textbf{Movie S4. Simulated outward displacement of a $-1/2$ defect from its passive position by contractile flow.}
Simulation around a circular obstacle (\matsukiyoo{$R=\SI{300}{\micro\meter}$}) with tangential anchoring in a ridge-aligned achiral active nematic (\matsukiyoo{$c_{\rm RG}/\gamma=\SI{0.002}{\hour^{-1}}$, $\zeta=-4.5\times10^5\SI{}{(\micro\meter)^2/\hour}$, and $c_{\rm chiral}=0$. See Tables \ref{table:parameters_common} and \ref{table:parameters_polar} for other parameters).}
\matsukiyoo{To clearly demonstrate the shift of the defect, we set the activity $\zeta$ to a larger value than that determined by the experimental data.
The region on the right side of the obstacle is shown.
(Left panel) Blue lines indicate the director, and the cyan dot marks the core of the physical $-1/2$ defect.
(Right panel) Color map of the director angle $\phi$ with the same color code as Fig. \ref{fig:Figure4}E.
Starting from the equilibrium configuration of the corresponding passive nematic ($t=0$), the defect moves away from the obstacle and reaches a stationary position.}\\

\noindent\textbf{Movie S5. Ridge-guided alignment of a chiral C2C12 cell layer.}
Time-lapse movie of untreated C2C12 cells (Chiral) on parallel ridges ($d_{\rm RG}=\SI{120}{\micro\meter}$). Panels and symbols are as in movie S1. The cell layer aligns at an angle tilted clockwise from the ridge direction. Time stamps (h:min) are measured from the onset of imaging, approximately 6~h after cell seeding. Scale bars: \SI{100}{\micro\meter}.\\

\noindent\textbf{Movie S6. Tilted $-1/2$ defect pair around a circular obstacle in a chiral cell layer.}
Time-lapse movie of untreated C2C12 cells (Chiral) on parallel ridges ($d_{\rm RG}=\SI{120}{\micro\meter}$) surrounding a circular nonadhesive obstacle ($R=\SI{300}{\micro\meter}$). Panels and symbols are as in movie S2. The $-1/2$ defect pair is tilted clockwise relative to the ridge direction. Time stamps (h:min) are measured from the onset of imaging, approximately 24~h after cell seeding. Scale bars: \SI{100}{\micro\meter}.\\

\noindent\textbf{Movie S7. Simulated ordering of a chiral active nematic under ridge alignment.}
\matsukiyoo{
Chiral counterpart of Movie S3.
Parameters other than $c_{\rm chiral}=\SI{-0.136}{\hour^{-1}}$,
the definitions of the symbols,
and the description of each panel are the same as those in Movie S3.
Defects annihilate in pairs, after which the uniformly aligned director rotates clockwise.
}\\

\noindent\textbf{Movie S8. Simulated clockwise rotation and outward shift of a $-1/2$ defect in a chiral active nematic.}
\matsukiyoo{
Simulation around a circular obstacle with chirality (upper panel).
The achiral counterpart is presented for comparison (lower panel).
Parameters other than $c_{\rm RG}/\gamma=\SI{0.25}{\hour^{-1}}$, $\zeta=-4.5\times10^4\SI{}{(\micro\meter)^2/\hour}$,
and $c_{\rm chiral}=\SI{-0.136}{\hour^{-1}}$ (upper panel) and $\SI{0}{\hour^{-1}}$ (lower panel),
the definitions of the symbols,
and the description of each panel are the same as those in Movie S4.
In the simulation with chirality,}
starting from the equilibrium configuration of the corresponding passive nematic ($t=0$),
the defect rotates clockwise around the obstacle while moving slightly away from it,
and settles at a stationary position tilted from the ridge direction.
\end{document}